\documentclass[reqno]{amsart}
\usepackage{fullpage,amsfonts,amssymb,amsthm,mathrsfs,graphicx,color,framed,esint,stackrel,amsmath}
\usepackage[T1]{fontenc}
\usepackage{cancel,bm}
\usepackage{tikz}
\usetikzlibrary{decorations.markings}
\usepackage{booktabs,longtable}
\usepackage[initials]{amsrefs}

\usepackage[colorlinks=true, pdfstartview=FitV, linkcolor=blue, citecolor=blue, urlcolor=blue]{hyperref}

\definecolor{mygreen}{rgb}{0.0,0.5,0.0}

\renewcommand{\d}{{\mathrm d}}

\newcommand{\im}{\mathrm{i}}
\newcommand{\e}{\mathrm{e}}

\def\tr{\mathop{\mathrm{tr}}\limits}

\usepackage{xcolor}

\newif\ifcorrections
\correctionstrue

\ifcorrections
  
  \newcommand{\add}[1]{{\color{blue}#1}}
  \newcommand{\delete}[1]{{\color{red}#1}}
\else
  
  \newcommand{\add}[1]{#1}
  \newcommand{\delete}[1]{}
\fi

\newtheorem{theo}{Theorem}[section]

\newtheorem{lem}[theo]{Lemma}
\newtheorem{rem}[theo]{Remark}
\newtheorem{problem}[theo]{Riemann-Hilbert Problem}
\newtheorem{remark}[theo]{Remark}
\newtheorem{prop}[theo]{Proposition} 
\newtheorem{cor}[theo]{Corollary} 
\newtheorem{definition}[theo]{Definition}

\newtheorem{notation}[theo]{Notation}

\begin{document}

\title{Integro-differential integrable equations for random matrices and directed polymers}

\author{Thomas Bothner}
\address{School of Mathematics, University of Bristol, Fry Building, Woodland Road, Bristol, BS8 1UG, United Kingdom}
\email{thomas.bothner@bristol.ac.uk}

\author{Mattia Cafasso}
\address{Univ Angers, CNRS, LAREMA, SFR MATHSTIC, F-49000 Angers, France}
\email{mattia.cafasso@univ-angers.fr}

\author{Amari Jaconelli}
\address{School of Mathematics, University of Bristol, Fry Building, Woodland Road, Bristol, BS8 1UG, United Kingdom}
\email{amari.jaconelli@bristol.ac.uk}

\author{Sofia Tarricone}
\address{Sorbonne Université and Université Paris Cité, CNRS, IMJ-PRG, 75005 Paris, France}
\email{sofia.tarricone@imj-prg.fr}

\date{\today}

%\thanks{MC acknowledges the support of the International Research Project PIICQ, funded by CNRS Mathématiques.}

\begin{abstract}
We investigate a finite temperature generalisation of the GUE Hermite kernel and derive connections with integrable systems for the corresponding Fredholm determinant. In the most general case, we obtain an integro-differential version of the AKNS system. For a specific specialisation, an integro-differential version of the $\sigma$-Painlevé IV equation emerges, together with a non-abelian version of the Merola-Ragnisco-Tu lattice system. Our results are obtained by utilising operator-valued Riemann-Hilbert problems.
\end{abstract}

\maketitle

\section{Introduction and statement of results}
In this work we study Fredholm determinants associated with a class of integral operators whose kernels appear in integrable probability, and we rigorously derive the corresponding non-abelian and integro-differential integrable equations. The kernels we are interested in are of the form
\begin{equation}\label{eq:IntroKernel}
	K_{\sigma,W}^{\tau}(x,y):=\frac{\e^{\delta(x-y)}}{(2\pi\im)^2}\int_{-\infty}^{\infty}\left[\int_{\Sigma}\oint_{\Gamma}\e^{\frac{\tau}{2}\lambda^2-\lambda(x+t)-\frac{\tau}{2}\zeta^2+\zeta(y+t)}\frac{W(\lambda)}{W(\zeta)}\frac{\d\zeta\,\d\lambda}{\lambda-\zeta}\right]\d\sigma(t),\ \ \ \ \ x,y\in\mathbb{R},\ \ \ \
\end{equation}
and they depend on the following data: 
\begin{enumerate}
	\item[\textnormal{(i)}] a parameter $\tau>0$;
	\item[\textnormal{(ii)}] a suitable absolutely continuous Borel probability measure $\sigma$ on $\mathbb{R}$;
	\item[\textnormal{(iii)}] a function $W:\mathcal{V}\rightarrow\mathbb{C}$ analytic in a vertical strip $\mathcal{V}:=\{\lambda\in\mathbb{C}:\ \alpha<\textnormal{Re}(\lambda)<\beta\}$, not identically zero in $\mathcal{V}$, with zeros $\{a_j\}_{j=1}^N\subset\mathcal{V}$, where $N\in\mathbb{N}$, such that with some fixed $\varpi=\varpi(W,\tau)>0$,
	\begin{equation}\label{eq:Introdecay}
		\e^{\frac{\tau}{2}\lambda^2}W(\lambda)=\mathcal{O}\big(|\lambda|^{-1-\varpi}\big),\ \ \ \ \ |\lambda|\rightarrow\infty,\ \ \lambda\in\mathcal{V};
	\end{equation}
	\item[\textnormal{(iv)}] a rectifiable Jordan curve $\Gamma\subset\mathcal{V}$, traversed once anticlockwise, encircling $\{a_j\}_{j=1}^N\subset\mathcal{V}$;
	\item[\textnormal{(v)}] a vertical line $\Sigma\subset\mathcal{V}$ oriented upwards and placed to the right of $\Gamma$, see Figure \ref{fig1};
	\item[\textnormal{(vi)}] a parameter $\delta=\delta(W)>0$, compare Corollary \ref{cor4}.
\end{enumerate}
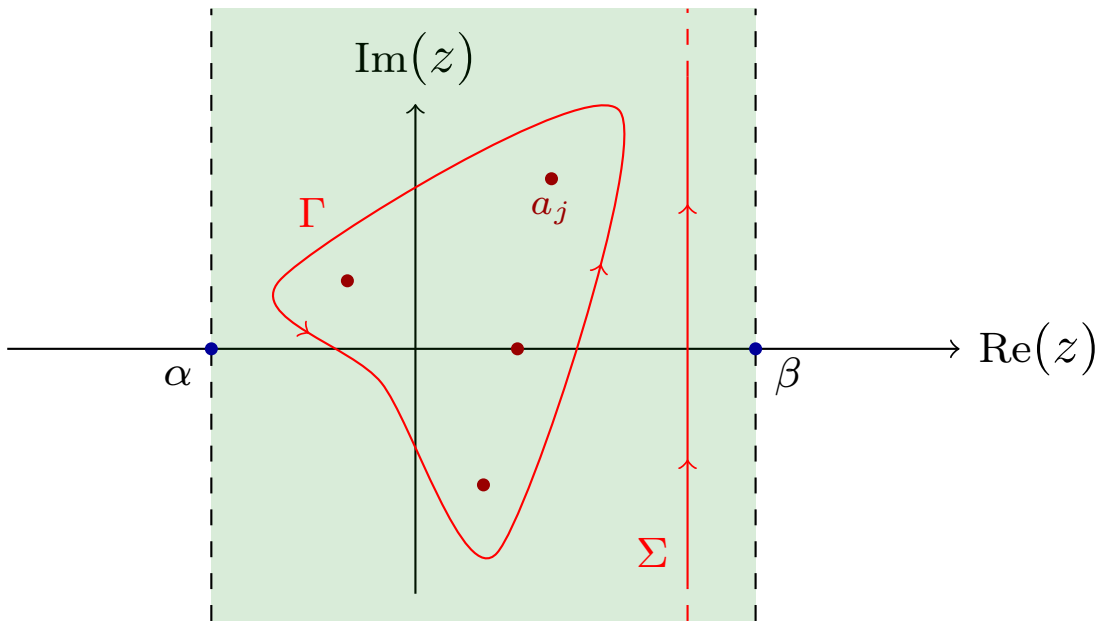
\begin{figure}[tbh]
	\begin{tikzpicture}[xscale=0.9,yscale=0.9]
	        \draw [->] (-3,0) -- (4,0) node [right] {$\footnotesize{\textnormal{Re}(z)}$};
		\draw [->] (0,-1.8) -- (0,1.8) node [above] {$\footnotesize{\textnormal{Im}(z)}$};
		\fill[mygreen, fill opacity=0.15] (-1.5,-2) rectangle (2.5,2.5);
		\draw [black,dashed] (-1.5,-2) -- (-1.5,2.5);
		\draw [black,dashed] (2.5,-2) -- (2.5,2.5);
		\node [left] at (-1.5,-0.2) {{\footnotesize $\alpha$}};
		\node [right] at (2.5,-0.2) {{\footnotesize $\beta$}};
		\draw[fill, color=blue!60!black] (2.5,0) circle [radius=0.04];
		\draw[fill, color=blue!60!black](-1.5,0) circle [radius=0.04];
		\draw[fill, color=red!60!black](-0.5,0.5) circle [radius=0.04];
		\draw[fill, color=red!60!black](1,1.25) circle [radius=0.04];
		\draw[fill, color=red!60!black](0.75,0) circle [radius=0.04];
		\draw[fill, color=red!60!black](0.5,-1) circle [radius=0.04];
		\draw[smooth cycle, color=red, decoration={markings, mark=at position 0.25 with {\arrow{>}}}, decoration={markings, mark=at position 0.75 with {\arrow{>}}}, postaction={decorate} ] plot coordinates {(-0.25,-0.25)  (0.6,-1.5) (1.5,1.75) (-1,0.5)};
		\node [right, color=red] at (-1,1) {{\footnotesize $\Gamma$}};
		\draw[color=red, decoration={markings, mark=at position 0.25 with {\arrow{>}}}, decoration={markings, mark=at position 0.75 with {\arrow{>}}}, postaction={decorate}] (2,-1.75) -- (2,2); 
		\draw[color=red,dashed] (2,-2) -- (2,-1.75);
		\draw[color=red,dashed] (2,2) -- (2,2.5);
		\node[left,color=red] at (2,-1.5) {{\footnotesize $\Sigma$}};
		\node[below,color=red!60!black] at (1,1.25) {{\scriptsize $a_j$}};
\end{tikzpicture}
\caption{One concrete example of $\mathcal{V}$, with zeros $\{a_j\}_{j=1}^4$ in its interior, and placement of contours.}
\label{fig1}
\end{figure}

The integral operator $K_{s,\sigma,W}^{\tau}$ on $L^2(s,\infty),s\in\mathbb{R}$ with kernel \eqref{eq:IntroKernel} and admissible $\sigma$ is trace class for every $(s,\tau)\in\mathbb{R}\times(0,\infty)$, see Corollary \ref{cor4}, and its Fredholm determinant is related to averages in random matrix models as well as partition functions of directed polymers, see Subsection \ref{examples} for further details. We are foremost interested in connections between the Fredholm determinant and integrable systems theory, for general and specific $W$. The existence of such connections is foreshadowed when comparing \eqref{eq:IntroKernel} to a convenient representation of the finite temperature Airy kernel and its higher-order analogues, cf. \cite[$(42)$]{BCT}. The same analogy, already stressed in \cite[Remark $3.4$]{CC}, is the starting point of the present work in which we employ operator-valued Riemann-Hilbert problems, cf. \cite{Bot,BCT,IK}, to arrive at the sought-after integrable systems. For general $W$ as in (iii), the Fredholm determinant of $K_{s,\sigma,W}^{\tau}$ will link to a non-abelian version of the AKNS (Ablowitz, Kaup, Newell, and Segur) system, i.e. to a generalisation of the coupled PDE system
\begin{equation}\label{eq:AKNS}
	\frac{\partial u}{\partial\tau}=-\frac{1}{2}\frac{\partial^2u}{\partial s^2}+u^2v,\ \ \ \ \ \ \ \frac{\partial v}{\partial\tau}=\frac{1}{2}\frac{\partial^2v}{\partial s^2}-v^2u,
\end{equation}
for the functions $u=u(\tau,s),v=v(\tau,s)$. For the specific monomial $W(\lambda)=\lambda^n$, the Fredholm determinant of $K_{s,\sigma,W}^{\tau}$ will link, on one hand, to an integro-differential generalisation of the $\sigma$-Painlev\'e IV equation
\begin{equation}\label{eq:PIV}
	\big(R''\big)^2+4\big(R'\big)^2\bigg(R'+\frac{n}{\tau}\bigg)-\frac{1}{\tau^2}(sR'-R)^2=0,\ \ \ \ \ \ R'=\frac{\d R}{\d s},\ \ R''=\frac{\d^2R}{\d s^2},\ \ \ R=R(s;\tau,n),
\end{equation}
and, on the other hand, to an integro-differential generalisation of the first and second members of the Merola-Ragnisco-Tu lattice, i.e. to a non-abelian version of
\begin{equation}\label{eq:MRTa}
	\frac{\partial u_n}{\partial s}=u_n-v_nu_{n+1}^2,\ \ \frac{\partial v_n}{\partial s}=-v_{n+1}+v_n^2u_{n+1};\ \ \ \ u_n=u_n(s,\tau),\ \ \ v_n=v_n(s,\tau);
\end{equation}
and of
\begin{equation}\label{eq:MRTb}
	\begin{cases}\displaystyle 2\frac{\partial u_{n+1}}{\partial\tau}=-u_{n-1}+\big(v_nu_n+v_{n+1}u_{n+1}-v_n^2u_{n+1}^2\big)u_{n+1}+(v_{n-1}u_n+v_nu_{n+1})u_n&\\
	\displaystyle 2\frac{\partial v_n}{\partial\tau}=v_{n+2}-\big(v_nu_n+v_{n+1}u_{n+1}-v_n^2u_{n+1}^2\big)v_n-(v_nu_{n+1}+v_{n+1}u_{n+2})v_{n+1}&
	\end{cases}.
\end{equation}
We note that connections between the AKNS system \eqref{eq:AKNS} and Fredholm determinants have been known since \cite{Sl}. More recently, Fredholm determinants in the weak noise theory of the Kardar-Parisi-Zhang equation have also been connected to \eqref{eq:AKNS}, cf. \cite{LK,Ts}. Equation \eqref{eq:PIV} is the $\sigma$-Painlev\'e IV equation in Jimbo-Miwa-Okamoto form, which famously appeared in \cite{TW} with $\tau=\frac{1}{2}$ in the authors' finite size GUE analysis. The appearance of an integro-differential generalisation of \eqref{eq:PIV}, when dealing with \eqref{eq:IntroKernel}, is quite natural from the viewpoint of Subsection \ref{examples}. Equation \eqref{eq:MRTa}, resp. \eqref{eq:MRTb}, captures the $(s,n)$, resp. $(\tau,n)$, dynamics of the functions $u_n,v_n$, and the same equations first appeared in \cite{MRT} in the application of reduction techniques to Poisson-Nijenhuis structures. Our non-abelian version of \eqref{eq:MRTa},\eqref{eq:MRTb}, see \eqref{eq:theo3a} and \eqref{eq:theo3b}, already surfaced in \cite{CW}, in the study of recursion operators for non-abelian difference equations, and its quantisation has been realised in \cite{CMW}.

\subsection{Broader context} Consider the Fredholm determinant
\begin{equation}\label{eq:main}	
	D_{\sigma,W}(s,\tau,z):=\prod_{j=0}^{\infty}\big(1-z\lambda_j(K)\big),
\end{equation}
of the integral operator $K=K_{s,\sigma,W}^{\tau}$ with kernel \eqref{eq:IntroKernel} on $L^2(s,\infty)$, where $\lambda_j(K)$ are the non-zero eigenvalues of $K$, counting multiplicities. For admissible absolutely continuous $\sigma$, the same is well-defined for all $(s,\tau,z)\in\mathbb{R}\times(0,\infty)\times\mathbb{C}$, see Corollary \ref{cor4}, and a short calculation shows that (compare Remark \ref{tiny})
\begin{equation*}
	D_{\sigma,W}(s,\tau,z)=1+\sum_{k=1}^{\infty}\frac{(-z)^k}{k!}\int_{\mathbb{R}^k}\det\bigg[\sqrt{\int_{-\infty}^{x_i}\d\sigma(t)}\,F_{s,W}^{\tau}(x_i,x_j)\sqrt{\int_{-\infty}^{x_j}\d\sigma(t)}\bigg]_{i,j=1}^k\prod_{\ell=1}^k\d x_{\ell},
\end{equation*}
i.e. that $D_{\sigma,W}(s,\tau,z)$ is a finite temperature, that is with $\sqrt{\int\d\sigma}$-weighted, deformation of the ordinary Fredholm series of the integral operator $F_{s,W}^{\tau}$ with kernel
\begin{equation*}
	F_{s,W}^{\tau}(x,y):=\frac{1}{(2\pi\im)^2}\int_{\Sigma}\oint_{\Gamma}\e^{\frac{\tau}{2}\lambda^2-\lambda(x+s)-\frac{\tau}{2}\zeta^2+\zeta(y+s)}\frac{W(\lambda)}{W(\zeta)}\frac{\d\zeta\,\d\lambda}{\lambda-\zeta},\ \ \ (x,y)\in\mathbb{R}^2.
\end{equation*}
As such, \eqref{eq:IntroKernel} stands in line with a number of finite temperature kernel functions which have appeared in nonlinear models since the $1990$s. For instance, finite temperature kernels appear in the calculation of temperature-dependent correlators for the impenetrable Bose gas \cite[$(1.4)$]{IIKS}, in the statistical analysis of the Moshe-Neuberger-Shapiro random matrix model \cite[$(14)$]{J}, \cite[$(22)$]{LW} and, more generally, in the position modelling of free fermions that are subjected to harmonic trapping potentials
at positive temperature, see \cite[$(102),(105)$]{DLMS}. At the same time, finite temperature kernels also arise in the context of the narrow wedge solution of the Kardar-Parisi-Zhang equation \cite[$(5.1)$]{ACQ}, and in the description of gap and extreme eigenvalue statistics in weakly non-Hermitian random matrix models, see \cite[$(2.36)$]{BL1}, \cite[$(1.40)$]{BL2}. Whenever such finite temperature Fredholm determinants arise, subsequent studies have focused on building bridges to integrable systems theory and on deriving asymptotics for the determinants: for instance, \cite{IIKS} found connections to integrable PDEs and computed asymptotics for their finite temperature sine kernel determinant with Fermi-Dirac weight $\int\d\sigma$. In \cite{ACQ}, a novel integro-differential Painlev\'e II equation was brought forth for their finite temperature Airy kernel determinant with general $\int\d\sigma$, generalising the famous Tracy-Widom formula \cite{TW0} for the classical Airy kernel Fredholm determinant. Later on, relations with solutions of integrable PDEs, as the Korteweg-de Vries equation and the Zakharov-Shabat system, were worked out for finite temperature sine and Airy kernels, and broad $\int\d\sigma$, in \cite{CCR,CT}. Asymptotic studies on some finite temperature Airy and sine kernel determinants can be found in \cite{CC0,CCR2,X}, and hierarchies of integro-differential ODEs and PDEs are written in \cite{BCT}, specifically for a class of finite temperature higher order Airy kernel Fredholm determinants. Besides deformed sine and Airy kernels, the finite temperature Bessel kernel, describing fermionic systems with hard wall potentials \cite{LLMS}, links to an integro-differential Painlev\'e V equation \cite{R}, and its discrete counterpart, which underlies models of cylindrical partitions \cite{Bor,BB}, to the cylindrical Toda equation \cite{CR,CMR}. Analogously, a deformation of the Claeys-Vanlessen kernel \cite{CV} which describes unitary matrices at a critical edge point, links to the first three equations of the KdV hierarchy \cite{CdSP}. 
%\textcolor{red}{In a way, all aforementioned connections between finite temperature Fredholm determinants and integrable systems were expected to hold, based on knowledge about the corresponding bare Fredholm determinants. Nevertheless many different techniques had to be developed over the past $30$ years to derive the same connections.} \textcolor{magenta}{I am not sure what this phrase above means. Can we skip it? }
\bigskip

When it comes to our \eqref{eq:IntroKernel}, the O'Connell-Yor polymer connection, see Subsection \ref{examples}, has already brought forth interesting identities for \eqref{eq:main}, for specific choices of $W$ and $\sigma$, see \cite{BoCo,IS}, and a deeper connection of \eqref{eq:IntroKernel},\eqref{eq:main} to biorthogonal measures was recently worked out in \cite{CC}. Still, to the best of our knowledge, no explicit link between \eqref{eq:IntroKernel},\eqref{eq:main} and non-abelian nor integro-differential integrable systems has been worked out thus far, and that is precisely what we achieve in the current work.

\subsection{A pair of examples}\label{examples} The most well-known special case of \eqref{eq:IntroKernel} arises in the study of eigenvalue correlations in the GUE of size $n$. Namely, taking
\begin{equation*}
	W(\lambda)=\lambda^n,\ \ \ \lambda\in\mathbb{C},\ \ \ n\in\mathbb{N},
\end{equation*}
with contours $\Gamma=\{z\in\mathbb{C}:\ |z|=\epsilon>0\}$ and $\Sigma=\{z\in\mathbb{C}:\ \textnormal{Re}(z)=\eta>\epsilon\}$, and choosing $\d\sigma(t)=\delta_0(t)\d t$ with the delta point mass $\delta_0$ at the origin, \eqref{eq:IntroKernel}, after an application of the geometric sum and Cauchy's theorem, becomes
\begin{align}
	K_{\sigma,W}^{\tau}(x,y)=&\,\,\frac{\e^{\delta(x-y)}}{(2\pi\im)^2}\int_{\Sigma}\oint_{\Gamma}\e^{\frac{\tau}{2}\lambda^2-\lambda x-\frac{\tau}{2}\zeta^2+\zeta y}\,\frac{\lambda^n}{\zeta^n}\frac{\d\zeta\,\d\lambda}{\lambda-\zeta}\nonumber\\
	=&\,\,\e^{\delta(x-y)}\sum_{k=0}^{n-1}\left[\frac{1}{2\pi\im}\int_{\Sigma}\e^{\frac{\tau}{2}\lambda^2-\lambda x}\lambda^k\d\lambda\right]\left[\frac{1}{2\pi\im}\oint_{\Gamma}\e^{-\frac{\tau}{2}\zeta^2+\zeta y}\frac{\d\zeta}{\zeta^{k+1}}\right]\nonumber\\
	=&\,\,\frac{\e^{\delta(x-y)}}{\sqrt{2\tau}}\left(\e^{-\frac{1}{2}u^2+\frac{1}{2}v^2}\sum_{k=0}^{n-1}\psi_k(u)\psi_k(v)\right),\ \ \ u=\frac{x}{\sqrt{2\tau}},\ \ v=\frac{y}{\sqrt{2\tau}}.\label{a10}
\end{align}
Here we use the harmonic oscillator wave functions
\begin{equation*}
	\psi_k(x):=\frac{\e^{-\frac{1}{2}x^2}}{\sqrt{2^kk!\sqrt{\pi}}}H_k(x),\ \ \ k=0,1,\ldots,
\end{equation*}
and the Hermite polynomials $H_k(x)$ as in \cite[$\S 18.3$]{NIST}. In \eqref{a10}, during the third equality, the contour integral formula \cite[$\S 18.10.8$]{NIST} and the Fourier-type formula \cite[$\S 18.10.7$]{NIST} for $H_k(x)$ were used. So, by \eqref{a10}, $K_{\sigma,W}^{\tau}(x,y)$ is equal to the finite-$n$ reproducing GUE correlation kernel
\begin{equation}\label{a11}
	K_n(x,y)=\sum_{k=0}^{n-1}\psi_k(x)\psi_k(y),\ \ \ \ (x,y)\in\mathbb{R}^2,\ \ n\in\mathbb{N},
\end{equation}
up to conjugation and rescaling. Formulae \eqref{a10},\eqref{a11} fan the anticipation that \eqref{eq:IntroKernel},\eqref{eq:main} ought to connect to an integro-differential generalisation of \eqref{eq:PIV} in the case of $W(\lambda)=\lambda^n$. Furthermore, for a general absolutely continuous Borel probability measure $\sigma$ on $\mathbb R$, we have that
\begin{equation}\label{eq:introGUE}
	D_{\sigma,W}(s,\tau,z)=\mathbb{E}_n^{\tau}\left[\prod_{k=1}^n\big(1- z w(x_k-s)\big)\right],\ \ \ \ \ \ w(x)=\int_{-\infty}^x\d\sigma(t),
\end{equation}
see for instance \cite[Section $6$]{CC}, where the expectation is taken with respect to the $\tau$-scaled finite $n\times n$ Gaussian Unitary Ensemble with joint eigenvalue probability density function
\begin{equation*}
	\frac{1}{Z_n(\tau)}\prod_{1\leq j<k\leq n}(x_k-x_j)^2\prod_{\ell=1}^n\e^{-x_{\ell}^2/(2\tau)},\ \ \ x_k\in\mathbb{R},\ \ \tau>0,
\end{equation*}
and normalisation
\begin{equation*}
	Z_n(\tau) = \int_{\mathbb R^n} \prod_{1\leq j<k\leq n}(x_k-x_j)^2\prod_{\ell=1}^n\e^{-x_{\ell}^2/(2\tau)} \d x_{\ell}.
\end{equation*}
\bigskip

The second, and overall guiding, example of \eqref{eq:IntroKernel} comes from the O'Connell-Yor directed random polymer model. Precisely, choosing
\begin{equation*}
	W(\lambda)=\frac{\lambda^n}{\Gamma(1+\frac{\lambda}{\beta})^N},\ \ \ \ \lambda\in\mathbb{C},\ \ \beta>0,\ \ n,N\in\mathbb{N},
\end{equation*}
with Euler's gamma function in the denominator, with contours $\Gamma=\{z\in\mathbb{C}:\,|z|=\epsilon\in(0,\beta)\}$ and $\Sigma=\{z\in\mathbb{C}:\,\textnormal{Re}(z)=\eta>\epsilon\}$, and choosing the admissible Fermi-Dirac probability measure
\begin{equation*}
	\d\sigma(t)=\frac{\beta\e^{-\beta t}\d t}{(1+\e^{-\beta t})^2},\ \ t\in\mathbb{R},\ \ \beta>0,
\end{equation*}
we find this time
\begin{align}\label{a12}
	K_{\sigma,W}^{\tau}(x,y)=\e^{\delta(x-y)}\int_{-\infty}^{\infty}\sum_{k=0}^{n-1}\psi_{k,N}(x+t)\phi_{k,N}(t+y)\d\sigma(t),\ \ \ \ (x,y)\in\mathbb{R}^2,
\end{align}
with the special functions, compare \cite[$(2.1),(4.1)$]{IS},
\begin{equation*}
	\psi_{k,N}(x):=\frac{1}{2\pi\im}\int_{\Sigma}\e^{\frac{\tau}{2}\lambda^2-\lambda x}\frac{\lambda^k\,\d\lambda}{\Gamma(1+\frac{\lambda}{\beta})^N},\ \ \ \ \phi_{k,N}(y):=\frac{1}{2\pi\im}\oint_{\Gamma}\e^{-\frac{\tau}{2}\zeta^2+\zeta y}\,\Gamma\bigg(1+\frac{\zeta}{\beta}\bigg)^N\frac{\d\zeta}{\zeta^{k+1}}.
\end{equation*}
Setting $n = N$, the Fredholm determinant \eqref{eq:main} of the integral operator on $L^2(s,\infty)$ with kernel \eqref{a12}, after an application of Sylvester's theorem and using the ordinary Fredholm series, is precisely what appears in \cite[Proposition $12$]{IS}, and what is used to evaluate the moment generating function of the O'Connell-Yor directed random polymer partition function, see \cite[Corollary $13$]{IS}. More explicitly, consider $n$ independent one-dimensional standard Brownian motions $B_j,\; j = 1,\ldots, n$, and define the O'Connell-Yor polymer partition function, depending implicitly on $\beta > 0$, as follows:
\begin{equation*}
Z_n^{\mathrm{OY}}(\tau) := \int_{0 < s_1 < s_2 < \cdots < s_{n-1} < \tau} {\rm e}^{\beta\left( B_1(s_1) + (\sum_{i = 2}^{n-1}B_i(s_i) - B_i(s_{i-1})) + B_n(\tau) - B_n(s_{n-1}) \right)}\prod_{\ell=1}^{n-1}\d s_{\ell}.
\end{equation*}
Then, adapting our notations to the results in  \cite[Proposition $12$]{IS}, one has
\begin{equation*}
	D_{\sigma,W}(s,\tau, 1) = \mathbb E\left( {\rm e}^{-\gamma_nZ_n^{\mathrm{OY}}(\tau) }\right),\ \ \ \ \gamma_n=\gamma_n(s,\beta):=\e^{-\beta s}\beta^{-2(n-1)}.
\end{equation*}
Other examples of applications of $D_{\sigma,W}$ include the statistics associated to the GUE with external source, the O'Connell-Yor polymer with drifts, the sum of a matrix in the Laguerre Unitary ensemble with external source and a GUE matrix as well as the O'Connell-Yor polymer with boundary sources; see Section 6 and 7 in \cite{CC} for more details.

\subsection{An integro-differential AKNS system}
We now state our first main result. Namely, the connection of \eqref{eq:IntroKernel},\eqref{eq:main} to an integro-differential generalisation of \eqref{eq:AKNS}. Next to (i)-(vi) written below \eqref{eq:IntroKernel}, we assume that \eqref{eq:Introdecay} is strengthened to \eqref{a21}, and that the function $w:\mathbb{R}\rightarrow(0,\infty)$ defined by
\begin{equation}\label{eq:defw}
	w(x) := \int_{-\infty}^x \d\sigma(t)
\end{equation}
is continuously differentiable such that
\begin{equation}\label{a1}
	\lim_{x\rightarrow+\infty}w(x)=1,\ \ \ \ \ \lim_{x\rightarrow-\infty}w(x)=0\ \ \ \ \textnormal{and}\ \ \ \ \ w'(x)=\mathcal{O}\big(\e^{-2\omega |x|}\big)\ \ \ \textnormal{as}\ |x|\rightarrow\infty,
\end{equation}
for some $\omega>0$ sufficiently large. Choosing $\delta=\delta(W)>0$ as in Corollary \ref{cor4}, our sought after AKNS connection reads as follows.
\begin{theo}\label{theomain:1} Let $z\in\mathbb{C}$ be sufficiently small in modulus such that the operator $I-zK_{s,\sigma,W}^{\tau}$ is invertible on $L^2(s,\infty)$, for all $(s,\tau)\in\mathbb{R}\times(0,\infty)$ and all $\omega>0$ sufficiently large. Then,
\begin{equation}\label{eq:theo1a}
	\frac{\partial^2}{\partial s^2}\ln D_{\sigma,W}(s,\tau,z)=-\int_{-\infty}^{\infty}u_{\sigma,W}(s,\tau,z|t)v_{\sigma,W}(s,\tau,z|t)\d\sigma(t),
\end{equation}
where $u(x)\equiv u_{\sigma,W}(s,\tau,z|x)$ and $v(y)\equiv v_{\sigma,W}(s,\tau,z|y)$ satisfy, for all $x,y\in\mathbb{R}$, an integro-differential AKNS system of the form
\begin{equation}\label{eq:theo1b}
	 \frac{\partial u}{\partial\tau}(x)=-\frac{1}{2}\frac{\partial^2u}{\partial s^2}(x)+u(x)\int_{-\infty}^{\infty}u(t)v(t)\d\sigma(t),\ \ \ \ \
	\frac{\partial v}{\partial\tau}(y)=\frac{1}{2}\frac{\partial^2v}{\partial s^2}(y)-v(y)\int_{-\infty}^{\infty}u(t)v(t)\d\sigma(t).
\end{equation}
\end{theo}
The similarities between \eqref{eq:theo1b} and \eqref{eq:AKNS} are apparent, and the final steps in proving Theorem \ref{theomain:1} are given in Section \ref{sec4} below, precisely in Corollary \ref{cor4.4} and around \eqref{e76}, where the integro-differential AKNS system \eqref{eq:theo1b} and formula \eqref{eq:theo1a} are respectively derived. The content of Sections \ref{sec2} and \ref{sec3} is needed in order to first make sense of \eqref{eq:main}, i.e. proving that the Fredholm determinants are well defined, and then to relate them to a concrete Riemann-Hilbert boundary value problem. Indeed, the strategy of our proof builds upon previously developed techniques in \cite{B, BCT}, associating, in a rigorous way, operator-valued Riemann-Hilbert problems to the Fredholm determinant $D_{\sigma,W}(s,\tau,z)$ and thus, using operator-valued Lax systems, constructing new integrable integro-differential equations describing probabilistic integrable models.
\begin{remark}
The functions $u$ and $v$ in \eqref{eq:theo1b} are the kernels of two integral operators, denoted by $U,V$ in the proof workings of Proposition \ref{prop9}. Those possess a convenient kernel property that says $U(x,y)=u(x)$ and $V(x,y)=v(y)$, see Remark \ref{Mattcool1}. In \eqref{e74} we first write the equations for the integral operators $U,V$ from which \eqref{eq:theo1b} results.
\end{remark}
\begin{remark}
Formula \eqref{eq:theo1a} can be directly compared to \cite[Corollary 1.10]{BCT} in which the second logarithmic derivative of the finite temperature higher order Airy kernel Fredholm determinant is expressed in terms of a distinguished solution of the integro-differential higher order modified Korteweg-de Vries equations. 
\end{remark} 

\subsection{Other integrable equations for monomial $W$} 
The Fredholm determinant $D_{\sigma,W}(s,\tau,z)$ with $W(\lambda)=W_n(\lambda)=\lambda^n$ plays a special role. As sketched in Subsection \ref{examples}, gap probabilities in the GUE of size $n$ are captured by the $\sigma$-Painlev\'e IV equation \eqref{eq:PIV} once $\d\sigma(t)=\delta_0(t)\d t$ is the delta point measure at the origin. In this work we establish a generalisation of \eqref{eq:PIV} that relates $D_{\sigma,W_n}(s,\tau,z)$ for general $\sigma$ to an integro-differential version of \eqref{eq:PIV}. Our result holds for any absolutely continuous Borel measure $\sigma$ on $\mathbb{R}$ subject to \eqref{a1} and subject to two further technical assumptions stated below.
\begin{remark}
The further technical assumptions deal with the non-vanishing of a particular denominator and the invertibility of an auxiliary operator, see Proposition \ref{tdiff1} for details. These are sufficient to write plainly a coupled and closed differential system for the aforementioned kernels $U(x,y)=u(x), V(x,y)=v(y)$ that is first derived in equations \eqref{e86},\eqref{e87}. Note that \eqref{e86},\eqref{e87} depend on a further kernel function. This additional kernel function can rewritten under the assumptions of Proposition \ref{tdiff1} and \eqref{eq:theo2a},\eqref{eq:theo2b} follow.
\end{remark}
\begin{theo}\label{theomain:2} Let $z\in\mathbb{C}$ be sufficiently small in modulus such that the operator $I-zK_{s,\sigma,W_n}^{\tau}$ is invertible on $L^2(s,\infty)$, for all $(s,\tau,n)\in\mathbb{R}\times(0,\infty)\times\mathbb{N}$ and all $\omega>0$ sufficiently large. Then,
\begin{equation*}
	\frac{\partial^2}{\partial s^2}\ln D_{\sigma,W_n}(s,\tau,z)=-\int_{-\infty}^{\infty}u_{\sigma,W_n}(s,\tau,z|t)v_{\sigma,W_n}(s,\tau,z|t)\d\sigma(t),
\end{equation*}
where $u_n(x)\equiv u_{\sigma,W_n}(s,\tau,z|x),v_n(y)\equiv v_{\sigma,W_n}(s,\tau,z|y)$ satisfy the system \eqref{eq:theo1b} and also, under the additional assumptions of Proposition \ref{tdiff1}, for all $x,y\in\mathbb{R}$, the following coupled integro-differential system
\begin{align}
	\tau\frac{\partial^2 u_n}{\partial s^2}(x)=&\,\,\tau u_n(x)\alpha_n+(s+x)\frac{\partial u_n}{\partial s}(x)-(n-1)u_n(x)+p_n(x)\frac{\beta_n}{n-\tau\alpha_n},\label{eq:theo2a}\\
	\tau\frac{\partial^2 v_n}{\partial s^2}(y)=&\,\,\tau v_n(y)\alpha_n-(s+y)\frac{\partial v_n}{\partial s}(y)-(n+1)v_n(y)+q_n(y)\frac{\gamma_n}{n-\tau\alpha_n}.\label{eq:theo2b}
\end{align}
Here we employ the shorthands
\begin{equation*}
	\begin{cases} p_n(x)\equiv p_{\sigma,W_n}(s,\tau,z|x):=-(s+x)u_n(x)+\tau\frac{\partial}{\partial s}u_n(x),&\smallskip\\
	 q_n(y)\equiv q_{\sigma,W_n}(s,\tau,z|y):=-(s+y)v_n(y)-\tau\frac{\partial}{\partial s}v_n(y),&
	\end{cases}
\end{equation*}
and
\begin{equation*}
	\begin{cases}\alpha_n\equiv \alpha_{\sigma,W_n}(s,\tau,z):=\int_{-\infty}^{\infty}u_n(t)v_n(t)\d\sigma(t),&\smallskip\\
	 \beta_n\equiv\beta_{\sigma,W_n}(s,\tau,z):=\int_{-\infty}^{\infty}q_n(t)u_n(t)\d\sigma(t),&\smallskip\\
	 \gamma_n\equiv\gamma_{\sigma,W_n}(s,\tau,z):=\int_{-\infty}^{\infty}p_n(t)v_n(t)\d\sigma(t). &
	\end{cases}
\end{equation*}
Moreover, $\rho_n\equiv \rho_{\sigma,W_n}(s,\tau,z):=\frac{\partial}{\partial s}\ln D_{\sigma,W_n}(s,\tau,z)$ solves an integro-differential $\sigma$-Painlev\'e IV equation of the form
\begin{align}
	\bigg(\int_{-\infty}^{\infty}v_n(t)(s+t)u_n(t)\d\sigma(t)+\rho_n\bigg)^2-\bigg(\tau\frac{\partial^2\rho_n}{\partial s^2}\bigg)^2=4\beta_n\gamma_n.\label{eq:theo2c}
\end{align}
\end{theo}
The way to formally recover \eqref{eq:PIV} from \eqref{eq:theo2c} once $\d\sigma(t)=\delta_0(t)\d t$ is explained in Remark \ref{remclassicPIV}.
\begin{remark}
As in the case of Theorem \ref{theomain:1}, we will first derive a coupled differential system for the aforementioned integral operators $U,V$, from which \eqref{eq:theo2a},\eqref{eq:theo2b} follows, see \eqref{e86},\eqref{e87}.
\end{remark}
The presence of $n\in\mathbb{N}$ in $W_n(\lambda)=\lambda^n$ allows us also to describe the evolution of $u_{\sigma,W_n}(s,\tau,z|x)$ and $v_{\sigma,W_n}(s,\tau,z|y)$ with respect to $(s,n)$ and $(\tau,n)$, generalising  \eqref{eq:MRTa} and \eqref{eq:MRTb}.
\begin{theo}\label{theomain:3} Let $z\in\mathbb{C}$ be sufficiently small in modulus such that the operator $I-zK_{s,\sigma,W_n}^{\tau}$ is invertible on $L^2(s,\infty)$, for all $(s,\tau,n)\in\mathbb{R}\times(0,\infty)\times\mathbb{N}$ and all $\omega>0$ sufficiently large. Then the functions $u_n\equiv u_{\sigma,W_n}(s,\tau,z|x)$ and $v_n\equiv v_{\sigma,W_n}(s,\tau,z|y)$ of Theorem \ref{theomain:2} satisfy
\begin{equation}\label{eq:theo3a}
	\frac{\partial u_n}{\partial s}=u_n-u_{n+1}\langle v_n,u_{n+1}\rangle,\ \ \ \frac{\partial v_n}{\partial s}=-v_{n+1}+u_n\langle v_n,u_{n+1}\rangle,
\end{equation}
and the coupled system
\begin{equation}\label{eq:theo3b}
	\begin{cases}\displaystyle 2\frac{\partial u_{n+1}}{\partial\tau}= -u_{n-1}
  + u_{n+1}\Big( \langle v_n,u_n\rangle + \langle v_{n+1},u_{n+1}\rangle - \langle v_n,u_{n+1}\rangle^2 \Big)
  + u_n\Big( \langle v_{n-1},u_n\rangle + \langle v_n,u_{n+1}\rangle \Big),&\\
 \displaystyle 2\frac{\partial v_n}{\partial\tau}=v_{n+2}
  -v_n \Big( \langle v_n,u_n\rangle + \langle v_{n+1},u_{n+1}\rangle - \langle v_n,u_{n+1}\rangle^2 \Big)
  - v_{n+1}\Big( \langle v_n,u_{n+1}\rangle + \langle v_{n+1},u_{n+2}\rangle \Big).&
  \end{cases}
 \end{equation}
 Throughout, $\langle\cdot,\cdot\rangle$ stands for
 \begin{equation*}
 	\langle v_n,u_m\rangle:=\int_{-\infty}^{\infty}v_{\sigma,W_n}(s,\tau,z|t)u_{\sigma,W_m}(s,\tau,z|t)\d\sigma(t).
\end{equation*}
\end{theo}
Equations \eqref{eq:theo3a} and \eqref{eq:theo3b} are integro-differential generalisations of the Merola-Ragnisco-Tu lattice equations \eqref{eq:MRTa} and \eqref{eq:MRTb}. While \eqref{eq:theo1b} and \eqref{eq:theo2a},\eqref{eq:theo2b},\eqref{eq:theo2c} are, to the best of our knowledge, novel, \eqref{eq:theo3a} and \eqref{eq:theo3b} follow from reading off kernels in \eqref{e988} and \eqref{e103}. The latter integral operator equations already appeared in \cite{CMW,CW}.

\subsection{Outline of the paper} In Section \ref{sec2} we collect several properties of \eqref{eq:IntroKernel} and the associated integral operator on $L^2(s,\infty)$, concluding that the Fredholm determinant $D_{\sigma,W}$ is well-defined. In Section \ref{sec3}, we prove a fundamental identity  for the Fredholm determinant expressing it in terms of the Fredholm determinant of an integrable operator of infinite-dimensional integrable type, see Proposition \ref{prop7}. In order to prove that this second Fredholm determinant is well defined, we need to use some regularity results on the kernel, detailed in Appendix \ref{appA}. Afterwards we formulate and solve the operator-valued Riemann-Hilbert problem encoding $D_{\sigma,W}$. Section \ref{sec4} is devoted to the proof of Theorem \ref{theomain:1}, in particular to the derivation of an $(s,\tau)$ operator-valued Lax pair. Its compatibility condition leads to the identification of the AKNS system \eqref{eq:theo1b}, as well as the characterisation of $D_{\sigma,W}$ in terms of the solution of the same system in \eqref{eq:theo1a}. Section \ref{sec5} is devoted to the study of the other integrable equations related to $D_{\sigma,W}$ once $W(z)=z^n$, in particular Theorem \ref{theomain:2} and \ref{theomain:3} are proven. Finally Appendix \ref{appA} and \ref{appB} contain technical results to prove respectively that certain integral operators with regular kernels are trace-class (used in Proposition \ref{cooly}), and that certain integration constants vanish (needed in Corollary \ref{Mattcool2}). Appendix \ref{appC}, on a slightly different note, points out a connection between the Fredholm determinant $D_{\sigma,W_n}$ and some Hankel determinants, which themselves, lead to a connection with the classical Toda lattice equations, namely the first and second members of the hierarchy. 

\subsection{Statement of AI usage} No generative AI was used during the preparation of this manuscript. The authors are solely responsible for all content in this paper.

\subsection*{Acknowledgements} MC acknowledges the support of the International Research Project PIICQ, funded by CNRS Mathématiques.

\section{Basic properties of $K^\tau_{\sigma,W}$ and $D_{\sigma,W}$}\label{sec2}

We want to view \eqref{eq:IntroKernel} as kernel of a trace-class integral operator acting on a suitable function space and thus begin by collecting some of its integrability properties. First, seeing that $\textnormal{dist}(\Sigma,\Gamma)>0$, analyticity of $W$ in $\mathcal{V}$ and \eqref{a1},\eqref{eq:Introdecay} guarantee that \eqref{eq:IntroKernel} is well-defined for all $(x,y)\in\mathbb{R}^2$. What's more, as soon as 
\begin{equation*}
	\omega\stackrel{!}{>}\textnormal{Re}(\lambda-\zeta)>0\ \ \ \ \forall\,(\lambda,\zeta)\in\Sigma\times\Gamma,
\end{equation*}
while recalling \eqref{eq:defw}, we can use integration by parts to rewrite \eqref{eq:IntroKernel} in the composition form
\begin{equation*}
	K_{\sigma,W}^{\tau}(x,y)=\int_{-\infty}^{\infty}\e^{\delta x}\psi(x+t)\e^{-\delta y}\phi(t+y)w(t)\d t;\hspace{1cm}\begin{cases}\displaystyle \psi(x):=\frac{1}{2\pi\im}\int_{\Sigma}\e^{\frac{\tau}{2}\lambda^2-\lambda x}W(\lambda)\d\lambda,&x\in\mathbb{R}\bigskip\\ \displaystyle \phi(x):=\frac{1}{2\pi\im}\oint_{\Gamma}\e^{-\frac{\tau}{2}\zeta^2+\zeta x}\frac{\d\zeta}{W(\zeta)},&x\in\mathbb{R}\end{cases},
\end{equation*}
noting that $\psi,\phi:\mathbb{R}\rightarrow\mathbb{C}$ are well-defined by \eqref{eq:Introdecay} and by analyticity of $W$ in $\mathcal{V}$. Here, by residue theorem, with some $c_N=c_N(\{a_j\}_{j=1}^N,\tau)>0$ and $k\in\{0,1,\ldots,N-1\}$, and valid for all $x\in\mathbb{R}$,
\begin{equation}\label{a4}
	|\phi(x)|\leq c_N|1+x|^k\begin{cases}\e^{\mu x},\ \ x\geq 0\\ \e^{\nu x},\ \ x<0\end{cases},\ \ \ \ \ \ \textnormal{where}\ \ \ \mu:=\max_{j=1,\ldots,N}\textnormal{Re}(a_j),\ \ \ \nu:=\min_{j=1,\ldots,N}\textnormal{Re}(a_j).
\end{equation}
On the other hand, by Cauchy's theorem with $\theta>0$ sufficiently small so that $\mu+\theta<\beta$ and $\nu-\theta>\alpha$,
\begin{eqnarray*}
	\psi(x)&=&\frac{\e^{-(\mu+\theta)x}}{2\pi}\int_{-\infty}^{\infty}\e^{\frac{\tau}{2}(\mu+\theta+\im s)^2-\im sx}W(\mu+\theta+\im s)\d s,\\
	\psi(x)&=&\frac{\e^{-(\nu-\theta)x}}{2\pi}\int_{-\infty}^{\infty}\e^{\frac{\tau}{2}(\nu-\theta+\im s)^2-\im sx}W(\nu-\theta+\im s)\d s;
\end{eqnarray*}
and consequently by \eqref{eq:Introdecay}, with some $d_N=d_N(\{a_j\}_{j=1}^N,\tau)>0$,
\begin{equation}\label{a5}
	|\psi(x)|\leq d_N\begin{cases}\e^{-(\mu+\theta)x},&x\geq 0\\ \e^{-(\nu-\theta)x},&x<0\end{cases}.
\end{equation}
So, writing \eqref{eq:IntroKernel} in the composition kernel form
\begin{equation}\label{a6}
	K_{\sigma,W}^{\tau}(x,y)=\int_{-\infty}^{\infty}C(x,t)D(t,y)\d t,\ \ \ \ \ \ \ \ \begin{cases}\displaystyle C(x,t):=\e^{\delta x}\psi(x+t)h(t)\sqrt{w(t)}&\smallskip\\ \displaystyle D(t,y):=\frac{\e^{-\delta y}}{h(t)}\phi(t+y)\sqrt{w(t)}&\end{cases},
\end{equation}
where $h:\mathbb{R}\rightarrow(0,\infty)$ will be determined in the upcoming proof workings, we now deduce that the integral operator 
\begin{equation*}
	K_{s,\sigma,W}^{\tau}:L^2(s,\infty)\rightarrow L^2(s,\infty),\hspace{0.5cm} \big(K_{s,\sigma,W}^{\tau}f\big)(x):=\int_s^{\infty}K_{\sigma,W}^{\tau}(x,y)f(y)\d y,\ \ x\in(s,\infty),\ \ f\in L^2(s,\infty),
\end{equation*}
with kernel \eqref{eq:IntroKernel} is in general a Hilbert-Schmidt composition operator for all $(s,\tau)\in\mathbb{R}\times(0,\infty)$. Indeed, we start showing that the kernels $C(x,t)$ and $D(t,y)$ in \eqref{a6} are in general square-integrable on domains in $\mathbb{R}^2$ as specified below:
\begin{prop}\label{prop4} Let $\epsilon\in(0,\theta)$, where $0<\theta<\min\{\beta-\mu,\nu-\alpha\}$ with $\mu,\nu$ as in \eqref{a4}. For any $s\in\mathbb{R}$,
\begin{equation}\label{a7}
	\int_s^{\infty}\int_{-\infty}^{\infty}|C(x,t)|^2\d t\,\d x<\infty\ \ \ \ \ \ \textnormal{and}\ \ \ \ \ \ \int_{-\infty}^{\infty}\int_s^{\infty}|D(t,y)|^2\d y\,\d t<\infty,
\end{equation}
provided $\omega>\mu-\nu+2\epsilon$, and we choose $\delta:=\mu+\epsilon$ in \eqref{eq:IntroKernel}, and
\begin{equation*}
	h(x):=\begin{cases}\e^{(\mu+\epsilon)x},&x\geq 0\\ \e^{(\nu-\epsilon)x},&x<0 \end{cases}.
\end{equation*}
\end{prop}
\begin{proof} We begin with the second integral in \eqref{a7}, writing
\begin{equation}\label{a8}
	\int_{-\infty}^{\infty}\int_s^{\infty}|D(t,y)|^2\d y\,\d t=\int_{-\infty}^{\infty}\int_s^0|D(t,y)|^2\d y\,\d t+\iint_{\mathbb{R}_+^2}|D(t,y)|^2\d y\,\d t+\iint_{\mathbb{R}_+^2}|D(-t,y)|^2\d y\,\d t.
\end{equation}
Here, the first double integral is finite, by \eqref{a1},\eqref{a4},
\begin{equation*}
	\mathbb{R}\ni t\mapsto|D(t,y)|^2\leq c_N^2(1+t+y)^{2k}\e^{-2\delta y}\begin{cases}\e^{2\mu(t+y)},&t+y\geq 0\\ \e^{2\nu(t+y)},&t+y<0\end{cases}\times\begin{cases}\e^{-2(\mu+\epsilon)t},&t\geq 0\\ \e^{-2(\nu-\epsilon)t},&t<0\end{cases},
\end{equation*}
and so, as $|t|\rightarrow\infty$, pointwise in $y\in\mathbb{R}$,
\begin{equation*}
	|D(t,y)|^2=\mathcal{O}\Big(t^{2k}\e^{-2\epsilon|t|}\Big).
\end{equation*}
Likewise, again by \eqref{a1},\eqref{a4}, and since $\delta=\mu+\epsilon$,
\begin{equation*}
	\mathbb{R}_+^2\ni(t,y)\mapsto|D(t,y)|^2\leq c_N^2(1+t+y)^{2k}\e^{-2\delta y+2\mu y-2\epsilon t}\in L^1(\mathbb{R}_+^2),
\end{equation*}
ensuring that the second double integral in \eqref{a8} is also finite. For the remaining double integral in \eqref{a8}, we estimate as follows: since $\delta=\mu+\epsilon$,
\begin{align*}
	\iint_{\mathbb{R}_+^2}|&D(-t,y)|^2\d y\,\d t\stackrel[\eqref{a1}]{\eqref{a4}}{\leq}%\iint_{\mathbb{R}_+^2}\e^{-2(\mu+\epsilon)y+2(\nu-\epsilon)t}|\phi(y-t)|^2w(-t)\d y\,\d t
	\iint_{\mathbb{R}_+^2}\e^{-2(\mu+\epsilon)y+2(\nu-\epsilon)t}|\phi(y-t)|^2\d y\,\d t\\
	&\,=\frac{1}{2}\int_{-\infty}^{\infty}|\phi(u)|^2\e^{-(\mu+\nu)u}\int_{|u|}^{\infty}\e^{-v(2\epsilon+\mu-\nu)}\d v\,\d u\stackrel{\eqref{a4}}{\leq}\frac{c_N^2}{2(2\epsilon+\mu-\nu)}\int_{-\infty}^{\infty}(1+u)^{2k}\e^{-2\epsilon|u|}\d u<\infty,
\end{align*}
where the change of variables $u=y-t,v=y+t$ was used in the equality and we recalled that $\mu\geq\nu$. Thus, the second claim in \eqref{a7} is verified. Moving to the first double integral in \eqref{a7}, we also split the same as
\begin{equation}\label{a9}
	\int_s^{\infty}\int_{-\infty}^{\infty}|C(x,t)|^2\d t\,\d x=\int_s^0\int_{-\infty}^{\infty}|C(x,t)|^2\d t\,\d x+\iint_{\mathbb{R}_+^2}|C(x,t)|^2\d t\,\d x+\iint_{\mathbb{R}_+^2}|C(x,-t)|^2\d t\,\d x,
\end{equation}
and notice that, by \eqref{a5},
\begin{equation*}
	\mathbb{R}\ni t\mapsto |C(x,t)|^2\leq d_N^2\e^{2\delta x}\begin{cases}\e^{-2(\mu+\theta)(x+t)},&x+t\geq 0\\ \e^{-2(\nu-\theta)(x+t)},&x+t<0\end{cases}\times\begin{cases}\e^{2(\mu+\epsilon)t},&t\geq 0\\ \e^{2(\nu-\epsilon)t},&t<0\end{cases}.
\end{equation*}
Thus, as $|t|\rightarrow\infty$, pointwise in $x\in\mathbb{R}$,
\begin{equation*}
	|C(x,t)|^2=\mathcal{O}\Big(\e^{-2|t|(\theta-\epsilon)}\Big),
\end{equation*}
i.e. the first double integral in \eqref{a9} is finite for any $\epsilon\in(0,\theta)$. So is the second double integral in \eqref{a9}, under the same assumption on $\epsilon$ and on $\delta=\mu+\epsilon$, because
\begin{equation*}
	\mathbb{R}_+^2\ni (x,t)\mapsto|C(x,t)|^2\stackrel{\eqref{a5}}{\leq}d_N^2\e^{-2(x+t)(\theta-\epsilon)}\in L^1(\mathbb{R}_+^2).
\end{equation*}
For the remaining third double integral in \eqref{a9} we argue as follows: with some $c>0$, inherited from the estimate $w(x)=\mathcal{O}(\e^{2\omega x}),x\rightarrow-\infty$ for the continuous differentiable weight $w$ in \eqref{a1},
\begin{align*}
	\iint_{\mathbb{R}_+^2}&\,|C(x,-t)|^2\d t\,\d x=\iint_{\mathbb{R}_+^2}\e^{2(\mu+\epsilon)x-2(\nu-\epsilon)t}|\psi(x-t)|^2w(-t)\,\d t\,\d x=\frac{1}{2}\int_{-\infty}^{\infty}|\psi(u)|^2\e^{u(\mu+\nu)}\\
	&\,\times\int_{|u|}^{\infty}\e^{v(\mu-\nu+2\epsilon)}\underbrace{w\Big(\frac{1}{2}(u-v)\Big)}_{=\,\mathcal{O}(\e^{\omega(u-v)})}\d v\,\d u\leq c\int_{-\infty}^{\infty}|\psi(u)|^2\e^{u(\mu+\nu+\omega)}\int_{|u|}^{\infty}\e^{v(\mu-\nu+2\epsilon-\omega)}\d v\,\d u
\end{align*}
with the help of the substitution $u=x-t,v=x+t$ in the second equality. However, using now for the first and only time the constraint $\omega>\mu-\nu+2\epsilon>0$,
\begin{align*}
	\mathbb{R}_+\ni u&\,\mapsto|\psi(u)|^2\e^{u(\mu+\nu+\omega)}\int_u^{\infty}\e^{v(\mu-\nu+2\epsilon-\omega)}\d v\stackrel{\eqref{a5}}{\leq}\frac{d_N^2\,\e^{-2u(\theta-\epsilon)}}{\omega-(\mu-\nu+2\epsilon)}\in L^1(\mathbb{R}_+)\\
	\mathbb{R}_-\ni u&\,\mapsto|\psi(u)|^2\e^{u(\mu+\nu+\omega)}\int_{-u}^{\infty}\e^{v(\mu-\nu+2\epsilon-\omega)}\d v\stackrel{\eqref{a5}}{\leq}\frac{d_N^2\,\e^{2u(\theta-\epsilon+\omega)}}{\omega-(\mu-\nu+2\epsilon)}\in L^1(\mathbb{R}_-).
\end{align*}
Thus, the third double integral in \eqref{a9} is finite as well, and this completes the proof of \eqref{a7}.
\end{proof}
Next, equipped with \eqref{a7}, we use $C:L^2(\mathbb{R})\rightarrow L^2(s,\infty)$, resp. $D:L^2(s,\infty)\rightarrow L^2(\mathbb{R})$, to denote the integral operators with kernels $C(x,t)$, resp. $D(t,y)$, i.e. for arbitrary $f\in L^2(\mathbb{R})$ and $g\in L^2(s,\infty)$, and under the assumptions of Proposition \ref{prop4}, we consider the bounded linear transformations
\begin{equation*}
	(Cf)(x):=\int_{-\infty}^{\infty}C(x,t)f(t)\d t,\ \ x\in(s,\infty);\hspace{1cm}(Dg)(t):=\int_s^{\infty}D(t,y)g(y)\d y,\ \ t\in\mathbb{R}.
\end{equation*}
Those are Hilbert-Schmidt transformations between the indicated function spaces by \eqref{a7}, and consequently their composition $K_{s,\sigma,W}^{\tau}=CD$ is trace class on $L^2(s,\infty)$.
\begin{cor}\label{cor4} Suppose $\theta>0$ is sufficiently small such that $\mu+\theta<\beta$ and $\nu-\theta>\alpha$, with $\mu,\nu$ as in \eqref{a4}, and let $\epsilon\in(0,\theta)$. Then the integral operator $K^{\tau}_{s,\sigma,W}$ on $L^2(s,\infty)$ with kernel \eqref{eq:IntroKernel} is trace class for every $(s,\tau)\in\mathbb{R}\times(0,\infty)$, provided $\delta=\mu+\epsilon$ and
\begin{equation*}
	\omega>\Re(\lambda-\zeta)>0\ \ \ \ \forall\,(\lambda,\zeta)\in\Sigma\times\Gamma\hspace{1cm}\textnormal{as well as}\ \ \ \ \omega>\mu-\nu+2\epsilon.
\end{equation*}
Under the same assumptions, $I-z K^{\tau}_{s,\sigma,W}$ is invertible on $L^2(s,\infty)$ for all $z\in\mathbb{C}$ with $|z|$ sufficiently small.
\end{cor}
\begin{proof} By \eqref{a7} and the factorisation $K_{s,\sigma,W}^{\tau}=CD$, the claims are special cases of \cite[Theorem $3.7.6$]{S} and \cite[Theorem $3.10.5$]{S}, where the latter is combined with the Neumann series, because $\|z K_{s,\sigma,W}^{\tau}\|<1$ in operator norm on $L^2(s,\infty)$ for $|z|$ sufficiently small.
\end{proof}

\begin{rem} Our workings leading to Corollary \ref{cor4} have not explicitly used the boundary constraint $w(x)\sim 1$ as $x\rightarrow+\infty$. In fact, we could do with the weaker constraint $w(x)=\mathcal{O}(1)$ as $x\rightarrow+\infty$. However, applications oftentimes require the approach to unity as stated in \eqref{a1}; compare the examples in Subsection \ref{examples}.
\end{rem}

\begin{rem}\label{tiny} The finite-temperature terminology explanation right below \eqref{eq:main} is buried in the proof workings of Corollary \ref{cor4}: Since $K_{s,\sigma,W}^{\tau}=CD$ on $L^2(s,\infty)$, Sylvester's theorem says
\begin{equation}\label{a14}
	D_{\sigma,W}(s,\tau,z)=\prod_{j=0}^{\infty}\big(1-z\lambda_j(DC)\big),\ \ \ \ (s,\tau,z)\in\mathbb{R}\times(0,\infty)\times\mathbb{C},
\end{equation}
where the trace class integral operator $DC:L^2(\mathbb{R})\rightarrow L^2(\mathbb{R})$, with non-zero eigenvalues $\lambda_j(DC)$, has kernel
\begin{align}
	(DC)(x,y)=&\,\,\int_s^{\infty}D(x,t)C(t,y)\d t\stackrel{\eqref{a6}}{=}\frac{h(y)}{h(x)}\sqrt{w(x)w(y)}\int_s^{\infty}\phi(x+t)\psi(t+y)\d t\nonumber\\
	=&\,\,\frac{h(y)}{h(x)}\sqrt{w(x)w(y)}\,\underbrace{\frac{1}{(2\pi\im)^2}\int_{\Sigma}\oint_{\Gamma}\e^{\frac{\tau}{2}\lambda^2-\lambda(y+s)-\frac{\tau}{2}\zeta^2+\zeta(x+s)}\frac{W(\lambda)}{W(\zeta)}\frac{\d\lambda\,\d\zeta}{\lambda-\zeta}}_{=\,F_{s,W}^{\tau}(y,x)},\ \ \ (x,y)\in\mathbb{R}^2.\label{a15}
\end{align}
Since the kernel \eqref{a15} is, in particular, continuous on $\mathbb{R}^2$ the right-hand side in \eqref{a14} becomes
\begin{equation*}
	D_{\sigma,W}(s,\tau,z)=1+\sum_{n=1}^{\infty}\frac{(-z)^n}{n!}\int_{\mathbb{R}^n}\det\bigg[\sqrt{w(x_i)}\,F_{s,W}^{\tau}(x_i,x_j)\sqrt{w(x_j)}\bigg]_{i,j=1}^n\prod_{\ell=1}^n\d x_{\ell},
\end{equation*}
as previously claimed with $w(x)$ as in \eqref{eq:defw}.  
\end{rem}

%%%%%%%%%%%%%%%%%%%%%%%%%%%%%%%%%%%%%%%%%%%%%%%%%%%%%%%%%%%%%%
\section{The Riemann-Hilbert problem for $D_{\sigma,W}(s,\tau,z)$}\label{sec3}
For our next move, we first fix $\Sigma=\delta+\im\mathbb{R}\subset\mathcal{V}$ with $\delta=\mu+\epsilon$ as in Proposition \ref{prop4}, and with $\Sigma\subset\mathcal{V}$ still to the right of $\Gamma$. This is an admissible assumption given the analyticity properties of $W$ in $\mathcal{V}$ and Cauchy's theorem. Also, moving forward, \textit{we will henceforth work under the assumptions listed in Corollary \ref{cor4}}. Our aim, in this section, is to characterise the Fredholm determinant $D_{\sigma,W}$ in terms of the Riemann-Hilbert problem \ref{master} below. The same characterisation is realised by Theorem \ref{theo1} and Corollary \ref{cor44}. That said, it will be useful for us to think of $K_{s,\sigma,W}^{\tau}$ with kernel \eqref{eq:IntroKernel} as acting not on $L^2(s,\infty)$ but on $L^2(\mathbb{R})$ and to have kernel
\begin{equation*}
	K_{\sigma,W}^{\tau}(x+s,y+s)\chi_{(0,\infty)}(y),
\end{equation*}
where $\chi_{(0,\infty)}$ is the indicator function of $(0,\infty)\subset\mathbb{R}$. Noting that by residue theorem, for any $\zeta\in\Gamma$,
\begin{equation*}
	\frac{1}{2\pi\im}\int_{\Sigma}\e^{y(w-\zeta)}\frac{\d w}{w-\zeta}=\begin{cases}0,&y<0\\ 1,&y>0\end{cases},
\end{equation*}
where $\Sigma=\delta+\im\mathbb{R}$ is oriented upwards and placed to the right of $\Gamma$, we find for $x\in\mathbb{R}$ and $y\in\mathbb{R}\setminus\{0\}$,
\begin{align*}
	K_{\sigma,W}^{\tau}&\,(x+s,y+s)\chi_{(0,\infty)}(y)\\
	=&\,\int_{\Sigma}\int_{\Sigma}\frac{\e^{-x(\lambda-\delta)}}{\sqrt{2\pi\im}}\left[\frac{1}{(2\pi)^2}\int_{-\infty}^{\infty}\oint_{\Gamma}\e^{\frac{\tau}{2}\lambda^2-\lambda(s+t)-\frac{\tau}{2}\zeta^2+\zeta(s+t)}\frac{W(\lambda)}{W(\zeta)}\frac{\d\zeta\,\d\sigma(t)}{(\lambda-\zeta)(\zeta-w)}\right]\frac{\e^{y(w-\delta)}}{\sqrt{2\pi\im}}\,\d w\,\d\lambda,
\end{align*}
with some fixed branch for the complex root. The last identity motivates the following abbreviation,
\begin{equation}\label{a16}
	L_{s,\sigma,W}^{\tau}(\lambda,\xi):=\frac{1}{(2\pi)^2}\int_{-\infty}^{\infty}\oint_{\Gamma}\e^{\frac{\tau}{2}\lambda^2-\lambda(s+t)-\frac{\tau}{2}\zeta^2+\zeta(s+t)}\frac{W(\lambda)}{W(\zeta)}\frac{\d\zeta\,\d\sigma(t)}{(\lambda-\zeta)(\zeta-\xi)},\ \ \ (\lambda,\xi)\in\Sigma^2,
\end{equation}
as well as us to work with the Fourier transform $\mathcal{F}: L^1(\Sigma)\cap L^2(\Sigma)\footnote{The space $L^2(\Sigma)$ is equipped with the arc-length measure $|\d\lambda|$.}\rightarrow L^2(\mathbb{R})$
\begin{equation*}
	(\mathcal{F}f)(x):=\frac{1}{\sqrt{2\pi\im}}\int_{\Sigma}\e^{-x(\lambda-\delta)}f(\lambda)\d\lambda,\ \ \ \ x\in\mathbb{R},
\end{equation*}
which extends to a unitary transformation between $L^2(\Sigma)$ and $L^2(\mathbb{R})$.
\begin{prop}\label{prop5} The integral operator $L_{s,\sigma,W}^{\tau}:L^2(\Sigma)\rightarrow L^2(\Sigma)$ with kernel \eqref{a16} is trace class for every $(s,\tau)\in\mathbb{R}\times(0,\infty)$.
\end{prop}
\begin{proof} This is quick to show, for the kernel $L_{s,\sigma,W}^{\tau}(\lambda,\xi)$, which is well-defined by analyticity of $W$ in $\mathcal{V}$, by \eqref{a1} and since $\textnormal{dist}(\Sigma,\Gamma)>0$, is of the form
\begin{equation*}
	L_{s,\sigma,W}^{\tau}(\lambda,\xi)=\oint_{\Gamma}M_{s,\sigma,W}^{\tau}(\lambda,\zeta)N^{\tau}(\zeta,\xi)\d\zeta,\ \ \ (\lambda,\xi)\in\Sigma^2,
\end{equation*}
where the kernels
\begin{equation*}
	M_{s,\sigma,W}^{\tau}(\lambda,\zeta):=\frac{1}{2\pi}\frac{\e^{\frac{\tau}{2}\lambda^2-\lambda s-\frac{\tau}{4}\zeta^2+\zeta s}}{\lambda-\zeta}\frac{W(\lambda)}{W(\zeta)}\left[\int_{-\infty}^{\infty}\e^{-t(\lambda-\zeta)}\d\sigma(t)\right],\ \ \ \ \ \ N^{\tau}(\zeta,\xi):=\frac{1}{2\pi}\frac{\e^{-\frac{\tau}{4}\zeta^2}}{\zeta-\xi},
\end{equation*}
satisfy, for all $(s,\tau)\in\mathbb{R}\times(0,\infty)$, subject to the assumptions imposed in Corollary \ref{cor4},
\begin{equation*}
	\int_{\Sigma}\oint_{\Gamma}\big|M_{s,\sigma,W}^{\tau}(\lambda,\zeta)\big|^2|\d\zeta|\,|\d\lambda|<\infty\ \ \ \ \textnormal{and}\ \ \ \ \ \oint_{\Gamma}\int_{\Sigma}\big|N^{\tau}(\zeta,\xi)\big|^2|\d\xi|\,|\d\zeta|<\infty.
\end{equation*}
Consequently, $L_{s,\sigma,W}^{\tau}(\lambda,\xi)$ is a Hilbert-Schmidt composition kernel, and so $L_{s,\sigma,W}^{\tau}$ trace class on $L^2(\Sigma)$. The proof is complete.
\end{proof}
In our next move we work with the multiplication $P_{\tau}:L^2(\Sigma)\rightarrow L^2(\Sigma)$ given by
\begin{equation*}
	(P_{\tau}f)(\lambda):=\e^{\frac{\tau}{4}\lambda^2}f(\lambda),\ \ \ \lambda\in\Sigma,
\end{equation*}
which constitutes a bounded linear operator on $L^2(\Sigma)$. Setting 
\begin{equation*}
	(P_{\tau}^{-1}f)(\lambda):=\e^{-\frac{\tau}{4}\lambda^2}f(\lambda),\ \ \ \lambda\in\Sigma,
\end{equation*}
we find $P_{\tau}^{-1}P_{\tau}=P_{\tau}P_{\tau}^{-1}=I$ on $L^2(\Sigma)$ although $P_{\tau}^{-1}$ does \textit{not} constitute a bounded operator on $L^2(\Sigma)$. What's important to notice is that
\begin{equation*}
	L_{s,\sigma,W}^{\tau}=\big(L_{s,\sigma,W}^{\tau}P_{\tau}\big)P_{\tau}^{-1}: L^2(\Sigma)\rightarrow L^2(\Sigma),
\end{equation*}
is trace class by Proposition \ref{prop5}, and the same goes for the composition $P_{\tau}^{-1}L_{s,\sigma,W}^{\tau}P_{\tau}$.
\begin{prop}\label{prop6} The integral operator $J_{s,\sigma,W}^{\tau}:=P_{\tau}^{-1}L_{s,\sigma,W}^{\tau}P_{\tau}:L^2(\Sigma)\rightarrow L^2(\Sigma)$ is trace class for every $(s,\tau)\in\mathbb{R}\times(0,\infty)$.
\end{prop}
\begin{proof} The kernel of $J_{s,\sigma,W}^{\tau}$ equals
\begin{align}
	J_{s,\sigma,W}^{\tau}(\lambda,\xi)\,=&\,\,\frac{1}{(2\pi)^2}\int_{-\infty}^{\infty}\oint_{\Gamma}\e^{\frac{\tau}{4}\lambda^2-\lambda(s+t)-\frac{\tau}{2}\zeta^2+\zeta(s+t)+\frac{\tau}{4}\xi^2}\frac{W(\lambda)}{W(\zeta)}\frac{\d\zeta\,\d\sigma(t)}{(\lambda-\zeta)(\zeta-\xi)}\label{a17}\\
	=&\,\,\oint_{\Gamma}A_{s,\sigma,W}^{\tau}(\lambda,\zeta)B^{\tau}(\zeta,\xi)\d\zeta,\ \ \ (\lambda,\xi)\in\Sigma^2,\nonumber
\end{align}
where the kernels
\begin{equation}\label{a18}
	A_{s,\sigma,W}^{\tau}(\lambda,\zeta):=\frac{1}{2\pi}\frac{\e^{\frac{\tau}{4}\lambda^2-\lambda s-\frac{\tau}{4}\zeta^2+\zeta s}}{\lambda-\zeta}\frac{W(\lambda)}{W(\zeta)}\left[\int_{-\infty}^{\infty}\e^{-t(\lambda-\zeta)}\d\sigma(t)\right],\ \ \ \ \ B^{\tau}(\zeta,\xi):=\frac{1}{2\pi}\frac{\e^{-\frac{\tau}{4}\zeta^2+\frac{\tau}{4}\xi^2}}{\zeta-\xi},
\end{equation}
subject to the assumptions imposed in Corollary \ref{cor4}, satisfy, for all $(s,\tau)\in\mathbb{R}\times(0,\infty)$,
\begin{equation*}
	\int_{\Sigma}\oint_{\Gamma}\big|A_{s,\sigma,W}^{\tau}(\lambda,\zeta)\big|^2|\d\zeta|\,|\d\lambda|<\infty\ \ \ \ \textnormal{and}\ \ \ \ \oint_{\Gamma}\int_{\Sigma}\big|B^{\tau}(\zeta,\xi)\big|^2|\d\xi|\,|\d\zeta|<\infty.
\end{equation*}
Consequently, $J_{s,\sigma,W}^{\tau}(\lambda,\xi)$ constitutes a Hilbert-Schmidt composition kernel, and so the operator $J_{s,\sigma,W}^{\tau}$ with kernel $J_{s,\sigma,W}^{\tau}(\lambda,\xi)$ is trace class on $L^2(\Sigma)$. The proof is complete.
\end{proof}

What we have achieved thus far is the following chain of equalities, see \eqref{eq:main} for our starting point,
\begin{align}\label{a19}
	D_{\sigma,W}(s,\tau,z)=&\,\,\prod_{j=0}^{\infty}\big(1-z\lambda_j(K)\big)=\prod_{j=0}^{\infty}\big(1-z\lambda_j(\mathcal{F}L\mathcal{F}^{-1})\big)=\prod_{j=0}^{\infty}\big(1-z\lambda_j(L)\big)=\prod_{j=0}^{\infty}\big(1-z\lambda_j(LPP^{-1})\big)\nonumber\\
	%\det(I-z K_{s,\sigma,W}^{\tau}\upharpoonright_{L^2(s,\infty)})=\det(I-z\mathcal{F}L_{s,\sigma}^{\tau}\mathcal{F}^{-1}\upharpoonright_{L^2(\mathbb{R})})=\det(I-z L_{s,\sigma}^{\tau}\upharpoonright_{L^2(\Sigma)})\nonumber\\
	=&\,\,\prod_{j=0}^{\infty}\big(1-z\lambda_j(P^{-1}LP)\big)=\prod_{j=0}^{\infty}\big(1-z\lambda_j(J)\big)\ \ \ \ \ \ \forall\,(s,\tau,z)\in\mathbb{R}\times(0,\infty)\times\mathbb{C}.
	%\det(I-\lambda(L_{s,\sigma}^{\tau}P_{\tau})P_{\tau}^{-1}\upharpoonright_{L^2(\Sigma)})=\det(I-\lambda J_{s,\sigma}^{\tau}\upharpoonright_{L^2(\Sigma)}).
\end{align}
Here, for ease of presentation, $K=K_{s,\sigma,W}^{\tau},L=L_{s,\sigma,W}^{\tau}$ and $J=J_{s,\sigma,W}^{\tau},P=P_{\tau},P^{-1}=P_{\tau}^{-1}$ on their respective spaces and $\lambda_j(K),\ldots$ are their corresponding non-zero eigenvalues. Note that the second equality in \eqref{a19} is simply the line just above \eqref{a16}. The third equality is a consequence of Sylvester's determinant identity, seeing that
\begin{equation*}
	K=\mathcal{F}\big(L\mathcal{F}^{-1}\big)\ \ \textnormal{on}\ L^2(\mathbb{R})\hspace{1cm}\textnormal{and}\ \ \ \ \ \ L=\big(L\mathcal{F}^{-1}\big)\mathcal{F}\ \ \textnormal{on}\ L^2(\Sigma)
\end{equation*}
are both trace class by Corollary \ref{cor4} and Proposition \ref{prop5}, respectively. The fifth equality follows by similar logic, for
\begin{equation*}
	L=(LP)P^{-1}\ \ \textnormal{on}\ L^2(\Sigma)\hspace{1cm}\textnormal{and}\ \ \ \ \ \ J=P^{-1}(LP)\ \ \textnormal{on}\ L^2(\Sigma)
\end{equation*}
are also trace class by Propositions \ref{prop5},\ref{prop6}. While \eqref{a19} is useful in the analysis of $D_{\sigma,W}(s,\tau,z)$ the kernel \eqref{a17} does not yet display integrable structures, either of classical or generalised type, cf. \cite{IIKS}. The route to those, however, is short. First, replace $J_{s,\sigma,W}^{\tau}$ on $L^2(\Sigma)$ by
\begin{equation*}
	J_{s,\sigma,W}^{\tau,\textnormal{ext}}:L^2(\gamma)\rightarrow L^2(\gamma),\ (J_{s,\sigma,W}^{\tau,\textnormal{ext}}f)(\lambda)=\int_{\gamma}J_{s,\sigma,W}^{\tau,\textnormal{ext}}(\lambda,\xi)f(\xi)\d \xi,\ J_{s,\sigma,W}^{\tau,\textnormal{ext}}(\lambda,\xi):=J_{s,\sigma,W}^{\tau}(\lambda,\xi)\chi_{\Sigma}(\lambda)\chi_{\Sigma}(\xi),
\end{equation*}
where the oriented contour $\gamma\subset\mathbb{C}$, equipped with the arc-length measure, is given by the disjoint union $\gamma:=\Gamma\sqcup\Sigma$. Evidently, \eqref{a19} is unaffected by this extension and therefore one has
\begin{equation*}
	D_{\sigma,W}(s,\tau,z)=\prod_{j=0}^{\infty}\Big(1-z\lambda_j\big(J_{s,\sigma,W}^{\tau,\textnormal{ext}}\big)\Big)=\prod_{j=0}^{\infty}\Big(1-z\lambda_j\big(A_{s,\sigma,W}^{\tau,\textnormal{ext}}B^{\tau,\textnormal{ext}}\big)\Big)
	%\det(I-\lambda J_{s,\sigma}^{\tau,\textnormal{ext}}\upharpoonright_{L^2(\gamma)})=\det(I-\lambda A_{s,\sigma}^{\tau,\textnormal{ext}}B_{s,\sigma}^{\tau,\textnormal{ext}}\upharpoonright_{L^2(\gamma)}),
\end{equation*}
where, compare the proof workings of Proposition \ref{prop5},
\begin{align*}
	A_{s,\sigma,W}^{\tau,\textnormal{ext}}:&\,\,L^2(\gamma)\rightarrow L^2(\gamma),\ \ \ (A_{s,\sigma,W}^{\tau,\textnormal{ext}}f)(\lambda)=\int_{\gamma}A_{s,\sigma,W}^{\tau,\textnormal{ext}}(\lambda,\zeta)f(\zeta)\d\zeta,\  A_{s,\sigma,W}^{\tau,\textnormal{ext}}(\lambda,\zeta):=A_{s,\sigma,W}^{\tau}(\lambda,\zeta)\chi_{\Sigma}(\lambda)\chi_{\Gamma}(\zeta),\\
	B^{\tau,\textnormal{ext}}:&\,\,L^2(\gamma)\rightarrow L^2(\gamma),\ \ \ (B^{\tau,\textnormal{ext}}f)(\zeta)=\int_{\gamma}B^{\tau,\textnormal{ext}}(\zeta,\xi)f(\xi)\d\xi,\ \ \ \ B^{\tau,\textnormal{ext}}(\zeta,\xi):=B^{\tau}(\zeta,\xi)\chi_{\Gamma}(\zeta)\chi_{\Sigma}(\xi).
\end{align*}
The operators $A_{s,\sigma,W}^{\tau,\textnormal{ext}},B_{s,\sigma}^{\tau,\textnormal{ext}}$ are Hilbert-Schmidt operators on $L^2(\gamma)$ by the proof workings of Proposition \ref{prop6}, and, more importantly, they are nilpotent operators, i.e.
\begin{equation}\label{a20}
	A_{s,\sigma,W}^{\tau,\textnormal{ext}}A_{s,\sigma,W}^{\tau,\textnormal{ext}}=0\ \ \ \ \textnormal{and}\ \ \ \ \ B^{\tau,\textnormal{ext}}B^{\tau,\textnormal{ext}}=0,
\end{equation}
are valid on $L^2(\gamma)$, because $\Gamma\cap\Sigma=\emptyset$. In addition we record the following result.
\begin{prop}\label{cooly} Under the assumptions of Corollary \ref{cor4} and assuming we strengthen \eqref{eq:Introdecay} to
\begin{equation}\label{a21}
	\e^{\frac{\tau}{4}\lambda^2}W(\lambda)=\mathcal{O}\big(\e^{-\varpi|\lambda|}\big),\ \ \ |\lambda|\rightarrow\infty,\ \ \lambda\in\mathcal{V},
\end{equation}
the integral operators $A=A_{s,\sigma,W}^{\tau,\textnormal{ext}}$ and $B=B^{\tau,\textnormal{ext}}$ on $L^2(\gamma)$ are trace class for every $(s,\tau)\in\mathbb{R}\times(0,\infty)$.
\end{prop}
\begin{proof} Using a ghost contour $\Sigma'$, another straight line oriented upwards and placed in-between $\Gamma$ and $\Sigma$, say, it is standard to show that $B$ with the above kernel is trace class on $L^2(\gamma\sqcup\Sigma')$, for it admits a suitable Hilbert-Schmidt factorisation. A similar argument for $A$ is seemingly not as straightforward, so we altogether argue differently and rely on \eqref{a21}. In detail, since isomorphically $L^2(\gamma)\simeq L^2(\Gamma)\oplus L^2(\Sigma)$, we can think of $A$ and $B$ as acting on the direct sum Hilbert space via the matrix kernels
\begin{equation*}
	\mathcal{A}(\lambda,\mu)=\begin{bmatrix}0 & 0\\ A_{s,\sigma,W}^{\tau}(\lambda,\mu) & 0\end{bmatrix}\ \ \ \ \ \ \textnormal{and}\ \ \ \ \ \ \mathcal{B}(\lambda,\mu)=\begin{bmatrix}0 & B^{\tau}(\lambda,\mu)\\ 0 & 0\end{bmatrix}.
\end{equation*}
Here, the maps
\begin{equation*}
	(\Sigma,\Gamma)\ni (\lambda,\mu)\mapsto A_{s,\sigma,W}^{\tau}(\lambda,\mu)\hspace{1cm}\textnormal{and}\hspace{1cm}(\Gamma,\Sigma)\ni (\lambda,\mu)\mapsto B_{s,\sigma}^{\tau}(\lambda,\mu),
\end{equation*}
are both continuously differentiable and square-integrable, compare the proof workings of Proposition \ref{prop6}. What's more, by \eqref{a21}, our previous analyticity assumptions placed on $W$, and the assumption on the placement of the contours $\Sigma,\Gamma$, there exists $R>0$ so that for all $\mu\in\Gamma$ and for all $\lambda\in\Sigma$ with $|\lambda|>R$,
\begin{equation}\label{a22}
	\max\big\{\big|A_{s,\sigma,W}^{\tau}(\lambda,\mu)\big|,\big|\partial_{\lambda}A_{s,\sigma,W}^{\tau}(\lambda,\mu)\big|,\big|\partial_{\mu}A_{s,\sigma,W}^{\tau}(\lambda,\mu)\big|\big\}\leq C\e^{-\alpha|\lambda|},
\end{equation}
with some $C=C(s,\tau,W)>0$ and $\alpha=\alpha(W,\tau)>0$. Likewise, and independent of \eqref{a21}, for all $\lambda\in\Gamma$ and $\mu\in\Sigma$ with $|\mu|>R$,
\begin{equation}\label{a23}
	\max\big\{\big|B^{\tau}(\lambda,\mu)\big|,\big|\partial_{\lambda}B^{\tau}(\lambda,\mu)\big|,\big|\partial_{\mu}B^{\tau}(\lambda,\mu)\big|\big\}\leq C\e^{-|\mu|},
\end{equation}
with another $C=C(\tau)>0$. Estimates \eqref{a22} and \eqref{a23} are sufficient to deduce that $A$ and $B$ are trace class on $L^2(\gamma)$, for every $(s,\tau)\in\mathbb{R}\times(0,\infty)$; see Theorem \ref{neat} in Appendix \ref{appA}. The proof is complete.
\end{proof}
Equipped with Proposition \ref{cooly}, \eqref{a19}, and \eqref{a20}, we can now derive the following useful result.

\begin{prop}\label{prop7} Under the assumptions of Corollary \ref{cor4} and Proposition \ref{cooly}, for any $(s,\tau,z)\in\mathbb{R}\times(0,\infty)\times\mathbb{C}$, using an arbitrary but fixed  branch for $z^{\frac{1}{2}}$,
\begin{equation}\label{a24}
	D_{\sigma,W}(s,\tau,z)=\det\big(I-z^{\frac{1}{2}}(A_{s,\sigma,W}^{\tau,\textnormal{ext}}+B^{\tau,\textnormal{ext}})\upharpoonright_{L^2(\gamma)}\!\big).
\end{equation}
\end{prop}
\begin{proof} One starts by noticing that \eqref{a20} implies the following factorisation identity on $L^2(\gamma)$,
\begin{equation}\label{a25}
	(I+z^{\frac{1}{2}}A_{s,\sigma,W}^{\tau,\textnormal{ext}})\big(I-z^{\frac{1}{2}}(A_{s,\sigma,W}^{\tau,\textnormal{ext}}+B^{\tau,\textnormal{ext}})\big)(I+z^{\frac{1}{2}}B^{\tau,\textnormal{ext}})=I-z A_{s,\sigma,W}^{\tau,\textnormal{ext}}B^{\tau,\textnormal{ext}}=I-z J_{s,\sigma,W}^{\tau,\textnormal{ext}}.
\end{equation}
But $J=J_{s,\sigma,W}^{\tau,\textnormal{ext}},A=A_{s,\sigma,W}^{\tau,\textnormal{ext}}$ and $B=B^{\tau,\textnormal{ext}}$ are trace class on $L^2(\gamma)$, so we have by \cite[Theorem $3.10.4$]{S} that
\begin{equation*}
	D_{\sigma,W}(s,\tau,z)\stackrel[\eqref{a25}]{\eqref{a19}}{=}\det\big(I-z^{\frac{1}{2}}(A_{s,\sigma,W}^{\tau,\textnormal{ext}}+B^{\tau,\textnormal{ext}})\upharpoonright_{L^2(\gamma)}\!\big),
\end{equation*}
since, by \eqref{a20} and \cite[$(3.10.38)$]{S},
\begin{equation*}
	\det\big(I+z^{\frac{1}{2}}A_{s,\sigma,W}^{\tau,\textnormal{ext}}\upharpoonright_{L^2(\gamma)}\big)=1,\ \ \ \ \ \textnormal{and}\ \ \ \ \ \ \det\big(I+z^{\frac{1}{2}}B^{\tau,\textnormal{ext}}\upharpoonright_{L^2(\gamma)}\big)=1.
\end{equation*}
The proof is complete.
\end{proof}

At this point of our calculation, the desired Riemann-Hilbert characterisation of $D_{\sigma,W}(s,\tau,z)$ finally emerges. Indeed, the kernel of the operator $C_{s,\sigma,W}^{\tau}:=A_{s,\sigma,W}^{\tau,\textnormal{ext}}+B^{\tau,\textnormal{ext}}$ appearing in Proposition \ref{prop7} equals
\begin{equation}\label{a26}
	C_{s,\sigma,W}^{\tau}(\lambda,\xi):=\frac{1}{2\pi}\int_{-\infty}^{\infty}\bigg(\e^{\psi(\lambda,s+t)-\psi(\xi,s+t)}\frac{W(\lambda)}{W(\xi)}\chi_{\Sigma}(\lambda)\chi_{\Gamma}(\xi)+\e^{-\psi(\lambda,0)+\psi(\xi,0)}\chi_{\Gamma}(\lambda)\chi_{\Sigma}(\xi)\bigg)\frac{\d\sigma(t)}{\lambda-\xi},
\end{equation}
where we employ the shorthand 
\begin{equation*}
	\psi(\lambda,x):=\frac{\tau}{4}\lambda^2-\lambda x,\ \ \ \lambda\in\mathbb{C},\ \ x\in\mathbb{R}.
\end{equation*}
The structure of $C_{s,\sigma,W}^{\tau}(\lambda,\xi)$ on display in \eqref{a26}, being of generalised integrable type, motivates the following Definition, compare \cite[page $1522-1523$]{BCT}.
\begin{notation}\label{not1} We use $M_i(\zeta)\otimes K_j(\zeta)$, for $i,j=1,2$, to denote the $\gamma\ni\zeta$-parametric family of rank one integral operators on $L^2(\mathbb{R},\d\sigma)$\footnote{they are of rank one provided $\omega>\max\{|\textnormal{Re}(\lambda)|,|\textnormal{Re}(\zeta)|\}$ for all $(\lambda,\zeta)\in\Sigma\times\Gamma$. So, in particular for $\omega>0$ sufficiently large, which is our standing assumption in \eqref{a1}.} with kernels
\begin{equation*}
	\big(M_i(\zeta)\otimes K_j(\zeta)\big)(x,y):=m_i(\zeta|x)k_j(\zeta|y),\ \ \ \ x,y\in\mathbb{R}.
\end{equation*}
Here we use the following functions,
\begin{align*}
	k_1(\zeta|y):=&\,\frac{1}{2\pi}\e^{\psi(\zeta,s+y)}W(\zeta)\chi_{\Sigma}(\zeta),\ \ \ \ m_1(\zeta|x):=\e^{-\psi(\zeta,s+x)}\frac{\chi_{\Gamma}(\zeta)}{W(\zeta)},\\
	k_2(\zeta|y):=&\,\,\frac{1}{2\pi}\e^{-\psi(\zeta,0)}\chi_{\Gamma}(\zeta),\hspace{1.4cm}m_2(\zeta|x):=\e^{\psi(\zeta,0)}\chi_{\Sigma}(\zeta),
\end{align*}
and these choices are motivated by the fact that $C_{s,\sigma,W}^{\tau}(\lambda,\xi)$ equals
\begin{equation}\label{e42}
	C_{s,\sigma,W}^{\tau}(\lambda,\xi)=\int_{-\infty}^{\infty}\big(k_1(\lambda|t)m_1(\xi|t)+k_2(\lambda|t)m_2(\xi|t)\big)\frac{\d\sigma(t)}{\lambda-\xi},\ \ \ \ \ (\lambda,\xi)\in\gamma^2.
\end{equation}
\end{notation}

\begin{notation}[see page $1522-1523$ in \cite{BCT}] For $\nu\in\mathbb{N}$ we consider the direct sum Hilbert space
\begin{equation*}
	\mathcal{H}_{\nu}:=\bigoplus_{j=1}^{\nu}L^2(\mathbb{R},\d\sigma)=\Big\{(f_1,\ldots,f_{\nu})^{\top}\in\mathbb{C}^{\nu\times 1}:\,f_j\in L^2(\mathbb{R},\d\sigma)\Big\},
\end{equation*}
with its standard inner product and induced norm. The identity operator on $\mathcal{H}_{\nu}$ is denoted by $I_{\nu}$. We let $\mathcal{I}_2(\mathcal{H}_{\nu})$ denote the space of Hilbert-Schmidt integral operators on $\mathcal{H}_{\nu}$ of the form
\begin{equation*}
	(Af)(x)=\int_{-\infty}^{\infty}K_A(x,y)f(y)\d\sigma(y),
\end{equation*}
with $\nu\times\nu$ matrix-valued kernel $K_A\in L^2_{\nu\times\nu}(\mathbb{R}^2,\d\sigma\otimes\d\sigma)$. In addition, we let $\mathcal{I}_1(\mathcal{H}_{\nu})\subset\mathcal{I}_2(\mathcal{H}_{\nu})$ denote the space of trace class integral operators on $\mathcal{H}_{\nu}$. Lastly, the composition $A\circ B$ in $\mathcal{I}_2(\mathcal{H}_{\nu})$ is defined in terms of its $\nu\times\nu$ matrix-valued kernel
\begin{equation*}
	K_{A\circ B}\,(x,y):=\int_{-\infty}^{\infty}K_A(x,u)K_B(u,y)\d\sigma(u).
\end{equation*}
\end{notation}

\begin{definition}[see page $1522-1523$ in \cite{BCT}] Suppose $A=A(\zeta)\in\mathcal{I}_2(\mathcal{H}_{\nu})$ depends on an auxiliary variable $\zeta\in\Omega$ where $\Omega\subset\mathbb{C}$ is some fixed region. We say that $A$ is an analytic integral operator if its kernel $K_A(\zeta|x,y)$ has the following two properties:
\begin{enumerate}
	\item[(1)] $\zeta\mapsto K_A(\zeta|x,y)$ is analytic in $\Omega$, pointwise in $(x,y)\in\mathbb{R}^2$ almost everywhere.
	\item[(2)] $(x,y)\mapsto K_A(\zeta|x,y)$ is in $L^2_{\nu\times \nu}(\mathbb{R}^2,\d\sigma\otimes\d\sigma)$, for any $\zeta\in\Omega$.
\end{enumerate}
Also, if $\Sigma\subset\Omega$ is an oriented contour that consists of a finite union of smooth oriented curves in $\mathbb{CP}^1$ with finitely many self-intersections, then we say that an analytic in $\zeta\in\Omega\setminus\Sigma$ integral operator $A(\zeta)\in\mathcal{I}_2(\mathcal{H}_{\nu})$ admits continuous boundary values $A_{\pm}(\zeta)\in\mathcal{I}_2(\mathcal{H}_{\nu})$ on $\Sigma'\subset\Sigma$ with kernels $K_{A_{\pm}}(\zeta|x,y)$ if
\begin{enumerate}
	\item[(3)] $\zeta\mapsto K_{A_{\pm}}(\zeta|x,y)$ is continuous on $\Sigma'$, pointwise in $(x,y)\in\mathbb{R}^2$ almost everywhere.
	\item[(4)] the non-tangential limits
	\begin{equation*}
		\lim_{\lambda\rightarrow\zeta} K_A(\lambda|x,y)=K_{A_{\pm}}(\zeta|x,y),\ \ \ \ \lambda\in\pm\,\textnormal{side of}\ \Sigma'\ \textnormal{at}\ \zeta,
	\end{equation*}
	exist, pointwise in $(x,y)\in\mathbb{R}^2$ almost everywhere.
\end{enumerate}
\end{definition}
We now formulate the operator-valued Riemann-Hilbert problem that underwrites the Fredholm determinant of $A_{s,\sigma,W}^{\tau,\textnormal{ext}}+B^{\tau,\textnormal{ext}}$ in \eqref{a24}.
\begin{problem}\label{master} Let $(s,\tau,z)\in\mathbb{R}\times(0,\infty)\times\mathbb{C}$ and $\omega>0$ sufficiently large. Determine an integral operator $X(\zeta)=X(\zeta;s,\tau,z,\sigma,W)$ such that
\begin{enumerate}
	\item[(1)] $X(\zeta)=I_2+X_0(\zeta)$ where $X_0(\zeta)\in\mathcal{I}_1(\mathcal{H}_2)$ is analytic in $\mathbb{C}\setminus\gamma\ni\zeta$ and has kernel $X_0(\zeta|x,y)$. 
	\item[(2)] $X_0(\zeta)$ admits continuous boundary values $X_{0\pm}(\zeta)\in\mathcal{I}_1(\mathcal{H}_2)$ for $\zeta\in\gamma$, oriented as shown in Figure \ref{fig1}. These boundary values are such that $X_{\pm}(\zeta):=I_2+X_{0\pm}(\zeta),\zeta\in\gamma$ satisfy the jump condition $X_+(\zeta)=X_-(\zeta)\circ G(\zeta)$ with
	\begin{equation}\label{e43}
		G(\zeta)=I_2+2\pi\im z^{\frac{1}{2}}\begin{bmatrix}M_1(\zeta)\otimes K_1(\zeta) & M_1(\zeta)\otimes K_2(\zeta)\\ M_2(\zeta)\otimes K_1(\zeta) & M_2(\zeta)\otimes K_2(\zeta)\end{bmatrix}.
	\end{equation}
	\item[(3)] Writing $X_0(\zeta|x,y)=[X_0^{ij}(\zeta|x,y)]_{i,j=1}^2$ entry-wise, there exist $c=c(s,\tau,z,\sigma,W)>0$ and $d=d(W)>0$ such that for $\zeta\in\mathbb{C}\setminus\gamma$,
	\begin{equation}\label{e44}
		\|X_0(\zeta|x,y)\|:=\max_{i,j=1,2}\big|X_0^{ij}(\zeta|x,y)\big|\leq\frac{c\,\e^{d(|x|+|y|)}}{\textnormal{dist}(\zeta,\gamma)},
	\end{equation}
	uniformly in $(x,y)\in\mathbb{R}^2$.
\end{enumerate}
\end{problem}
We begin by arguing that properties $(1)-(3)$ in RHP \ref{master} determine its solution uniquely, provided the same problem is solvable.
\begin{prop}\label{prop8} The operator-valued RHP \ref{master}, if solvable, is uniquely solvable.
\end{prop}
\begin{proof} If $X(\zeta)$ solves RHP \ref{master}, then the associated Fredholm determinant on $\mathcal{H}_2$, i.e.
\begin{equation*}
	d_X(\zeta):=\det(I_2+X_0(\zeta)\upharpoonright_{\mathcal{H}_2}),\ \ \ \zeta\in\mathbb{C}\setminus\gamma
\end{equation*}
is well-defined for all $(s,\tau,z)\in\mathbb{R}\times(0,\infty)\times\mathbb{C}$ by property $(1)$ and $(3)$, assuming $\omega>d$. Moreover, analyticity of $X_0(\zeta)\in\mathcal{I}_1(\mathcal{H}_2)$ away from $\gamma$ yields analyticity of $\zeta\mapsto d_X(\zeta)$ away from $\gamma$, by Morera's and Fubini's theorem. What's more, property $(2)$ in RHP \ref{master} and the dominated convergence theorem say
\begin{equation*}
	d_{X\pm}(\zeta):=\lim_{\lambda\rightarrow\zeta}d_X(\lambda)=\det(I_2+X_{0\pm}(\zeta)\upharpoonright_{\mathcal{H}_2}),\ \ \ \ \lambda\in\pm\,\textnormal{side of}\ \Sigma'\ \textnormal{at}\ \zeta.
\end{equation*}
However, using property $(2)$ again and writing $G(\zeta)=I_2+G_0(\zeta)$, we have $G_0(\zeta)\in\mathcal{I}_1(\mathcal{H}_2)$ for large $\omega>0$, and an explicit computation based on Notation \ref{not1}, while exploiting continuity of the underlying kernel functions, reveals
\begin{equation}\label{e45}
	\tr_{\mathcal{H}_2}G_0(\zeta)=0\ \ \ \textnormal{and}\ \ \ G_0(\zeta)\circ G_0(\zeta)=0\in\mathcal{I}_1(\mathcal{H}_2).
\end{equation}
Consequently, for all $\zeta\in\gamma$,
\begin{equation*}
	\det(I_2+G_0(\zeta)\upharpoonright_{\mathcal{H}_2})=1,
\end{equation*}
by the ordinary Plemelj-Smithies formula \cite[$(3.10.38)$]{S}. At this point we utilise \cite[$(3.10.19)$]{S}, while exploiting condition $(2)$ in RHP \ref{master},
\begin{align*}
	d_{X+}(\zeta)=&\,\det(I_2+X_{0+}(\zeta)\upharpoonright_{\mathcal{H}_2})=\det\big((I_2+X_{0-}(\zeta))\circ (I_2+G_0(\zeta))\upharpoonright_{\mathcal{H}_2}\big)\\
	=&\,\det(I_2+X_{0-}(\zeta)\upharpoonright_{\mathcal{H}_2})\det(I_2+G_0(\zeta)\upharpoonright_{\mathcal{H}_2})=d_{X-}(\zeta)%=d_{X-}(\zeta)\exp\left[-\tr_{\mathcal{H}_2}\big(X_{0+}(\zeta)-X_{0-}(\zeta)\big)\right]
	\ \ \forall\,\zeta\in\gamma.
\end{align*}
Thus, $\zeta\mapsto d_X(\zeta)$ extends to an entire function which is normalised to one at $\zeta=\infty$ by \eqref{e44}, for large $\omega>0$. So, $d_X(\zeta)\equiv 1$ which yields that any solution $X(\zeta)=I_2+X_0(\zeta),\zeta\in\mathbb{C}\setminus\gamma$ of RHP \ref{master} is invertible, see \cite[Theorem $3.10.5$]{S}. Now suppose two such solutions, $X_1(\zeta)$ and $X_2(\zeta)$, are given, then
\begin{equation*}
	Y(\zeta):=X_1(\zeta)\circ\big(X_2(\zeta)\big)^{-1}=I_2+Y_0(\zeta),\ \ \zeta\in\mathbb{C}\setminus\gamma,
\end{equation*}
has $Y_0(\zeta)\in\mathcal{I}_1(\mathcal{H}_2)$ and $Y_0(\zeta)$ is analytic for $\zeta\in\mathbb{C}\setminus\gamma$, both by property $(1)$ in RHP \ref{master}. Also, $Y_0(\zeta)$ admits continuous boundary values $Y_{0\pm}(\zeta)$ for $\zeta\in\gamma$ and so $Y_{\pm}(\zeta):=I_2+Y_{0\pm}(\zeta),\zeta\in\gamma$ satisfies $Y_+(\zeta)=Y_-(\zeta)$, both by property $(2)$ in RHP \ref{master}. Lastly, by property $(3)$ in RHP \ref{master}, the kernel entries $Y_0^{ij}(\zeta|x,y)$ decay to zero as $|\zeta|\rightarrow\infty$, pointwise in $(x,y)\in\mathbb{R}^2$ almost everywhere. So, $Y(\zeta)\equiv I_2$ and unicity is therefore established.
\end{proof}

To establish solvability of RHP \ref{master}, we will choose $z\in\mathbb{C}$ sufficiently small in modulus so that 
\begin{equation}\label{e46}
	I-z^{\frac{1}{2}}C_{s,\sigma,W}^{\tau}%,\hspace{1cm}\textnormal{where}\hspace{1cm}C_{s,\sigma}^{\tau}=A_{s,\sigma}^{\tau,\textnormal{ext}}+B_{s,\sigma}^{\tau,\textnormal{ext}}
\end{equation}
is invertible on $L^2(\gamma)$ by the Neumann series.
\begin{theo}\label{theo1} Let $z\in\mathbb{C}$ be sufficiently small in modulus such that \eqref{e46} is invertible on $L^2(\gamma)$, for all $(s,\tau)\in\mathbb{R}\times(0,\infty)$, and $\omega>0$ sufficiently large. Consider the integral operator
\begin{equation}\label{e47}
	X(\zeta)=I_2+z^{\frac{1}{2}}\int_{\gamma}\begin{bmatrix}N_1(\eta)\otimes K_1(\eta) & N_1(\eta)\otimes K_2(\eta)\smallskip\\ N_2(\eta)\otimes K_1(\eta) & N_2(\eta)\otimes K_2(\eta)\end{bmatrix}\frac{\d\eta}{\eta-\zeta},\ \ \ \zeta\in\mathbb{C}\setminus\gamma,
\end{equation}
where $N_i(\eta)\otimes K_j(\eta)$, for $i,j=1,2$, denotes the $\eta$-parametric family of rank one integral operators on $L^2(\mathbb{R},\d\sigma)$ with kernels $(N_i(\eta)\otimes K_j(\eta))(x,y)=n_i(\eta|x)k_j(\eta|y)$. The functions $k_j(\cdot|\cdot)$ are as in Notation \ref{not1} and $n_i(\cdot|\cdot)$ are determined through the solution of the integral equation
\begin{equation}\label{e48}
	n_i(\eta|x)-z^{\frac{1}{2}}\int_{\gamma}C_{s,\sigma,W}^{\tau}(\xi,\eta)n_i(\xi|x)\d\xi=m_i(\eta|x),\ \ \ \ (\eta,x)\in\gamma\times\mathbb{R},\ \ i=1,2.
\end{equation}
Then \eqref{e47} solves RHP \ref{master}, under the assumptions of Corollary \ref{cor4} and Proposition \ref{cooly}.
\end{theo}
\begin{proof} The right-hand side of \eqref{e47} involves the kernel functions, for $i,j=1,2$,
\begin{equation*}
	X_0^{ij}(\zeta|x,y):=z^{\frac{1}{2}}\int_{\gamma}n_i(\eta|x)k_j(\eta|y)\frac{\d\eta}{\eta-\zeta},\ \ \ \zeta\in\mathbb{C}\setminus\gamma,\ \ (x,y)\in\mathbb{R}^2.
\end{equation*}
Assuming the unique solvability of \eqref{e48}, the boundedness of the inverse of \eqref{e46} yields at once
\begin{equation*}
	\|n_i(\cdot|x)\|_{L^2(\gamma)}\leq c_{i}\|m_i(\cdot|x)\|_{L^2(\gamma)},\ \ \ c_{i}=c_{i}(s,\tau,z,\sigma,W)>0,
\end{equation*}
and thus by Cauchy-Schwarz inequality, with some $d=d(W)>0$, and uniformly in $(x,y)\in\mathbb{R}^2$
\begin{equation*}
	|X_0^{ij}(\zeta|x,y)|\leq\frac{c_{i}\sqrt{|z|}}{\textnormal{dist}(\zeta,\gamma)}\|m_i(\cdot|x)\|_{L^2(\gamma)}\|k_j(\cdot|y)\|_{L^2(\gamma)}\leq\frac{c_{ij}}{\textnormal{dist}(\zeta,\gamma)}\e^{d(|x|+|y|)},\ \ \ c_{ij}=c_{ij}(s,\tau,z,\sigma,W)>0.
\end{equation*}
So, condition $(3)$ in RHP \ref{master} is indeed fulfilled and the same proves in particular that, for large $\omega>0$, $(x,y)\mapsto X_0(\zeta|x,y)$ is in $L^2_{2\times 2}(\mathbb{R}^2,\d\sigma\otimes\d\sigma)$ for any $\zeta\in\mathbb{C}\setminus\gamma$, i.e. $X_0(\zeta)$ with kernel $X_0(\zeta|x,y)$ is in $\mathcal{I}_2(\mathcal{H}_2)$, again for $\zeta\in\mathbb{C}\setminus\gamma$. Next, by regularity properties of $\gamma\ni\eta\mapsto m_i(\eta|x)$ and $\gamma\ni\eta\mapsto k_j(\eta|y)$, the Neumann series applied to inverse of \eqref{e46} shows that $\eta\mapsto n_i(\eta|x)k_j(\eta|y)$ are surely H\"older continuous on $\gamma$, for every $(x,y)\in\mathbb{R}^2$ and $i,j=1,2$. Consequently, by the Plemelj-Sokhotski theorem, $\zeta\mapsto X_0^{ij}(\zeta|x,y)$ are all analytic in $\zeta\in\mathbb{C}\setminus\gamma$ for every $(x,y)\in\mathbb{R}^2$ and so the integral term in the right-hand side of \eqref{e47} constitutes indeed an analytic integral operator in $\zeta\in\mathbb{C}\setminus\gamma$. As for the outstanding trace class property of $X_0(\zeta)$ listed under property $(1)$, we observe that $(x,y)\mapsto X_0^{ij}(\zeta|x,y)$ are actually smooth on $\mathbb{R}^2$, for any fixed $\zeta\in\mathbb{C}\setminus\gamma$, and $X_0^{ij}(\zeta|x,y),\partial_x X_0^{ij}(\zeta|x,y),\partial_y X_0^{ij}(\zeta|x,y)$ grow at most exponentially as $|x|,|y|\rightarrow\infty$. Thus, for sufficiently large $\omega>0$, $X_0(\zeta)\in\mathcal{I}_1(\mathcal{H}_2)$ by Theorem \ref{neat}. This concludes the proof of condition $(1)$ in RHP \ref{master}. For the remaining condition $(2)$, we argue that the boundary values $X_{0\pm}(\zeta|x,y)$ on $\gamma$ not only exist by the Plemelj-Sokhotski theorem, but they are themselves smooth as functions of $(x,y)$, for fixed $\zeta\in\gamma$. This follows from the Plemelj-Sokhotski formula, which evaluates $X_{0\pm}(\zeta|x,y)$ in terms of a Cauchy principal value integral, and thus regularity properties of such integrals can be exploited. Furthermore, the relevant principal value integrals grow at most exponentially as $|x|,|y|\rightarrow\infty$, and so we deduce $X_{0\pm}(\zeta)\in\mathcal{I}_1(\mathcal{H}_2)$ for $\zeta\in\gamma$, for sufficiently large $\omega>0$, using once more Theorem \ref{neat}. One can now establish $X_+(\zeta)=X_-(\zeta)\circ G(\zeta)$ on $\gamma\ni\zeta$ with \eqref{e43} as follows. On one hand, using \eqref{e47},
\begin{equation}\label{e49}
	X_+(\zeta)-X_-(\zeta)=2\pi\im z^{\frac{1}{2}}\begin{bmatrix}N_1(\zeta)\otimes K_1(\zeta) & N_1(\zeta)\otimes K_2(\zeta)\smallskip\\ N_2(\zeta)\otimes K_1(\zeta) & N_2(\zeta)\otimes K_2(\zeta)\end{bmatrix},\ \ \zeta\in\gamma.
\end{equation}
On the other hand, from \eqref{e47} and \eqref{e43},
\begin{align}
	X_-(\zeta)\circ G(\zeta)&\,=X_-(\zeta)\circ\left\{I_2+2\pi\im z^{\frac{1}{2}}\begin{bmatrix}M_1(\zeta)\otimes K_1(\zeta) & M_1(\zeta)\otimes K_2(\zeta)\smallskip\\ M_2(\zeta)\otimes K_1(\zeta) & M_2(\zeta)\otimes K_2(\zeta)\end{bmatrix}\right\}\nonumber\\
	&\,=X_-(\zeta)+2\pi\im z^{\frac{1}{2}}\left\{I_2+z^{\frac{1}{2}}\int_{\gamma}\begin{bmatrix}N_1(\eta)\otimes K_1(\eta) & N_1(\eta)\otimes K_2(\eta)\smallskip\\ N_2(\eta)\otimes K_1(\eta) & N_2(\eta)\otimes K_2(\eta)\end{bmatrix}\frac{\d\eta}{\eta-\zeta_-}\right\}\nonumber\\
	&\hspace{3cm}\circ\begin{bmatrix}M_1(\zeta)\otimes K_1(\zeta) & M_1(\zeta)\otimes K_2(\zeta)\smallskip\\ M_2(\zeta)\otimes K_1(\zeta) & M_2(\zeta)\otimes K_2(\zeta)\end{bmatrix},\ \ \zeta\in\gamma.\label{e50}
\end{align}
where
\begin{align*}
	&\begin{bmatrix}N_1(\eta)\otimes K_1(\eta) & N_1(\eta)\otimes K_2(\eta)\smallskip\\ N_2(\eta)\otimes K_1(\eta) & N_2(\eta)\otimes K_2(\eta)\end{bmatrix}\circ\begin{bmatrix}M_1(\zeta)\otimes K_1(\zeta) & M_1(\zeta)\otimes K_2(\zeta)\smallskip\\ M_2(\zeta)\otimes K_1(\zeta) & M_2(\zeta)\otimes K_2(\zeta)\end{bmatrix}\\
	&\hspace{2cm}=(\eta-\zeta)C_{s,\sigma,W}^{\tau}(\eta,\zeta)\begin{bmatrix}N_1(\eta)\otimes K_1(\zeta) & N_1(\eta)\otimes K_2(\zeta)\smallskip\\ N_2(\eta)\otimes K_1(\zeta) & N_2(\eta)\otimes K_2(\zeta)\end{bmatrix},\ \ \ \ (\eta,\zeta)\in\gamma^2.
\end{align*}
What results from the latter in \eqref{e50} is the following identity
\begin{align}
	X_-(\zeta)\circ G(\zeta)=X_-(\zeta)&\,+2\pi\im z^{\frac{1}{2}}\begin{bmatrix}M_1(\zeta)\otimes K_1(\zeta) & M_1(\zeta)\otimes K_2(\zeta)\smallskip\\ M_2(\zeta)\otimes K_1(\zeta) & M_2(\zeta)\otimes K_2(\zeta)\end{bmatrix}\nonumber\\
	&\,+2\pi\im z\int_{\gamma}C_{s,\sigma,W}^{\tau}(\eta,\zeta)\begin{bmatrix}N_1(\eta)\otimes K_1(\zeta) & N_1(\eta)\otimes K_2(\zeta)\smallskip\\ N_2(\eta)\otimes K_1(\zeta) & N_2(\eta)\otimes K_2(\zeta)\end{bmatrix}\d\eta,\label{e51}
\end{align}
where, by \eqref{e48} written in operator-valued form,
\begin{equation*}
	z^{\frac{1}{2}}\int_{\gamma}C_{s,\sigma}^{\tau}(\eta,\zeta)N_i(\eta)\d\eta=N_i(\zeta)-M_i(\zeta),\ \ \ i=1,2,\ \ \ \zeta\in\gamma.
\end{equation*}
Inserting this into \eqref{e51}, the $M_i(\zeta)\otimes K_j(\zeta)$ contributing terms cancel and we are left with
\begin{equation*}
	X_-(\zeta)\circ G(\zeta)=X_-(\zeta)+2\pi\im z^{\frac{1}{2}}\begin{bmatrix}N_1(\zeta)\otimes K_1(\zeta) & N_1(\zeta)\otimes K_2(\zeta)\smallskip\\ N_2(\zeta)\otimes K_1(\zeta) & N_2(\zeta)\otimes K_2(\zeta)\end{bmatrix}\stackrel{\eqref{e49}}{=}X_+(\zeta),\ \ \zeta\in\gamma.
\end{equation*}
The proof of property $(2)$ in RHP \ref{master} is thus complete and so is the proof of the current Theorem.
\end{proof}
Few additional consequences come out of \eqref{e47}. These are summarised in the following corollary.
\begin{cor}\label{cor44} Subject to the assumptions stated in Theorem \ref{theo1}, let $X(\zeta)$ in \eqref{e47} denote the unique solution of RHP \ref{master}. Then the same $X(\zeta)$ is invertible on $\mathcal{H}_2$ with
\begin{equation}\label{e52}
	\big(X(\zeta)\big)^{-1}=I_2-z^{\frac{1}{2}}\int_{\gamma}\begin{bmatrix}M_1(\eta)\otimes L_1(\eta) & M_1(\eta)\otimes L_2(\eta)\smallskip\\ M_2(\eta)\otimes L_1(\eta) & M_2(\eta)\otimes L_2(\eta)\end{bmatrix}\frac{\d\eta}{\eta-\zeta},\ \ \ \zeta\in\mathbb{C}\setminus\gamma,
\end{equation}
where $M_i(\eta)\otimes L_j(\eta)$, for $i,j=1,2$, denotes the $\eta$-parametric family of rank one integral operators on $L^2(\mathbb{R},\d\sigma)$ with kernels $(M_i(\eta)\otimes L_j(\eta))(x,y)=m_i(\eta|x)\ell_j(\eta|y)$. The functions $m_i(\cdot|\cdot)$ are as in Notation \ref{not1} and $\ell_i(\cdot|\cdot)$ are determined through the solution of the integral equation
\begin{equation}\label{e53}
	\ell_i(\eta|y)-z^{\frac{1}{2}}\int_{\gamma}C_{s,\sigma,W}^{\tau}(\eta,\xi)\ell_i(\xi|y)\d\xi=k_i(\eta|y),\ \ \ \ \ \ (\eta,y)\in\gamma\times\mathbb{R},\ \ i=1,2.
\end{equation}
Furthermore, in terms of the following four vector-valued operators on $\mathcal{H}_2$ that depend on $\zeta\in\gamma$,
\begin{equation*}
	N(\zeta):=\big[N_1(\zeta),N_2(\zeta)\big]^{\top},\ \ M(\zeta):=\big[M_1(\zeta),M_2(\zeta)\big]^{\top},\ \ L(\zeta):=\big[L_1(\zeta),L_2(\zeta)\big],\ \ K(\zeta):=\big[K_1(\zeta),K_2(\zeta)\big],
\end{equation*}
we record the operator composition identities
\begin{equation}\label{e54}
	N(\zeta)=X(\zeta)\circ M(\zeta),\ \ \ \ \ L(\zeta)=K(\zeta)\circ\big(X(\zeta)\big)^{-1},\ \ \ \zeta\in\gamma.
\end{equation}
Here, the choice of boundary values $X_{\pm}(\zeta)$ for $X(\zeta)$ on $\gamma\ni\zeta$ does not matter and is therefore not indicated.
\end{cor}
\begin{proof} The workings in Proposition \ref{prop8} have shown that $X(\zeta)$ in \eqref{e47} is invertible on $\mathcal{H}_2$. So, denoting with $Y(\zeta)$ the right-hand side in \eqref{e52}, we find
\begin{equation*}
	X(\zeta)\circ Y(\zeta)=I_2+z^{\frac{1}{2}}\int_{\gamma}\big(\overline{X}(\eta)-\overline{Y}(\eta)\big)\frac{\d\eta}{\eta-\zeta}-z\iint_{\gamma^2}\overline{X}(\eta)\circ\overline{Y}(\xi)\frac{\d\eta}{\eta-\zeta}\frac{\d\xi}{\xi-\zeta},\ \ \ \zeta\in\mathbb{C}\setminus\gamma.
\end{equation*}
Here, $\overline{X}(\eta)$ and $\overline{Y}(\xi)$ denote the rank one, matrix-valued integrands in the right-hand sides of \eqref{e47} and \eqref{e52}. But, for any $(\eta,\xi)\in\gamma^2$,
\begin{equation*}
	\overline{X}(\eta)\circ\overline{Y}(\xi)=(\eta-\xi)C_{s,\sigma,W}^{\tau}(\eta,\xi)\begin{bmatrix}N_1(\eta)\otimes L_1(\xi) & N_1(\eta)\otimes L_2(\xi)\smallskip\\ N_2(\eta)\otimes L_1(\xi) & N_2(\eta)\otimes L_2(\xi)\end{bmatrix},
\end{equation*}
and so, using partial fractions as well as \eqref{e48} and \eqref{e53},
\begin{align*}
	z&\,\iint_{\gamma^2}\overline{X}(\eta)\circ\overline{Y}(\xi)\frac{\d\eta}{\eta-\zeta}\frac{\d\xi}{\xi-\zeta}=z\iint_{\gamma^2}\overline{X}(\eta)\circ\overline{Y}(\xi)\left(\frac{1}{\xi-\zeta}-\frac{1}{\eta-\zeta}\right)\frac{\d\eta\,\d\xi}{\eta-\xi}\\
	&\,=z\iint_{\gamma^2}C_{s,\sigma,W}^{\tau}(\eta,\xi)\begin{bmatrix}N_1(\eta)\otimes L_1(\xi) & N_1(\eta)\otimes L_2(\xi)\smallskip\\ N_2(\eta)\otimes L_1(\xi) & N_2(\eta)\otimes L_2(\xi)\end{bmatrix}\left(\frac{1}{\xi-\zeta}-\frac{1}{\eta-\zeta}\right)\d\eta\,\d\xi\\
	&\hspace{2cm}=z^{\frac{1}{2}}\int_{\gamma}\overline{X}(\eta)\frac{\d\eta}{\eta-\zeta}-z^{\frac{1}{2}}\int_{\gamma}\overline{Y}(\xi)\frac{\d\xi}{\xi-\zeta},\ \ \zeta\in\mathbb{C}\setminus\gamma.
\end{align*}
Consequently, $X(\zeta)\circ Y(\zeta)=I_2$ on $\mathcal{H}_2$ for all $\zeta\in\mathbb{C}\setminus\gamma$, i.e. $Y(\zeta)$ constitutes a right-inverse of $X(\zeta)$ and is therefore the inverse of $X(\zeta)$, as claimed in \eqref{e52}. To get to \eqref{e54}, we recall, from the proof workings in Theorem \ref{theo1},
\begin{equation}\label{e55}
	X_-(\zeta)\circ G(\zeta)=X_-(\zeta)+2\pi\im z^{\frac{1}{2}}\begin{bmatrix}N_1(\zeta)\otimes K_1(\zeta) & N_1(\zeta)\otimes K_2(\zeta)\smallskip\\ N_2(\zeta)\otimes K_1(\zeta) & N_2(\zeta)\otimes K_2(\zeta)\end{bmatrix},\ \ \zeta\in\gamma.
\end{equation}
Next, from \eqref{e45},
\begin{equation*}
	\big(G(\zeta)\big)^{-1}=I_2-2\pi\im z^{\frac{1}{2}}\begin{bmatrix}M_1(\zeta)\otimes K_1(\zeta) & M_1(\zeta)\otimes K_2(\zeta)\\ M_2(\zeta)\otimes K_1(\zeta) & M_2(\zeta)\otimes K_2(\zeta)\end{bmatrix},
\end{equation*}
and so, essentially repeating the steps around \eqref{e50},
\begin{equation}\label{e56}
	X_+(\zeta)\circ\big(G(\zeta)\big)^{-1}=X_+(\zeta)-2\pi\im z^{\frac{1}{2}}\begin{bmatrix}N_1(\zeta)\otimes K_1(\zeta) & N_1(\zeta)\otimes K_2(\zeta)\smallskip\\ N_2(\zeta)\otimes K_1(\zeta) & N_2(\zeta)\otimes K_2(\zeta)\end{bmatrix},\ \ \zeta\in\gamma.
\end{equation}
Thus, combining \eqref{e55} and \eqref{e56} with \eqref{e43},
\begin{equation*}
	X_{\pm}(\zeta)\circ\begin{bmatrix}M_1(\zeta)\otimes K_1(\zeta) & M_1(\zeta)\otimes K_2(\zeta)\\ M_2(\zeta)\otimes K_1(\zeta) & M_2(\zeta)\otimes K_2(\zeta)\end{bmatrix}=\begin{bmatrix}N_1(\zeta)\otimes K_1(\zeta) & N_1(\zeta)\otimes K_2(\zeta)\smallskip\\ N_2(\zeta)\otimes K_1(\zeta) & N_2(\zeta)\otimes K_2(\zeta)\end{bmatrix},\ \ \zeta\in\gamma,
\end{equation*}
which yields the first identity in \eqref{e54}, i.e. $X(\zeta)\circ M(\zeta)=N(\zeta),\zeta\in\gamma$. For the second identity we exploit \eqref{e52}, rather than \eqref{e47}, but the relevant steps are still like those surrounding \eqref{e49}$-$\eqref{e51}. Namely,
%\begin{equation*}
%	\big(X_+(\zeta)\big)^{-1}-\big(X_-(\zeta)\big)^{-1}=-2\pi\im\lambda^{\frac{1}{2}}\begin{bmatrix}M_1(\zeta)\otimes L_1(\zeta) & M_1(\zeta)\otimes L_2(\zeta)\smallskip\\ M_2(\zeta)\otimes L_1(\zeta) & M_2(\zeta)\otimes L_2(\zeta)\end{bmatrix},\ \ \zeta\in\gamma,
%\end{equation*}
%followed by
\begin{align}
	\big(G(\zeta)&\big)^{-1}\circ\big(X(\zeta)\big)^{-1}_-=\left\{I_2-2\pi\im z^{\frac{1}{2}}\begin{bmatrix}M_1(\zeta)\otimes K_1(\zeta) & M_1(\zeta)\otimes K_2(\zeta)\\ M_2(\zeta)\otimes K_1(\zeta) & M_2(\zeta)\otimes K_2(\zeta)\end{bmatrix}\right\}\circ\big(X(\zeta)\big)^{-1}_-\nonumber\\
	&\,=\big(X(\zeta)\big)^{-1}_--2\pi\im z^{\frac{1}{2}}\begin{bmatrix}M_1(\zeta)\otimes K_1(\zeta) & M_1(\zeta)\otimes K_2(\zeta)\\ M_2(\zeta)\otimes K_1(\zeta) & M_2(\zeta)\otimes K_2(\zeta)\end{bmatrix}\circ\bigg\{I_2\nonumber\\
	&\hspace{3.5cm}-z^{\frac{1}{2}}\int_{\gamma}\begin{bmatrix}M_1(\eta)\otimes L_1(\eta) & M_1(\eta)\otimes L_2(\eta)\smallskip\\ M_2(\eta)\otimes L_1(\eta) & M_2(\eta)\otimes L_2(\eta)\end{bmatrix}\frac{\d\eta}{\eta-\zeta_-}\bigg\},\label{e57}
\end{align}
where
\begin{align*}
	&\begin{bmatrix}M_1(\zeta)\otimes K_1(\zeta) & M_1(\zeta)\otimes K_2(\zeta)\\ M_2(\zeta)\otimes K_1(\zeta) & M_2(\zeta)\otimes K_2(\zeta)\end{bmatrix}\circ\begin{bmatrix}M_1(\eta)\otimes L_1(\eta) & M_1(\eta)\otimes L_2(\eta)\smallskip\\ M_2(\eta)\otimes L_1(\eta) & M_2(\eta)\otimes L_2(\eta)\end{bmatrix}\\
	&\hspace{2cm}=(\zeta-\eta)C_{s,\sigma,W}^{\tau}(\zeta,\eta)\begin{bmatrix}M_1(\zeta)\otimes L_1(\eta) & M_1(\zeta)\otimes L_2(\eta)\smallskip\\ M_2(\zeta)\otimes L_1(\eta) & M_2(\zeta)\otimes L_2(\eta)\end{bmatrix},\ \ (\zeta,\eta)\in\gamma^2.
\end{align*}
What results for \eqref{e57} is
\begin{equation}\label{e58}
	\big(G(\zeta)\big)^{-1}\circ\big(X(\zeta)\big)^{-1}_-=\big(X(\zeta)\big)^{-1}_--2\pi\im z^{\frac{1}{2}}\begin{bmatrix}M_1(\zeta)\otimes L_1(\zeta)& M_1(\zeta)\otimes L_2(\zeta)\smallskip\\ M_2(\zeta)\otimes L_1(\zeta) & M_2(\zeta)\otimes L_2(\zeta)\end{bmatrix},\ \ \zeta\in\gamma.
\end{equation}
Next to that we also have
\begin{align}
	G(\zeta)&\circ\big(X(\zeta)\big)^{-1}_+=\left\{I_2+2\pi\im z^{\frac{1}{2}}\begin{bmatrix}M_1(\zeta)\otimes K_1(\zeta) & M_1(\zeta)\otimes K_2(\zeta)\\ M_2(\zeta)\otimes K_1(\zeta) & M_2(\zeta)\otimes K_2(\zeta)\end{bmatrix}\right\}\circ\big(X(\zeta)\big)^{-1}_+\nonumber\\
	&\,=\big(X(\zeta)\big)^{-1}_++2\pi\im z^{\frac{1}{2}}\begin{bmatrix}M_1(\zeta)\otimes K_1(\zeta) & M_1(\zeta)\otimes K_2(\zeta)\\ M_2(\zeta)\otimes K_1(\zeta) & M_2(\zeta)\otimes K_2(\zeta)\end{bmatrix}\circ\bigg\{I_2\nonumber\\
	&\hspace{4cm}-z^{\frac{1}{2}}\int_{\gamma}\begin{bmatrix}M_1(\eta)\otimes L_1(\eta) & M_1(\eta)\otimes L_2(\eta)\smallskip\\ M_2(\eta)\otimes L_1(\eta) & M_2(\eta)\otimes L_2(\eta)\end{bmatrix}\frac{\d\eta}{\eta-\zeta_+}\nonumber\\
	&\,=\big(X(\zeta)\big)^{-1}_++2\pi\im z^{\frac{1}{2}}\begin{bmatrix}M_1(\zeta)\otimes L_1(\zeta) & M_1(\zeta)\otimes L_2(\zeta)\smallskip\\ M_2(\zeta)\otimes L_1(\zeta) & M_2(\zeta)\otimes L_2(\zeta)\end{bmatrix},\ \ \zeta\in\gamma,\label{e59}
\end{align}
where we used \eqref{e53} in the last equality. Combining \eqref{e58} and \eqref{e59} with \eqref{e43}, we deduce
\begin{equation*}
	\begin{bmatrix}M_1(\zeta)\otimes K_1(\zeta) & M_1(\zeta)\otimes K_2(\zeta)\\ M_2(\zeta)\otimes K_1(\zeta) & M_2(\zeta)\otimes K_2(\zeta)\end{bmatrix}\circ\big(X(\zeta)\big)^{-1}=\begin{bmatrix}M_1(\zeta)\otimes L_1(\zeta) & M_1(\zeta)\otimes L_2(\zeta)\smallskip\\ M_2(\zeta)\otimes L_1(\zeta) & M_2(\zeta)\otimes L_2(\zeta)\end{bmatrix},\ \ \zeta\in\gamma,
\end{equation*}
which is $K(\zeta)\circ(X(\zeta))^{-1}=L(\zeta)$, as claimed in \eqref{e54}. The proof is now finished.
\end{proof}
In computing the inverse \eqref{e52}, i.e. in establishing $X(\zeta)\circ Y(\zeta)=I_2$ in the last proof, several identities can be deduced from the identical vanishing of
\begin{equation}\label{e60}
	z^{\frac{1}{2}}\int_{\gamma}\big(\overline{X}(\eta)-\overline{Y}(\eta)\big)\frac{\d\eta}{\eta-\zeta}-z\iint_{\gamma^2}\overline{X}(\eta)\circ\overline{Y}(\xi)\frac{\d\eta}{\eta-\zeta}\frac{\d\xi}{\xi-\zeta}\
\end{equation}
on $\mathcal{H}_2$. Below we list three of them.
\begin{cor}\label{cor5} Subject to the assumptions stated in Theorem \ref{theo1}, we have for any $i,j=1,2$, on $\mathcal{H}_1$,
\begin{equation*}
	\int_{\gamma}N_i(\eta)\otimes K_j(\eta)\d\eta=\int_{\gamma}M_i(\eta)\otimes L_j(\eta)\d\eta
\end{equation*}
and
\begin{equation*}
	\int_{\gamma}N_i(\eta)\otimes K_j(\eta)\eta\,\d\eta=\int_{\gamma}M_i(\eta)\otimes L_j(\eta)\eta\,\d\eta-z^{\frac{1}{2}}\left[\int_{\gamma}N_i(\eta)\otimes K_j(\eta)\d\eta\right]^2,
\end{equation*}
as well as
\begin{align*}
	\int_{\gamma}N_i(\eta)\otimes K_j(\eta)\eta^2\,\d\eta=\int_{\gamma}M_i(\eta)\otimes L_j(\eta)\eta^2\,\d\eta&\,-z^{\frac{1}{2}}\int_{\gamma}N_i(\eta)\otimes K_j(\eta)\eta\,\d\eta\circ\int_{\gamma}M_i(\xi)\otimes L_j(\xi)\d\xi\\
	&\,-z^{\frac{1}{2}}\int_{\gamma}N_i(\eta)\otimes K_j(\eta)\d\eta\circ\int_{\gamma}M_i(\xi)\otimes L_j(\xi)\xi\,\d\xi.
\end{align*}
\end{cor}
\begin{proof} Simply expand \eqref{e60} near $\zeta=\infty$ and collect powers of $\zeta^{-1}$.
\end{proof}
The above Corollary \ref{cor5} concludes the content of this section about the Riemann-Hilbert characterisation of $D_{\sigma,W}(s,\tau,z)$ in terms of RHP \ref{master}. We now use the same problem to derive suitable Lax systems.
%%%%%%%%%%%%%%%%%%%%%%%%%%%%%%%%%%%%%%%%%%%%%%%%%%%%%%%%%%%%%%
\section{Deriving an operator-valued Lax system}\label{sec4}
We proceed by viewing $M_i(\zeta)$ in \eqref{e43} and $N_j(\eta)$ in \eqref{e47} as integral operators on $\mathcal{H}_1$, with distributional kernels
\begin{equation*}
	m_i(\zeta|x,y):=m_i(\zeta|x)\frac{\delta(x-y)}{w'(y)},\ \ \ \ \ \ n_j(\eta|x,y):=n_j(\eta|x)\frac{\delta(x-y)}{w'(y)},\ \ \ (x,y)\in\mathbb{R}^2
\end{equation*}
where, by definition on $\mathcal{H}_1$,
\begin{equation*}
	\int_{-\infty}^{\infty}\frac{\delta(x-y)}{w'(y)}f(y)\d\sigma(y):=f(x).
\end{equation*} 
In that way we find for $M(\zeta)$ appearing in \eqref{e54} that
\begin{equation*}
	\frac{\partial}{\partial\tau}M(\zeta|x,y)=\frac{\zeta^2}{4}\begin{bmatrix}-1&0\\ 0 &1\end{bmatrix}M(\zeta|x,y),\ \ \ \ \ \ \frac{\partial}{\partial s}M(\zeta|x,y)=\zeta\begin{bmatrix}1&0\\ 0 & 0\end{bmatrix}M(\zeta|x,y),\ \ (\zeta,x,y)\in\gamma\times\mathbb{R}^2,
\end{equation*}
which translate to the following operator identities
\begin{equation}\label{e61}
	\frac{\partial}{\partial\tau}M(\zeta)=\zeta^2A_0\circ M(\zeta)\ \ \ \ \textnormal{and}\ \ \ \  \frac{\partial}{\partial s}M(\zeta)=\zeta B_0\circ M(\zeta),\ \ \ \zeta\in\gamma.
\end{equation}
Here $A_0,B_0:\mathcal{H}_2\rightarrow\mathcal{H}_2$ are integral operators with the following $\zeta$-independent kernels
\begin{equation}\label{e611}
	A_0(x,y):=\frac{1}{4}\begin{bmatrix}-1&0\\ 0 & 1\end{bmatrix}\frac{\delta(x-y)}{w'(y)},\ \ \ \ \ B_0(x,y):=\begin{bmatrix}1&0\\ 0 & 0\end{bmatrix}\frac{\delta(x-y)}{w'(y)}.
\end{equation}
Based on \eqref{e61} we can now derive a Lax system for $N(\zeta)$ in \eqref{e54}.
\begin{lem}\label{lem1} Subject to the assumptions stated in Theorem \ref{theo1}, there exist $(s,\tau,z)$-dependent and analytic in $\zeta\in\mathbb{C}$ integral operators $A(\zeta),B(\zeta)$ on $\mathcal{H}_2$ such that for every $\zeta\in\gamma$, and all $(s,\tau,z)\in\mathbb{R}\times(0,\infty)\times\mathbb{C}$, with $|z|$ sufficiently small,
\begin{equation}\label{e62}
	\frac{\partial N}{\partial\tau}(\zeta)=A(\zeta)\circ N(\zeta),\ \ \ \ \ \ \frac{\partial N}{\partial s}(\zeta)=B(\zeta)\circ N(\zeta).
\end{equation}
\end{lem}
\begin{proof} From \eqref{e54} and \eqref{e61},
\begin{equation*}
	\frac{\partial N}{\partial\tau}(\zeta)=\underbrace{\left[\frac{\partial X}{\partial\tau}(\zeta)\circ \big(X(\zeta)\big)^{-1}+X(\zeta)\circ\big(\zeta^2 A_0\big)\circ\big(X(\zeta)\big)^{-1}\right]}_{=:A(\zeta)}\circ\,N(\zeta),
\end{equation*}
where $A(\zeta):\mathcal{H}_2\rightarrow\mathcal{H}_2$ has a kernel that is analytic for $\zeta\in\mathbb{C}\setminus\gamma$, compare Theorem \ref{theo1} and Corollary \ref{cor44}. The same kernel admits continuous boundary values on $\gamma\ni\zeta$ and we compute them using condition $(2)$ in RHP \ref{master}. First,
\begin{align}
	A_+(\zeta)=&\,\left[\frac{\partial X_-}{\partial\tau}(\zeta)\circ G(\zeta)+X_-(\zeta)\circ\frac{\partial G}{\partial\tau}(\zeta)\right]\circ\big(G(\zeta)\big)^{-1}\circ \big(X(\zeta)\big)^{-1}_-\nonumber\\
	&\hspace{2cm}+X_-(\zeta)\circ G(\zeta)\circ\big(\zeta^2A_0\big)\circ\big(G(\zeta)\big)^{-1}\circ\big(X(\zeta)\big)^{-1}_-\label{e63}
\end{align}
and second,
\begin{equation*}
	\frac{\partial G}{\partial\tau}(\zeta|x,y)\stackrel{\eqref{e43}}{=}\int_{-\infty}^{\infty}\big(\zeta^2 A_0(x,z)G_0(\zeta|z,y)-G_0(\zeta|x,z)\zeta^2A_0(z,y)\big)\d\sigma(z)
\end{equation*}
where we write $G(\zeta)=I_2+G_0(\zeta)$ in \eqref{e43}. Consequently, we have obtained the operator commutator
\begin{equation*}
	\frac{\partial G}{\partial\tau}(\zeta)=\big[\zeta^2A_0,G(\zeta)\big]\in\mathcal{I}_1(\mathcal{H}_2),
\end{equation*}
which transforms \eqref{e63} to
\begin{equation*}
	A_+(\zeta)=\frac{\partial X_-}{\partial\tau}(\zeta)\circ\big(X(\zeta)\big)^{-1}_-+X_-(\zeta)\circ\big(\zeta^2A_0\big)\circ\big(X(\zeta)\big)^{-1}_-=A_-(\zeta),\ \ \ \zeta\in\gamma.
\end{equation*}
So $A(\zeta)$ extends analytically across $\gamma$ and is thus analytic for all $\zeta\in\mathbb{C}$, as claimed in the first equation in \eqref{e61}. The argument for the remaining equation in \eqref{e61} is similar. We differentiate \eqref{e54} while using \eqref{e61},
\begin{equation*}
	\frac{\partial N}{\partial s}(\zeta)=\underbrace{\left[\frac{\partial X}{\partial s}(\zeta)\circ\big(X(\zeta)\big)^{-1}+X(\zeta)\circ(\zeta B_0)\circ\big(X(\zeta)\big)^{-1}\right]}_{=:B(\zeta)}\circ\, N(\zeta),
\end{equation*}
where the integral operator $B(\zeta):\mathcal{H}_2\rightarrow\mathcal{H}_2$ has a kernel that is analytic in $\zeta\in\mathbb{C}\setminus\gamma$ and it admits continuous boundary values $B_{\pm}(\zeta)$ on $\gamma\ni\zeta$. By condition $(2)$ in RHP \ref{master},
\begin{align}
	B_+(\zeta)=&\,\left[\frac{\partial X_-}{\partial s}(\zeta)\circ G(\zeta)+X_-(\zeta)\circ\frac{\partial G}{\partial s}(\zeta)\right]\circ\big(G(\zeta)\big)^{-1}\circ \big(X(\zeta)\big)^{-1}_-\nonumber\\
	&\hspace{2cm}+X_-(\zeta)\circ G(\zeta)\circ\big(\zeta B_0\big)\circ\big(G(\zeta)\big)^{-1}\circ\big(X(\zeta)\big)^{-1}_-,\label{e64}
\end{align}
where
\begin{equation*}
	\frac{\partial G}{\partial s}(\zeta|x,y)\stackrel{\eqref{e43}}{=}\int_{-\infty}^{\infty}\big(\zeta B_0(x,z)G_0(\zeta|z,y)-G_0(\zeta|x,z)\zeta B_0(z,y)\big)\d\sigma(z).
\end{equation*}
Consequently, $\frac{\partial G}{\partial s}(\zeta)=[\zeta B_0,G(\zeta)]\in\mathcal{I}_1(\mathcal{H}_2)$ and so \eqref{e64} yields
\begin{equation*}
	B_+(\zeta)=\frac{\partial X_-}{\partial s}(\zeta)\circ\big(X(\zeta)\big)^{-1}_-+X_-(\zeta)\circ(\zeta B_0)\circ\big(X(\zeta)\big)^{-1}_-=B_-(\zeta),\ \ \ \zeta\in\gamma.
\end{equation*}
This guarantees the analytic extension of $B(\zeta)$ across $\gamma$, and the same is therefore analytic in $\mathbb{C}\ni\zeta$. The proof of \eqref{e62} is complete.
\end{proof}
We now specify $A(\zeta),B(\zeta)$ in \eqref{e62} in terms of solution data of RHP \ref{master}. It turns out that the same integral operators can entirely be written in terms of the two $(s,\tau,z,\sigma,W)$-dependent integral operators
\begin{equation}\label{eq:defUV}
	U:=-z^{\frac{1}{2}}\int_{\gamma}N_1(\eta)\otimes K_2(\eta)\d\eta,\ \ \ \ \  \textnormal{and}\ \ \ \ \ V:=z^{\frac{1}{2}}\int_{\gamma}N_2(\eta)\otimes K_1(\eta)\d\eta,
\end{equation}
whose kernels will be denoted by $U(x,y)$ and $V(x,y)$.
\begin{prop}\label{prop9} Subject to the assumptions stated in Theorem \ref{theo1}, the analytic integral operators $A(\zeta),B(\zeta)$ on $\mathcal{H}_2$ in \eqref{e62} have the following form,
\begin{equation}\label{e65}
	A(\zeta)=\zeta^2A_0+\zeta A_1+A_2,\ \ \ \ \ \ \ \ \ B(\zeta)=\zeta B_0+B_1,
\end{equation}
where the $\zeta$-independent integral operators $A_0,B_0$ have their kernels written in \eqref{e611}. The kernel entries of $A_1$ and $B_1$ are given by
\begin{equation}\label{e66}
	A_1^{11}(x,y)=A_1^{22}(x,y)=0,\ \ \ \ \ \ A_1^{12}(x,y)=\frac{1}{2}U(x,y),\ \ \ \ \ \ A_1^{21}(x,y)=\frac{1}{2}V(x,y),
\end{equation}
\begin{equation}\label{e67}
	B_1^{11}(x,y)=B_1^{22}(x,y)=0,\ \ \ \ \ \ B_1^{12}(x,y)=-U(x,y),\ \ \ \ \ \ B_1^{21}(x,y)=-V(x,y),
\end{equation}
while for $A_2$ we have
\begin{equation}\label{e71}
	A_2^{11}(x,y)=\frac{1}{2}\int_{-\infty}^{\infty}U(x,z)V(z,y)\d\sigma(z),\ \ \ \ \ A_2^{22}(x,y)=-\frac{1}{2}\int_{-\infty}^{\infty}V(x,z)U(z,y)\d\sigma(z),
\end{equation}
and
\begin{equation}\label{e72}
	A_2^{12}(x,y)=\frac{1}{2}\partial_sU(x,y),\ \ \ \ \ \ A_2^{21}(x,y)=-\frac{1}{2}\partial_s V(x,y).
\end{equation}
\end{prop}
\begin{proof} Geometric progression applied in \eqref{e47} and \eqref{e52} yields
\begin{equation*}
	X(\zeta)=I_2-z^{\frac{1}{2}}\sum_{k=1}^2\frac{1}{\zeta^k}\int_{\gamma}\begin{bmatrix}N_1(\eta)\otimes K_1(\eta) & N_1(\eta)\otimes K_2(\eta)\smallskip\\ N_2(\eta)\otimes K_1(\eta) & N_2(\eta)\otimes K_2(\eta)\end{bmatrix}\eta^{k-1}\d\eta+X_a(\zeta),\ \ \zeta\in\mathbb{C}\setminus\gamma,
\end{equation*}
and
\begin{equation*}
	\big(X(\zeta)\big)^{-1}=I_2+z^{\frac{1}{2}}\sum_{k=1}^2\frac{1}{\zeta^k}\int_{\gamma}\begin{bmatrix}M_1(\eta)\otimes L_1(\eta) & M_1(\eta)\otimes L_2(\eta)\smallskip\\ M_2(\eta)\otimes L_1(\eta) & M_2(\eta)\otimes L_2(\eta)\end{bmatrix}\eta^{k-1}\d\eta+X_b(\zeta),\ \ \zeta\in\mathbb{C}\setminus\gamma,
\end{equation*}
with $X_a(\zeta),X_b(\zeta)\in\mathcal{I}_1(\mathcal{H}_2)$ that satisfy the kernel estimates, with $c=c(s,\tau,z,\sigma,W)>0$ and $d=d(W)>0$,
\begin{equation*}
	\|X_a(\zeta|x,y)\|\leq\frac{c}{|\zeta|^2\textnormal{dist}(\zeta,\gamma)}\e^{d(|x|+|y|)},\ \ \ \ \ \|X_b(\zeta|x,y)\|\leq\frac{c}{|\zeta|^2\textnormal{dist}(\zeta,\gamma)}\e^{d(|x|+|y|)},
\end{equation*}
uniformly in $(x,y)\in\mathbb{R}^2$, for $\zeta\in\mathbb{C}\setminus\gamma$. In turn, using the definitions of $A(\zeta),B(\zeta)$ in the workings of Lemma \ref{lem1}, Liouville's theorem says
\begin{equation*}
	A(\zeta)=\zeta^2 A_0+\zeta(X_1\circ A_0+A_0\circ Y_1)+A_0\circ Y_2+X_1\circ A_0\circ Y_1+X_2\circ A_0,
\end{equation*}
with the $\zeta$-independent integral operators
\begin{equation}\label{eq:defXk}
	X_k:=-z^{\frac{1}{2}}\int_{\gamma}\begin{bmatrix}N_1(\eta)\otimes K_1(\eta) & N_1(\eta)\otimes K_2(\eta)\smallskip\\ N_2(\eta)\otimes K_1(\eta) & N_2(\eta)\otimes K_2(\eta)\end{bmatrix}\eta^{k-1}\d\eta,\ \ k=1,2,
\end{equation}
and
\begin{equation}\label{eq:defYk}
	Y_k:=z^{\frac{1}{2}}\int_{\gamma}\begin{bmatrix}M_1(\eta)\otimes L_1(\eta) & M_1(\eta)\otimes L_2(\eta)\smallskip\\ M_2(\eta)\otimes L_1(\eta) & M_2(\eta)\otimes L_2(\eta)\end{bmatrix}\eta^{k-1}\d\eta,\ \ k=1,2.
\end{equation}
Using the particular shape of $A_0$ in \eqref{e61}, and Corollary \ref{cor5}, we obtain the kernel entries of $A_1$. Moving temporarily to $B(\zeta)$, we have first, by an application of Liouville's theorem,
\begin{equation*}
	B(\zeta)=\zeta B_0+X_1\circ B_0+B_0\circ Y_1,\ \ \ \ \ -\partial_s X_1=B_0\circ Y_2+X_1\circ B_0\circ Y_1+X_2\circ B_0.
\end{equation*}
Given the shape of the kernel of $B_0$, compare \eqref{e611}, the latter immediately yields the kernel entries for $B_1$, as well as the following two kernel identities,
\begin{equation}\label{e68}
	\partial_s X_1^{11}(x,y)=\int_{-\infty}^{\infty}U(x,z)V(z,y)\d\sigma(z),\ \ \ \ \ \ \ \partial_s X_1^{22}(x,y)=-\int_{-\infty}^{\infty}V(x,z)U(z,y)\d\sigma(z),
\end{equation}
and the operator identities
\begin{align}
	\partial_sU=&\,-z^{\frac{1}{2}}\left\{\int_{\gamma}N_1(\eta)\otimes K_2(\eta)\eta\,\d\eta-U\circ\left[\int_{\gamma}N_2(\eta)\otimes K_2(\eta)\d\eta\right]\right\},\label{e69}\\
	\partial_sV=&\,-z^{\frac{1}{2}}\left\{\int_{\gamma}N_2(\eta)\otimes K_1(\eta)\eta\,\d\eta+V\circ\left[\int_{\gamma}N_1(\eta)\otimes K_1(\eta)\d\eta\right]\right\}.\label{e70}
\end{align}
Indeed, the two in \eqref{e68} follow from $-\partial_sX_1=B_0\circ Y_2+X_1\circ B_0\circ Y_1+X_2\circ B_0$ when read on its diagonal while using Corollary \ref{cor5}. Identities \eqref{e69},\eqref{e70} follow when reading the same on the off diagonal instead. This leaves only the kernel of $A_2:=A_0\circ Y_2+X_1\circ A_0\circ Y_1+X_2\circ A_0$ outstanding. Its diagonal is read off immediately, while the off-diagonal ones are obtained using \eqref{e69} and \eqref{e70}. This completes the proof of \eqref{e65} with kernels written in \eqref{e66},\eqref{e67},\eqref{e71},\eqref{e72} and back in \eqref{e611}.
\end{proof}
\begin{rem}\label{Mattcool1} Recognising our choices in Notation \ref{not1}, namely
\begin{equation*}
	k_2(\zeta|y)=\frac{1}{2\pi}\e^{-\psi(\zeta,0)}\chi_{\Gamma}(\zeta),\ \ \ \ \ \ \ m_2(\zeta|x)=\e^{\psi(\zeta,0)}\chi_{\Sigma}(\zeta),
\end{equation*}
the kernel $U(x,y)$ of the $(s,\tau,z,\sigma,W)$-dependent integral operator $U$ is independent of $y$, so $U(x,y)\equiv u_{\sigma,W}(s,\tau,z|x)$, say. And, by Corollary \ref{cor5}, the kernel $V(x,y)$ of the integral operator $V$ is independent of $x$, so $V(x,y)\equiv v_{\sigma,W}(s,\tau,z|y)$, say. Furthermore,
\begin{equation*}
	X_1^{22}=-z^{\frac{1}{2}}\int_{\gamma}N_2(\eta)\otimes K_2(\eta)\d\eta=-z^{\frac{1}{2}}\int_{\gamma}M_2(\eta)\otimes L_2(\eta)\d\eta
\end{equation*}
has kernel $X_1^{22}(x,y)$ that is independent of both $x$ and $y$, compare Corollary \ref{cor5}.
\end{rem}
The compatibility condition of the Lax system \eqref{e62}, i.e. the constraint
\begin{equation}\label{e73}
	A(\zeta)\circ B(\zeta)-B(\zeta)\circ A(\zeta)=\partial_{\tau}B(\zeta)-\partial_sA(\zeta)\ \ \ \ \ \forall\,\zeta\in\mathbb{C},
\end{equation}
imposes the following constraints on the integral operators $U$ and $V$ that appeared in Proposition \ref{prop9}.
\begin{cor}\label{cor4.4} Subject to the assumptions stated in Theorem \ref{theo1}, the $(s,\tau,z,\sigma,W)$-dependent integral operators $U,V$ defined in \eqref{eq:defUV} satisfy the following coupled system
\begin{equation}\label{e74}
	\frac{\partial U}{\partial\tau}=-\frac{1}{2}\frac{\partial^2U}{\partial s^2}+U\circ V\circ U,\ \ \ \ \ \ \frac{\partial V}{\partial\tau}=\frac{1}{2}\frac{\partial^2V}{\partial s^2}-V\circ U\circ V.
\end{equation}
\end{cor}
\begin{proof} Inserting \eqref{e65} into \eqref{e73} and matching powers in $\zeta$, we see that $\mathcal{O}(\zeta^3)$ and $\mathcal{O}(\zeta^2)$ are trivially satisfied. On the other hand, $\mathcal{O}(\zeta^1)$ yields
\begin{equation*}
	-\partial_sA_1=A_1\circ B_1+A_2\circ B_0-B_0\circ A_2-B_1\circ A_1,
\end{equation*}
which is already satisfied using the kernels of $A_j,B_j$ written in \eqref{e611},\eqref{e66},\eqref{e67} and in \eqref{e71},\eqref{e72}. What remains therefore is $\mathcal{O}(\zeta^0)$ in \eqref{e73} and thus the constraint
\begin{equation*}
	\partial_{\tau}B_1-\partial_sA_2=A_2\circ B_1-B_1\circ A_2.
\end{equation*}
On its diagonal, the same constraint yields the trivial identities
\begin{equation*}
	\partial_s(U\circ V)=(\partial_sU)\circ V+U\circ(\partial_sV),\ \ \ \ \ \ \partial_s(V\circ U)=(\partial_sV)\circ U+V\circ(\partial_sU),
\end{equation*}
whereas on its off-diagonal gives
\begin{equation*}
	\partial_{\tau}U=-\frac{1}{2}\partial_s^2U+U\circ V\circ U,\ \ \ \ \ \ \ \partial_{\tau}V=\frac{1}{2}\partial_s^2V-V\circ U\circ V,
\end{equation*}
as claimed in \eqref{e74}. Our proof is complete.
\end{proof}
At this point, we are prepared to prove Theorem \ref{theomain:1}.
\begin{proof}[Proof of Theorem \ref{theomain:1}]
%
%\begin{remark}
%	The coupled system for the kernels of the integral operators $U, V$,
%	 namely $U(x,y)=u(x)$ and $V(x,y)=v(y)$, reads as follows
%	\begin{equation}
%	\begin{aligned}
%		\frac{
%		\partial}{\partial \tau} u(x) &= -\frac{1}{2}\frac{\partial^2}{\partial s^2} u(x) + u(x)\int_{-\infty}^{+\infty} u(z)v(z)\d\sigma(z)\\
%		\frac{
%			\partial}{\partial \tau} v(y) &= \frac{1}{2}\frac{\partial^2}{\partial s^2} v(y) - v(y)\int_{-\infty}^{+\infty} u(z)v(z)\d\sigma(z)\\
%	\end{aligned}
%	\end{equation}
%	for all $x,y \in \mathbb{R}$.
%	\end{remark}
%At this point we connect the system \eqref{e74} to the Fredholm determinant $D_{\sigma,W}(s,\tau,z)$.
%\begin{theo}\label{theo2} Under the assumptions of Theorem \ref{theo1}, we have
%\begin{equation}\label{e75}
%	\frac{\partial^2}{\partial s^2}\ln D_{\sigma,W}(s,\tau,z)=-\int_{-\infty}^{\infty}\int_{-\infty}^{\infty}U(x,y)V(y,x)\d\sigma(y)\d\sigma(x)=-\int_{-\infty}^{\infty}u(x)v(x)\d\sigma(x),
%\end{equation}
%where the kernels $U(x,y)\equiv u(x)$ and $V(x,y)\equiv v(y)$, of the integral operators $U$ and $V$, obey \eqref{e74}. 
%\end{theo}
%\begin{proof} 
We return to \eqref{a24}, where the right-hand side does not vanish under the assumptions of Theorem \ref{theo1}. Thus, applying Jacobi's variational formula, we have that
\begin{equation}\label{e76}
	\partial_s\ln D_{\sigma,W}(s,\tau,z)=-z^{\frac{1}{2}}\tr_{L^2(\gamma)}\bigg[(I-z^{\frac{1}{2}}C_{s,\sigma,W}^{\tau})^{-1}\partial_sC_{s,\sigma,W}^{\tau}\bigg].
\end{equation}
From \eqref{a26} we then compute,
\begin{align*}
	\partial_sC_{s,\sigma,W}^{\tau}(\lambda,\xi)=-\frac{1}{2\pi}\int_{-\infty}^{\infty}\e^{\psi(\lambda,s+t)-\psi(\xi,s+t)}\frac{W(\lambda)}{W(\xi)}\chi_{\Sigma}(\lambda)\chi_{\Gamma}(\xi)\d\sigma(t)=-\int_{-\infty}^{\infty}k_1(\lambda|t)m_1(\xi|t)\d\sigma(t),
\end{align*}
and so
\begin{eqnarray*}
	\partial_s\ln D_{\sigma,W}(s,\tau,z)&\stackrel{\eqref{e76}}{=}&-z^{\frac{1}{2}}\iint_{\gamma^2}\big(I-z^{\frac{1}{2}}C_{s,\sigma,W}^{\tau}\big)^{-1}(\lambda,\xi)\partial_sC_{s,\sigma,W}^{\tau}(\xi,\lambda)\d\xi\d\lambda\\
	&=&z^{\frac{1}{2}}\iint_{\gamma^2}\big(I-z^{\frac{1}{2}}C_{s,\sigma,W}^{\tau}\big)^{-1}(\lambda,\xi)\left[\int_{-\infty}^{\infty}k_1(\xi|t)m_1(\lambda|t)\d\sigma(t)\right]\d\xi\d\lambda\\
	&\stackrel{\eqref{e53}}{=}&z^{\frac{1}{2}}\int_{\gamma}\int_{-\infty}^{\infty}\ell_1(\lambda|t)m_1(\lambda|t)\d\sigma(t)\d\lambda=z^{\frac{1}{2}}\tr_{\mathcal{H}_1}\int_{\gamma}M_1(\lambda)\otimes L_1(\lambda)\d\lambda.
\end{eqnarray*}
Recalling Corollary \ref{cor5} and the abbreviations used in the proof workings of Proposition \ref{prop9}, the above can be compactly written as
\begin{equation*}
	\partial_s\ln D_{\sigma,W}(s,\tau,z)=z^{\frac{1}{2}}\tr_{\mathcal{H}_1}\int_{\gamma}N_1(\lambda)\otimes K_1(\lambda)\d\lambda=-\tr_{\mathcal{H}_1}X_1^{11},
\end{equation*}
and thus, using now \eqref{e68},
\begin{align*}
	\partial_s^2\ln D_{\sigma,W}(s,\tau,z)=-\tr_{\mathcal{H}_1}(U\circ V)=&\,-\int_{-\infty}^{\infty}\int_{-\infty}^{\infty}U(x,y)V(y,x)\d\sigma(y)\d\sigma(x)\\
	=&\,-\int_{-\infty}^{\infty}u_{\sigma,W}(s,\tau,z|x)v_{\sigma,W}(s,\tau,z|x)\d\sigma(x).
\end{align*}
The proof is complete, after recalling Remark \ref{Mattcool1} and \eqref{e74}.
\end{proof}
Without further specifying $W(z)$ it is not clear how to move from the integro-differential PDE system \eqref{e74} to an integro-differential ODE equation for $D_{\sigma,W}$. As such, we narrow our focus to a particular choice of $W(z)$.
\section{Further specialising the operator-valued Lax system}\label{sec5}
Besides \eqref{e62},\eqref{e65} we can derive further equations for $N(\zeta)$ once $W(\lambda)=W_n(\lambda)=\lambda^n$ is made concrete. In that case, we derive the following additional facts about $N(\zeta)$ in this case.
\begin{lem} Subject to the assumptions stated in Theorem \ref{theo1}, there exists a $(s,\tau,z,\sigma,n)$-dependent and analytic in $\mathbb{C}\setminus\{0\}$ integral operator $C(\zeta)$ on $\mathcal{H}_2$ such that for every $\zeta\in\gamma$, and all $(s,\tau,z,n)\in\mathbb{R}\times(0,\infty)\times\mathbb{C}\times\mathbb{N}$, with $|z|$ sufficiently small,
\begin{equation}\label{e78}
	\frac{\partial N}{\partial\zeta}(\zeta)=C(\zeta)\circ N(\zeta).
\end{equation}
\end{lem}
\begin{proof} With $W(\lambda)=W_n(\lambda)=\lambda^n$, besides \eqref{e61}, we also have that
\begin{equation*}
	\frac{\partial}{\partial\zeta}M(\zeta)=\bigg(\zeta C_0+C_1+\frac{C_2}{\zeta}\bigg)\circ M(\zeta),\ \ \ \ \zeta\in\gamma.
\end{equation*}
Here, $C_0,C_1,C_2:\mathcal{H}_2\rightarrow\mathcal{H}_2$ are integral operators with the following $\zeta$-independent kernels
\begin{equation}\label{eq:defC0C1C2}
	C_0(x,y):=\frac{\tau}{2}\begin{bmatrix}-1&0\\ 0 & 1\end{bmatrix}\frac{\delta(x-y)}{w'(y)},\ \ \ C_1(x,y):=\begin{bmatrix}s+x&0\\ 0 &0\end{bmatrix}\frac{\delta(x-y)}{w'(y)},\ \ \ C_2(x,y):=-n\begin{bmatrix}1&0\\ 0 &0\end{bmatrix}\frac{\delta(x-y)}{w'(y)}.
\end{equation}
Using \eqref{e54}, one now computes
\begin{equation*}
	\frac{\partial N}{\partial\zeta}(\zeta)=\underbrace{\left[\frac{\partial X}{\partial\zeta}(\zeta)\circ\big(X(\zeta)\big)^{-1}+X(\zeta)\circ\bigg(\zeta C_0+C_1+\frac{C_2}{\zeta}\bigg)\circ\big(X(\zeta)\big)^{-1}\right]}_{=:C(\zeta)}\circ N(\zeta),
\end{equation*}
where $C(\zeta):\mathcal{H}_2\rightarrow\mathcal{H}_2$ has a kernel that is analytic for $\zeta\in\mathbb{C}\setminus(\gamma\cup\{0\})$. The same kernel admits continuous boundary values on $\gamma\ni\zeta$ which we now compute by using condition $(2)$ in RHP \ref{master}. First,
\begin{align}
	C_+(\zeta)=&\left[\frac{\partial X_-}{\partial\zeta}(\zeta)\circ G(\zeta)+X_-(\zeta)\circ\frac{\partial G}{\partial\zeta}(\zeta)\right]\circ\big(G(\zeta)\big)^{-1}\circ\big(X(\zeta)\big)^{-1}_-\nonumber\\
	&\hspace{2.6cm}+X_-(\zeta)\circ G(\zeta)\circ\bigg(\zeta C_0+C_1+\frac{C_2}{\zeta}\bigg)\circ\big(G(\zeta)\big)^{-1}\circ\big(X(\zeta)\big)^{-1}_-,\label{e79}
\end{align}
where, writing once more $G(\zeta)=I_2+G_0(\zeta)$,
\begin{align*}
	\frac{\partial G}{\partial\zeta}(\zeta|x,y)\stackrel{\eqref{e43}}{=}&\int_{-\infty}^{\infty}\bigg[\bigg(\zeta C_0(x,z)+C_1(x,z)+\frac{C_2(x,z)}{\zeta}\bigg)G_0(\zeta|z,y)\\
	&\hspace{3cm}-G_0(\zeta|x,z)\bigg(\zeta C_0(z,y)+C_1(z,y)+\frac{C_2(z,y)}{\zeta}\bigg)\bigg]\d\sigma(z).
\end{align*}
So, $\frac{\partial G}{\partial\zeta}(\zeta)=[\zeta C_0+C_1+\frac{C_2}{\zeta},G(\zeta)]\in\mathcal{I}_1(\mathcal{H}_2)$ written as commutator, and subsequently \eqref{e79} becomes
\begin{equation*}
	C_+(\zeta)=\frac{\partial X_-}{\partial\zeta}(\zeta)\circ\big(X(\zeta)\big)^{-1}_-+X_-(\zeta)\circ\bigg(\zeta C_0+C_1+\frac{C_2}{\zeta}\bigg)\circ\big(X(\zeta)\big)^{-1}_-=C_-(\zeta),\ \ \ \zeta\in\gamma.
\end{equation*}
This shows that $C(\zeta)$ extends analytically across $\gamma$ and is therefore an analytic integral operator in $\mathbb{C}\setminus\{0\}\ni\zeta$. The proof of \eqref{e78} is complete.
\end{proof}
As before in the case of $A(\zeta)$ and $B(\zeta)$, we now express $C(\zeta)$ in \eqref{e78} in terms of solution data of RHP \ref{master}.
\begin{prop} Subject to the assumptions stated in Theorem \ref{theo1}, the analytic integral operator $C(\zeta)$ on $\mathcal{H}_2$, for $\zeta\in\mathbb{C}\setminus\{0\}$, in \eqref{e78} has the following form,
\begin{equation}\label{e80}
	C(\zeta)=\zeta C_0+C_3+\frac{C_4}{\zeta},
\end{equation}
where the $\zeta$-independent integral operators $C_j$ have their kernels given respectively by equation \eqref{eq:defC0C1C2}, by
\begin{equation}\label{e81}
	\begin{cases} \displaystyle C_3^{11}(x,y)=C_1^{11}(x,y)=(s+x)\frac{\delta(x-y)}{w'(y)},&\smallskip\\
	\displaystyle C_3^{22}(x,y)=0,&\end{cases}\ \ \ \ \ \begin{cases} C_3^{12}(x,y)=\tau U(x,y),&\smallskip\\
	 C_3^{21}(x,y)=\tau V(x,y),&\end{cases}
\end{equation}
and by
\begin{align}
	C_4^{11}(x,y)=&\,-n\frac{\delta(x-y)}{w'(y)}-(x-y)X_1^{11}(x,y)+\tau (U\circ V)(x,y),\ \ \ \ \ \ C_4^{22}(x,y)=-\tau(V\circ U)(x,y),\label{e82}\\
	C_4^{12}(x,y)=&\,-(s+x)U(x,y)+\tau\partial_sU(x,y),\ \ \ \ \ \ \ \ \ \ \ \ \ \,C_4^{21}(x,y)=-(s+y)V(x,y)-\tau\partial_sV(x,y),\label{e83}
\end{align}
where $X_1^{11}$ in the $(11)$-entry in \eqref{eq:defXk} for $k = 1$.

\end{prop}
\begin{proof} We begin as in the proof of Proposition \ref{prop9}, but also use that $X(\zeta)$ and $(X(\zeta))^{-1}$ are analytic at $\zeta=0$. By Liouville's theorem
\begin{equation*}
	C(\zeta)=\zeta C_0+(C_1+X_1\circ C_0+C_0\circ Y_1)+\frac{1}{\zeta}X(0)\circ C_2\circ\big(X(0)\big)^{-1},
\end{equation*}
where, in particular,
\begin{equation*}
	X(0)\circ C_2\circ\big(X(0)\big)^{-1}=C_2+X_1\circ C_1+X_2\circ C_0+C_1\circ Y_1+X_1\circ C_0\circ Y_1+C_0\circ Y_2,
\end{equation*}
with $X_k,Y_k$ as in \eqref{eq:defXk} and \eqref{eq:defYk}. Using the particular forms of $C_0,C_1,C_2$, the kernel entries of $C_3:=C_1+X_1\circ C_0+C_0\circ Y_1$ and those of $C_4:=X(0)\circ C_2\circ(X(0))^{-1}$ are then obtained. This completes the proof of \eqref{e80}.
\end{proof}
From now on, see also Theorem \ref{theomain:3}, $\langle\cdot,\cdot\rangle:\mathcal{H}_1\times\mathcal{H}_1\rightarrow\mathbb{C}$ will denote the symmetric bilinear form
\begin{equation*}
	\langle f,g\rangle:=\int_{-\infty}^{\infty}f(x)g(x)\d\sigma(x).
\end{equation*} 
Moreover, $H:\mathcal{H}_1\rightarrow\mathcal{H}_1$ is the integral operator with kernel
\begin{equation}\label{e845}
	H(x,y):=(x-y)X_1^{11}(x,y)-\tau(U\circ V)(x,y)\equiv (x-y)X_1^{11}(x,y)-\tau u(x)v(y),
\end{equation}
with $X_1^{11}$ in \eqref{eq:defXk}, and $p,q\in\mathcal{H}_1$ are defined as $p(x):=C_4^{12}(x,y)$ and $q(y):=C_4^{21}(x,y)$, compare Remark \ref{Mattcool1} and \eqref{e83}.
\begin{rem}\label{Mattcool2} By construction of \eqref{e78}, $C_2\circ C_2=-nC_2$ and so $C_4=X(0)\circ C_2\circ(X(0))^{-1}$ also satisfies $C_4\circ C_4=-n C_4$. Using \eqref{e82} and \eqref{e83} in the last identity, one can distill the following four identities,
\begin{align*}
	nH(x,y)+(H\circ H)(x,y)+p(x)q(y)=0\ \ \ \textnormal{a.e. on}\ \ \mathbb{R}^2,
\end{align*}
followed by\footnote{We write $u(x)=u_{\sigma,W}(s,\tau,z|x)$ and $v(y)=v_{\sigma,W}(s,\tau,z|y)$ for ease of presentation.}
\begin{equation}\label{e844}
	Hp+\tau\langle u,v\rangle p=0\in\mathcal{H}_1,\ \ \ \ \ \ H^{\ast}q+\tau\langle u,v\rangle q=0\in\mathcal{H}_1,
\end{equation}
and concluding with the scalar identity
\begin{equation*}
	\langle p,q\rangle+\tau^2\langle u,v\rangle^2-n\tau\langle u,v\rangle=0.
\end{equation*}
\end{rem}
Similar to \eqref{e73} we can now also study the compatibility between the $s$-system in \eqref{e62} and system \eqref{e78},\eqref{e80}, i.e. we can analyse the constraint
\begin{equation}\label{e85}
	C(\zeta)\circ B(\zeta)-B(\zeta)\circ C(\zeta)=\partial_{\zeta}B(\zeta)-\partial_sC(\zeta)\ \ \ \ \forall\,\zeta\in\mathbb{C}\setminus\{0\}.
\end{equation}
Unlike \eqref{e73}, \eqref{e85} yields the following:
\begin{cor} Subject to the assumptions stated in Theorem \ref{theo1}, the $(s,\tau,z,\sigma,n)$-dependent integral operators $U$ and $V$ defined in \eqref{eq:defUV}, together with $X_{1}^{11}$ defined in \eqref{eq:defXk},
satisfy the following coupled system, written for their kernels, on $\mathbb{R}^2$
\begin{align}
	(n-1)U(x,y)=&\,\,2\tau(U\circ V\circ U)(x,y)+(s+x)\partial_s U(x,y)-\tau\partial_s^2U(x,y)\nonumber\\
	&\hspace{6cm}-\int_{-\infty}^{\infty}(x-z)X_1^{11}(x,z)U(z,y)\d\sigma(z),\label{e86}
\end{align}
\begin{align}
	-(n+1)V(x,y)=&\,\,-2\tau(V\circ U\circ V)(x,y)+(s+y)\partial_sV(x,y)+\tau\partial_s^2V(x,y)\nonumber\\
	&\hspace{6.425cm}+\int_{-\infty}^{\infty}V(x,z)(z-y)X_1^{11}(z,y)\d\sigma(z).\label{e87}
\end{align}
\end{cor}
\begin{proof} Inserting \eqref{e65} and \eqref{e80} into \eqref{e85} and matching powers in $\zeta$, we see that $\mathcal{O}(\zeta^2)$ and $\mathcal{O}(\zeta)$ are trivially satisfied. The same goes for $\mathcal{O}(\zeta^0)$ and so what remains is the constraint
\begin{equation*}
	C_4\circ B_1-B_1\circ C_4=-\partial_sC_4,
\end{equation*}
obtained from matching $\mathcal{O}(\zeta^{-1})$. Read on its diagonal, we rediscover \eqref{e68}, only the off-diagonal yields new information. More precisely, the $(12)$-entry yields equation \eqref{e86}, while the $(21)$-entry yields equation \eqref{e87}. This completes the proof.
\end{proof}
Both equations \eqref{e86},\eqref{e87} depend on $(x-y)X_1^{11}(x,y)$. So far we only know \eqref{e68} which relates the same quantity to $U(x,y)$ and $V(x,y)$, through $s$-differentiation. Below we state some more explicit relations between $X_1^{11}$ and $U,V$.
\begin{prop}\label{tdiff1} Subject to the assumptions stated in Theorem \ref{theo1} and assuming $nI_1+H$ is invertible on $\mathcal{H}_1$ as well as $n-\tau\langle u,v\rangle\neq 0$, both for all $(s,\tau,n)\in\mathbb{R}\times(0,\infty)\in\mathbb{Z}_{\geq 0}$ and all $z\in\mathbb{C}$ sufficiently small in modulus, we have
\begin{equation}\label{e877}
	(x-y)X_1^{11}(x,y)=\tau u(x)v(y)-\frac{p(x)q(y)}{n-\tau\langle u,v\rangle}\ \ \ \textnormal{on}\ \ \mathbb{R}^2.
\end{equation}
\end{prop}
\begin{proof} By \eqref{e844}, $Hp+np=(n-\tau\langle u,v\rangle)p$, and so, under the given assumptions,
\begin{equation}\label{e878}
	(nI_1+H)^{-1}p=\frac{p}{n-\tau\langle u,v\rangle}.
\end{equation}
Utilising the first identity listed in Remark \ref{Mattcool2}, i.e. the operator identity
\begin{equation}\label{e879}
	H=-(nI_1+H)^{-1}p\otimes q\stackrel{\eqref{e878}}{=}-\frac{p\otimes q}{n-\tau\langle u,v\rangle}\ \ \ \ \textnormal{on}\ \ \mathcal{H}_1,
\end{equation}
we then substitute $H(x,y)$, computed via the right-hand side of \eqref{e879}, into \eqref{e845}, and \eqref{e877} results. The proof is complete.
\end{proof}

\begin{prop} Subject to the assumptions stated in Theorem \ref{theo1}, we have on $\mathbb{R}^2$,
\begin{align}
	X_1^{11}(x,y)=\tau\big(&(\partial_sU)\circ V\big)(x,y)-\tau\big(U\circ(\partial_sV)\big)(x,y)-(s+x)(U\circ V)(x,y)\nonumber\\
	&\hspace{0.4cm}+\int_{-\infty}^{\infty}(x-z)X_1^{11}(x,z)X_1^{11}(z,y)\d\sigma(z)-(x-y)X_2^{11}(x,y),\label{e88}
\end{align}
and
\begin{equation}\label{e89}
	X_1^{22}(x,y)=\tau\big((\partial_s V)\circ U\big)(x,y)-\tau\big(V\circ(\partial_sU)\big)(x,y)+\int_{-\infty}^{\infty}V(x,z)(s+z)U(z,y)\d\sigma(z).
\end{equation}
\end{prop}
\begin{proof} We use the expression for $C(\zeta)$ that underwrites the proof of \eqref{e78} and insert the following representations in it, compare the proof workings of Proposition \ref{prop9},
\begin{equation*}
	X(\zeta)=I_2-z^{\frac{1}{2}}\sum_{k=1}^3\frac{1}{\zeta^k}\int_{\gamma}\begin{bmatrix}N_1(\eta)\otimes K_1(\eta) & N_1(\eta)\otimes K_2(\eta)\smallskip\\ N_2(\eta)\otimes K_1(\eta) & N_2(\eta)\otimes K_2(\eta)\end{bmatrix}\eta^{k-1}\d\eta+X_c(\zeta),\ \ \zeta\in\mathbb{C}\setminus\gamma,
\end{equation*}
and
\begin{equation*}
	\big(X(\zeta)\big)^{-1}=I_2+z^{\frac{1}{2}}\sum_{k=1}^3\frac{1}{\zeta^k}\int_{\gamma}\begin{bmatrix}M_1(\eta)\otimes L_1(\eta) & M_1(\eta)\otimes L_2(\eta)\smallskip\\ M_2(\eta)\otimes L_1(\eta) & M_2(\eta)\otimes L_2(\eta)\end{bmatrix}\eta^{k-1}\d\eta+X_d(\zeta),\ \ \zeta\in\mathbb{C}\setminus\gamma,
\end{equation*}
where $X_c(\zeta),X_d(\zeta)\in\mathcal{I}_1(\mathcal{H}_2)$ satisfy the kernel estimates, with $c=c(s,\tau,z,\sigma,W)>0$ and $d=d(W)>0$,
\begin{equation*}
	\|X_c(\zeta|x,y)\|\leq\frac{c}{|\zeta|^3\textnormal{dist}(\zeta,\gamma)}\e^{d(|x|+|y|)},\ \ \ \ \ \|X_d(\zeta|x,y)\|\leq\frac{c}{|\zeta|^3\textnormal{dist}(\zeta,\gamma)}\e^{d(|x|+|y|)},
\end{equation*}
uniformly in $(x,y)\in\mathbb{R}^2$, for $\zeta\in\mathbb{C}\setminus\gamma$. Since $C(\zeta)$ equals \eqref{e80}, this approach yields the following identity
\begin{align}\label{e90}
	X_1=X_3\circ C_0+C_0\circ Y_3\,+&\,X_2\circ C_1+C_1\circ Y_2+X_1\circ C_2+C_2\circ Y_1\\
	&+X_1\circ C_0\circ Y_2+X_2\circ C_0\circ Y_1+X_1\circ C_1\circ Y_1\nonumber
\end{align}
with $X_k,Y_k$ as in the proof workings of Proposition \ref{prop9}. From Corollary \ref{cor5}, $Y_1=-X_1$ and $Y_2=-X_2+X_1\circ X_1$ as well as $Y_3=-X_3+X_2\circ X_1+X_1\circ X_2-X_1\circ X_1\circ X_1$, which gives for \eqref{e90} that
\begin{equation*}
	X_1=[X_3,C_0]-[X_2,C_0]\circ X_1-[X_1,C_0]\circ X_2+[X_1,C_0]\circ X_1\circ X_1-[X_1,C_1]\circ X_1+[X_2,C_1]+[X_1,C_2].
\end{equation*}
Inserting the known formulae for all $C_j,X_k$ and reading the last identity in its $(11)$-entry results in \eqref{e88}, while using \eqref{e69},\eqref{e70} to simplify things. Reading it instead in its $(22)$-entry and using once more \eqref{e69},\eqref{e70} gives \eqref{e89}. The proof is complete.
\end{proof}
\begin{rem} Notice that \eqref{e89} is consistent with \eqref{e68}. If one $s$-differentiates \eqref{e89} and applies \eqref{e86},\eqref{e87}, then \eqref{e68} results.
\end{rem}

\begin{proof}[Proof of Theorem \ref{theomain:2}] We obtain \eqref{eq:theo2a} and \eqref{eq:theo2b} by substituting \eqref{e877} into \eqref{e86} and \eqref{e87}. Rearranging terms gives the desired result. Next, we work with 
\begin{equation*}
	\rho_n\equiv\rho_{\sigma,W_n}(s,\tau,z)=\frac{\partial}{\partial s}\ln D_{\sigma,W_n}(s,\tau,z).
\end{equation*}
Any solution $X(\zeta)$ of RHP \ref{master} is unimodular by the proof workings of Proposition \ref{prop8}, and hence 
\begin{equation*}
	\tr_{\mathcal{H}_2}X_1=0\ \ \ \ \ \Leftrightarrow\ \ \ \ \ \tr_{\mathcal{H}_1}\big(X_1^{11}+X_1^{22}\big)=0\ \ \ \ \ \Leftrightarrow\ \ \ \ \ X_1^{22}(x,y)=-\tr_{\mathcal{H}_1}X_1^{11}\ \ \ \ \forall\,(x,y)\in\mathbb{R}^2,
\end{equation*}
since $X_1^{22}(x,y)$ is independent of $(x,y)$. Also, by \eqref{e89},
\begin{equation}\label{e9003}
	X_1^{22}(x,y)=\tau\langle\partial_sv_n,u_n\rangle-\tau\langle v_n,\partial_su_n\rangle+\int_{-\infty}^{\infty}v_n(z)(s+z)u_n(z)\d\sigma(z),
\end{equation}
where, upon recalling the definitions of $p_n(x),q_n(y)$,
\begin{equation*}
	\int_{-\infty}^{\infty}v_n(z)(s+z)u_n(z)\d\sigma(z)=\tau\langle v_n,\partial_su_n\rangle-\langle v_n,p_n\rangle,\ \ \int_{-\infty}^{\infty}v_n(z)(s+z)u_n(z)\d\sigma(z)=-\tau\langle \partial_sv_n,u_n\rangle-\langle u_n,q_n\rangle.
\end{equation*}
Subtracting the last two equations results in
\begin{equation*}
	-\tau\partial_s^2\rho_n=-\tau\partial_s^3\ln D_{\sigma,W_n}\stackrel{\eqref{eq:theo1a}}{=}\tau\partial_s\langle u_n,v_n\rangle=\langle v_n,p_n\rangle-\langle u_n,q_n\rangle,
\end{equation*}
and adding them, while simplifying the result with the help of \eqref{e9003}, gives
\begin{equation*}
	\int_{-\infty}^{\infty}v_n(z)(s+z)u_n(z)\d\sigma(z)+X_1^{22}(x,y)=-\langle v_n,p_n\rangle-\langle u_n,q_n\rangle.
\end{equation*}
Consequently,
\begin{equation*}
	\left(\int_{-\infty}^{\infty}v_n(z)(s+z)u_n(z)\d\sigma(z)+X_1^{22}(x,y)\right)^2-\tau^2\big(\partial_s^2\rho_n\big)^2=4\langle v_n,p_n\rangle\langle u_n,q_n\rangle,
\end{equation*}
and since $X_1^{22}(x,y)=-\tr_{\mathcal{H}_1}X_1^{11}=\rho_n$, compare the workings leading to \eqref{eq:theo1a}, equation \eqref{eq:theo2c} follows.
\end{proof}

%\begin{proof}[Proof of Theorem \ref{theomain:2}] Simply combine \eqref{e9000},\eqref{e9001} with \eqref{eq:theo1a}. Identity \eqref{eq:theo2c} is \eqref{e9002}.
%\end{proof}

\begin{rem}\label{remclassicPIV} In the case $\d\sigma(z)=\delta_0(z)\d z$, we have
\begin{equation*}
	\int_{-\infty}^{\infty}v_n(z)(s+z)u_n(z)\d\sigma(z)=sv_n(0)u_n(0)\stackrel{\eqref{eq:theo1a}}{=}-s\partial_s\rho_n,
\end{equation*}
and
\begin{equation*}
	\langle v_n,p_n\rangle\langle u_n,q_n\rangle=p_n(0)q_n(0)u_n(0)v_n(0)\stackrel{\eqref{eq:theo1a}}{=}-(\partial_s\rho_n)p_n(0)q_n(0)\stackrel{\eqref{e877}}{=}\tau\big(\partial_s\rho_n\big)^2(n+\tau\partial_s\rho_n).
\end{equation*}
Thus \eqref{eq:theo2c} degenerates to the equation
\begin{equation*}
	\big(\rho_n-s\partial_s\rho_n\big)^2-\big(\tau\partial_s^2\rho_n\big)^2=4\tau\big(\partial_s\rho_n\big)^2(n+\tau\partial_s\rho_n),
\end{equation*}
which for $\tau=\frac{1}{2}$ is the sigma-Painlev\'e-IV equation in Jimbo-Miwa-Okamoto form, precisely as in \cite[$(5.14)$]{TW}.
\end{rem}

Here is another fact about $N(\zeta)$ in case $W(\lambda)=W_n(\lambda)=\lambda^n$ is imposed.
\begin{lem} Subject to the assumptions stated in Theorem \ref{theo1}, there exists a $(s,\tau,z,\sigma,n)$-dependent and analytic in $\mathbb{C}\setminus\{0\}$ integral operator $D(\zeta)$ on $\mathcal{H}_2$ such that for every $\zeta\in\gamma$, and all $(s,\tau,z,n)\in\mathbb{R}\times(0,\infty)\times\mathbb{C}\times\mathbb{N}$, with $|z|$ sufficiently small,
\begin{equation}\label{e91}
	N_{n+1}(\zeta)=D(\zeta)\circ N_n(\zeta)
\end{equation}
We use the subscript notation to indicate discrete shifts in the relevant variable.
\end{lem}
\begin{proof} Under $W_n(\lambda)=\lambda^n$ we find
\begin{equation*}
	M_{n+1}(\zeta)=\bigg(D_1+\frac{D_2}{\zeta}\bigg)\circ M_n(\zeta),\ \ \ \zeta\in\gamma,
\end{equation*}
with integral operators $D_2,D_2:\mathcal{H}_2\rightarrow\mathcal{H}_2$ that have the $(\zeta,s,\tau,n)$-independent kernels
\begin{equation}\label{eq:defD1D2}
	D_1(x,y):=\begin{bmatrix}0&0\\ 0&1\end{bmatrix}\frac{\delta(x-y)}{w'(y)},\ \ \ \ \ \ \ \ \ \ \ D_2(x,y):=\begin{bmatrix}1&0\\ 0 & 0\end{bmatrix}\frac{\delta(x-y)}{w'(y)}.
\end{equation}
In turn, by \eqref{e54}, we can compute
\begin{equation}\label{e92}
	N_{n+1}(\zeta)=\underbrace{X_{n+1}(\zeta)\circ\bigg(D_1+\frac{D_2}{\zeta}\bigg)\circ \big(X_n(\zeta)\big)^{-1}}_{=:D(\zeta)}\circ\, N_n(\zeta),
\end{equation}
where $D(\zeta):\mathcal{H}_2\rightarrow\mathcal{H}_2$ has a kernel that is analytic for $\zeta\in\mathbb{C}\setminus(\gamma\cup\{0\})$. The same kernel admits continuous boundary values on $\gamma\ni\zeta$ which, by condition $(2)$ in RHP \ref{master}, are of the form
\begin{equation*}
	D_+(\zeta)=X_{n+1,-}(\zeta)\circ G_{n+1}(\zeta)\circ\bigg(D_1+\frac{D_2}{\zeta}\bigg)\circ\big(G_n(\zeta)\big)^{-1}\circ\big(X_{n,-}(\zeta)\big)^{-1}.
\end{equation*}
Since, by \eqref{e43},
\begin{equation*}
	G_{n+1}(\zeta)\circ\bigg(D_1+\frac{D_2}{\zeta}\bigg)=\bigg(D_1+\frac{D_2}{\zeta}\bigg)\circ G_n(\zeta),\ \ \ \zeta\in\gamma,
\end{equation*}
we simply obtain
\begin{equation*}
	D_+(\zeta)=X_{n+1,-}(\zeta)\circ\bigg(D_1+\frac{D_2}{\zeta}\bigg)\circ G_n(\zeta)\circ X_{n,-}(\zeta)=D_-(\zeta),\ \ \zeta\in\gamma.
\end{equation*}
This says that $D(\zeta)$ extends analytically across $\gamma$ and is therefore an analytic integral operator in $\mathbb{C}\setminus\{0\}\ni\gamma$. The proof of \eqref{e91} is  complete.
\end{proof}
It is now time to express $D(\zeta)$ in \eqref{e92}  in terms of the solution of RHP \ref{master}.
\begin{prop} Subject to the assumptions stated in Theorem \ref{theo1}, the analytic integral operator $D(\zeta)$ on $\mathcal{H}_2$, for $\zeta\in\mathbb{C}\setminus\{0\}$, in \eqref{e92} has the following form,
\begin{equation}\label{e93}
	D(\zeta)=D_1+\frac{D_3}{\zeta},
\end{equation}
where the $\zeta$-independent integral operators $D_j$ have their kernels given by equation \eqref{eq:defD1D2} and by
\begin{align}\label{e94}
	D_3^{11}(x,y):=&\,\,\frac{\delta(x-y)}{w'(y)},\ \ \ \ \ \ \begin{cases}\displaystyle D_3^{12}(x,y):=U_{n+1}(x,y),&\\ 
	 \displaystyle D_3^{21}(x,y):=V_n(x,y),&
	 \end{cases}\ \ \ \ \ D_3^{22}(x,y):=X_{1,n+1}^{22}(x,y)-X_{1,n}^{22}(x,y).
\end{align}
\end{prop}
\begin{proof} Since $X(\zeta)$ and $(X(\zeta))^{-1}$ are analytic at $\zeta=0$, Liouville's theorem says
\begin{equation*}
	D(\zeta)=D_1+\frac{1}{\zeta}X_{n+1}(0)\circ D_2\circ \big(X_n(0)\big)^{-1},
\end{equation*}
where, in particular,
\begin{equation*}
	X_{n+1}(0)\circ D_2\circ \big(X_n(0)\big)^{-1}=X_{1,n+1}\circ D_1+D_1\circ Y_{1,n}+D_2,
\end{equation*}
with $X_k,Y_k$ as in the workings of Proposition \ref{prop9}, keeping track of their $n$-dependence through subscripts. The particular forms of $D_1,D_2$ in \eqref{eq:defD1D2} yield the entries of $D_3$. This completes our proof of \eqref{e93}.
\end{proof}
\begin{rem} When computing \eqref{e93} while using Liouville's theorem, several exact identities can be deduced, such as
\begin{equation*}
	D_1\circ Y_{2,n}+X_{1,n+1}\circ D_1\circ Y_{1,n}+X_{1,n+1}\circ D_2+X_{2,n+1}\circ D_1+D_2\circ Y_{1,n}=0.
\end{equation*}
Read in its $(11)$-diagonal, the above gives
\begin{equation*}
	U_{n+1}\circ V_n+X_{1,n+1}^{11}-X_{1,n}^{11}=0.
\end{equation*}

\end{rem}
Moving forward we now study the compatibility of the $s$-equation in \eqref{e62} and \eqref{e91},\eqref{e93}, that is the constraint
\begin{equation}\label{e96}
	\partial_sD_n(\zeta)=B_{n+1}(\zeta)\circ D_n(\zeta)-D_n(\zeta)\circ B_n(\zeta)\ \ \ \ \forall\,\zeta\in\mathbb{C}\setminus\{0\}.
\end{equation}
\begin{cor} Subject to the assumptions stated in Theorem \ref{theo1}, the $(s,\tau,z,\sigma,n)$-dependent integral operators\add{\footnote{These are the same as the operators defined in \eqref{eq:defUV}, but we make from now on the dependence by $n$ explicit.}}
\begin{equation*}
	U_n:=-z^{\frac{1}{2}}\int_{\gamma}N_1(\eta)\otimes K_2(\eta)\d\eta,\ \ \ \ \  \textnormal{and}\ \ \ \ \ V_n:=z^{\frac{1}{2}}\int_{\gamma}N_2(\eta)\otimes K_1(\eta)\d\eta,
\end{equation*}
together with $X_{1,n}^{22}$, defined in \eqref{eq:defXk} for $k=1$ and making the $n$-dependance explicit,
satisfy the coupled system 
\begin{equation}\label{e97}
	\partial_sU_{n+1}=U_n-U_{n+1}\circ\big(X_{1,n+1}^{22}-X_{1,n}^{22}\big),\ \ \ \ \partial_sV_n=\big(X_{1,n+1}^{22}-X_{1,n}^{22}\big)\circ V_n-V_{n+1}
\end{equation}
and
\begin{equation}\label{e98}
	\partial_s\big(X_{1,n+1}^{22}-X_{1,n}^{22}\big)=V_n\circ U_n-V_{n+1}\circ U_{n+1},
\end{equation}
which in particular implies that 
\begin{equation*}
	\partial_s(U_{n+1}\circ V_n)=U_n\circ V_n-U_{n+1}\circ V_{n+1}.
\end{equation*}
\end{cor}
\begin{proof} We insert \eqref{e65} and \eqref{e93} into \eqref{e96}, afterwards match powers in $\zeta$. The equations in $\mathcal{O}(\zeta)$ and $\mathcal{O}(\zeta^0)$ are trivially satisfied, and $\mathcal{O}(\zeta^{-1})$ says
\begin{equation*}
	\partial_sD_{3,n}=B_{1,n+1}\circ D_{3,n}-D_{3,n}\circ B_{1,n}.
\end{equation*}
Read entry wise, we find at once \eqref{e97} and \eqref{e98}. The proof is complete.
\end{proof}

\begin{cor} Subject to the assumptions stated in Theorem \ref{theo1}, the $(s,\tau,z,\sigma,n)$-dependent integral operators $U_n,V_n$ satisfy the coupled system
\begin{equation}\label{e988}
	\partial_s U_{n+1}=U_n-U_{n+1}\circ V_n\circ U_{n+1},\ \ \ \ \ \ \partial_s V_n=V_n\circ U_{n+1}\circ V_n-V_{n+1}.
\end{equation}
\end{cor}
\begin{proof} Abbreviate $\Delta X_{1,n}^{22}:=X_{1,n+1}^{22}-X_{1,n}^{22}$ whose kernel is independent of $(x,y)$ by Remark \ref{Mattcool1}. By \eqref{e97}
\begin{equation*}
	\partial_s(V_n\circ U_{n+1})=V_n\circ U_n-V_{n+1}\circ U_{n+1}+\big[\Delta X_{1,n}^{22},V_n\circ U_{n+1}\big],
\end{equation*}
and so, seeing that the commutator equates to zero because both $\Delta X_{1,n}^{22}(x,y)$ and $(V_n\circ U_{n+1})(x,y)$ are independent of $(x,y)$, after $s$-integration
\begin{equation*}
	V_n\circ U_{n+1}=\Delta X_{1,n}^{22}+C_n(\tau,\lambda),
\end{equation*}
where the operator $C_n(\tau,\lambda)$ is independent of $s$, and where the second identity in \eqref{e68} was used in the integration. However, %for $i,j\in\{1,2\}$,
\begin{equation*}
	V_n\circ U_{n+1}\rightarrow 0\ \ \ \ \ \ \textnormal{and}\ \ \ \ \ \ \Delta X_{1,2}^{22}\rightarrow 0,%\int_{\gamma}N_i(\eta)\otimes K_j(\eta)\d\eta\rightarrow 0
\end{equation*}
exponentially fast as $s\rightarrow+\infty$ in operator norm on $\mathcal{H}_1$, see Appendix \ref{appB}. Consequently, $C_n(\tau,\lambda)$ is the zero operator on $\mathcal{H}_1$, i.e. $V_n\circ U_{n+1}=\Delta X_{1,n}^{22}$. Inserting the same into \eqref{e97} yields the desired result.
\end{proof}
\begin{rem} The system \eqref{e988} is the nonabelian Merola-Ragnisco-Tu lattice of \cite[page $230$]{CW}.
\end{rem}
%\begin{rem} Using \eqref{e89} in \eqref{e97},\eqref{e98} one can also write out the following difference-differential system for $(U_n,V_n)$,
%\begin{align*}
%	\partial_sU_{n+1}=U_n+\tau &\,U_{n+1}\circ\bigg((\partial_sV_n)\circ U_n-V_n\circ(\partial_sU_n)+\frac{1}{\tau}V_n\circ M\circ U_n\bigg)\\
%	-\,\tau&\,U_{n+1}\circ\bigg((\partial_sV_{n+1})\circ U_{n+1}-V_{n+1}\circ(\partial_sU_{n+1})+\frac{1}{\tau}V_{n+1}\circ M\circ U_{n+1}\bigg),
%\end{align*}
%\begin{align*}
%	\partial_sV=-V_{n+1}-\tau&\,\bigg((\partial_sV_n)\circ U_n-V_n\circ(\partial_sU_n)+\frac{1}{\tau}V_n\circ M\circ U_n\bigg)\circ V_n\\
%	+\,\tau&\,\bigg((\partial_sV_{n+1})\circ U_{n+1}-V_{n+1}\circ(\partial_sU_{n+1})+\frac{1}{\tau}V_{n+1}\circ M\circ U_{n+1}\bigg)\circ V_n.
%\end{align*}
%Here, $M:\mathcal{H}_1\rightarrow\mathcal{H}_1$ can be viewed as multiplication operator or as integral operator with distributional kernel
%\begin{equation*}
%	M(x,y):=\frac{\delta(x-y)}{w'(y)}(s+y).
%\end{equation*}
%\end{rem}
Besides \eqref{e96}, we can also study the compatibility of the $\zeta$-equation in \eqref{e78} and \eqref{e91},\eqref{e93}. That is, the constraint
\begin{equation}\label{e99}
	\partial_{\zeta}D_n(\zeta)=C_{n+1}(\zeta)\circ D_n(\zeta)-D_n(\zeta)\circ C_n(\zeta)\ \ \ \ \ \forall\,\zeta\in\mathbb{C}\setminus\{0\}.
\end{equation}
\begin{cor} Subject to the assumptions stated in Theorem \ref{theo1}, the compatibility constraint \eqref{e99} yields four non-trivial equations that are obtainable by combining the known
\begin{equation}\label{e100}
	\partial_s(U_{n+1}\circ V_n)=U_n\circ V_n-U_{n+1}\circ V_{n+1},\ \ \ \ \ \ \ X_{1,n}^{11}-X_{1,n+1}^{11}=U_{n+1}\circ V_n,
\end{equation}
and \eqref{e97},\eqref{e89} as well as \eqref{e97},\eqref{e98},\eqref{e86} and finally \eqref{e97},\eqref{e98},\eqref{e87}.
\end{cor}
\begin{proof} We insert \eqref{e80} and \eqref{e93} into \eqref{e99} and match powers in $\zeta$. The resulting equations in $\mathcal{O}(\zeta)$ and $\mathcal{O}(\zeta^0)$ are trivially satisfied and $\mathcal{O}(\zeta^{-1})$ yields trivial equations in its diagonal entries, while reproducing \eqref{e97} in its off-diagonal entries. Lastly, in $\mathcal{O}(\zeta^{-2})$ the $(11)$-diagonal entry says
\begin{equation*}
	-I_1=C_{4,n+1}^{11}+C_{4,n+1}^{12}\circ V_n-C_{4,n}^{11}-U_{n+1}\circ C_{4,n}^{21},
\end{equation*}
which is a linear combination of the two equations written in \eqref{e100}. In the $(22)$-diagonal entry we find
\begin{equation*}
	-(X_{1,n+1}^{22}-X_{1,n}^{22})=C_{4,n+1}^{21}\circ U_{n+1}+C_{4,n+1}^{22}\circ(X_{1,n+1}^{22}-X_{1,n}^{22})-V_n\circ C_{4,n}^{12}-(X_{1,n+1}^{22}-X_{1,n}^{22})\circ C_{4,n}^{22},
\end{equation*}
a combination of the three identities written in \eqref{e97} and \eqref{e89}. The result in the $(12)$-entry is
\begin{equation*}
	-U_{n+1}=C_{4,n+1}^{11}\circ U_{n+1}+C_{4,n+1}^{12}\circ(X_{1,n+1}^{22}-X_{1,n}^{22})-C_{4,n}^{12}-U_{n+1}\circ C_{4,n}^{22},
\end{equation*}
and, similarly, a combination of \eqref{e97},\eqref{e98}, and \eqref{e86}. Lastly, the remaining $(21)$-entry reads
\begin{equation*}
	-V_n=C_{4,n+1}^{21}+C_{4,n+1}^{22}\circ V_n-V_n\circ C_{4,n}^{11}-(X_{1,n+1}^{22}-X_{1,n}^{22})\circ C_{4,n}^{21},
\end{equation*}
which is reproduced via a combination of the identities found under \eqref{e97},\eqref{e98} and \eqref{e87}. The proof is complete.
\end{proof}
There exists one more compatibility constraint, namely compatibility of the $\tau$-equation in \eqref{e62} with \eqref{e91},\eqref{e93}. That is
\begin{equation}\label{e101}
	\partial_{\tau}D_n(\zeta)=A_{n+1}(\zeta)\circ D_n(\zeta)-D_n(\zeta)\circ A_n(\zeta)\ \ \ \ \forall\,\zeta\in\mathbb{C}\setminus\{0\},
\end{equation}
and which translates to the following result.
\begin{cor} Subject to the assumptions stated in Theorem \ref{theo1}, the $(s,\tau,z,\sigma,n)$-dependent integral operators
\begin{equation*}
	U_n=-z^{\frac{1}{2}}\int_{\gamma}N_1(\eta)\otimes K_2(\eta)\d\eta,\ \ \ \ \  \textnormal{and}\ \ \ \ \ V_n=z^{\frac{1}{2}}\int_{\gamma}N_2(\eta)\otimes K_1(\eta)\d\eta,
\end{equation*}
satisfy the coupled system
\begin{equation}\label{e102}
	2\partial_{\tau}\big(X_{1,n+1}^{22}-X_{1,n}^{22}\big)=(\partial_sV_n)\circ U_n-V_n\circ(\partial_sU_n)-(\partial_sV_{n+1})\circ U_{n+1}+V_{n+1}\circ(\partial_sU_{n+1}),
\end{equation}
\begin{equation}\label{e103}
	\begin{cases}\displaystyle2\partial_{\tau}U_{n+1}=U_{n+1}\circ V_{n+1}\circ U_{n+1}+(\partial_sU_{n+1})\circ(X_{1,n+1}^{22}-X_{1,n}^{22})-\partial_sU_n+U_{n+1}\circ V_n\circ U_n,&\bigskip\\
	\displaystyle 2\partial_{\tau}V_n=-V_n\circ U_n\circ V_n+(X_{1,n+1}^{22}-X_{1,n}^{22})\circ\partial_sV_n-\partial_sV_{n+1}-V_{n+1}\circ U_{n+1}\circ V_n.&\end{cases}
\end{equation}
\end{cor}
\begin{proof} We insert \eqref{e65} and \eqref{e93} into \eqref{e101} and match powers in $\zeta$. The resulting equations in $\mathcal{O}(\zeta^2)$ and $\mathcal{O}(\zeta)$ are trivially satisfied. In $\mathcal{O}(\zeta^0)$, we find trivial information on the diagonal and rediscover \eqref{e97} on the off-diagonal. What remains is $\mathcal{O}(\zeta^{-1})$, which yields the first equation in \eqref{e100} in its $(11)$-entry and
\begin{align*}
	2\partial_{\tau}\big(X_{1,n+1}^{22}-X_{1,n}^{22}\big)=\big(X_{1,n+1}^{22}-&X_{1,n}^{22}\big)\circ V_n\circ U_n-V_n\circ(\partial_sU_n)-(\partial_sV_{n+1})\circ U_{n+1}\\
	&-V_{n+1}\circ U_{n+1}\circ\big(X_{1,n+1}^{22}-X_{1,n}^{22}\big),
\end{align*}
in entry $(22)$. Inserting into this \eqref{e97} produces at once \eqref{e102}. In the off-diagonal, one in turn finds \eqref{e103}. The proof is complete.
\end{proof}

\begin{proof}[Proof of Theorem \ref{theomain:3}]
Using $\Delta X_{1,n}^{22}=V_n\circ U_{n+1}$ and \eqref{e988} in \eqref{e103}, one obtains the system
\begin{align*}
	2\partial_{\tau}U_{n+1}=&\,\,-U_{n-1}+(U_{n+1}\circ V_{n+1}+U_n\circ V_n)\circ U_{n+1}+(U_n\circ V_{n-1}+U_{n+1}\circ V_n)\circ U_n\\
	&\hspace{2cm}-U_{n+1}\circ V_n\circ U_{n+1}\circ V_n\circ U_{n+1},\\
	2\partial_{\tau}V_n=&\,\,V_{n+2}-V_n\circ(U_n\circ V_n+U_{n+1}\circ V_{n+1})-V_{n+1}\circ(U_{n+1}\circ V_n+U_{n+2}\circ V_{n+1})\\
	&\hspace{2cm}+V_n\circ U_{n+1}\circ V_n\circ U_{n+1}\circ V_n,
\end{align*}
which is, on one hand, of the form \cite[$(55)$]{CMW}, i.e. of the form of the second member of the nonabelian Merola-Ragnisco-Tu lattice hierarchy, and on the other hand of the form \eqref{eq:theo3a} and \eqref{eq:theo3b} after once more recalling Remark \ref{Mattcool1}. The proof is complete.
\end{proof}
%%%%%%%%%%%%%%%%%%%%%%%%%%%%%%%%%%%%%%%%%%%%%%%%%%%%%%%%%%%%%%
\begin{appendix}

\section{Hilbert-Schmidt and trace class operators}\label{appA}

It is known from \cite[Theorem $6.1$]{ZLG} that a matrix-valued kernel $K\in L^2_{\nu\times\nu}(\mathbb{R}^2)$, which is Lipschitz continuous and, together with its first order partial derivatives, decays exponentially fast at $\pm\infty$, induces a trace class integral operator on $L^2_{\nu\times\nu}(\mathbb{R}^2)$. Below we adapt the proof method of \cite{ZLG} to scalar kernels $K\in L^2(\gamma^2,|\d\zeta|\otimes|\d\zeta|)$ for the contour $\gamma=\Gamma\sqcup\Sigma\subset\mathbb{C}$, compare Figure \ref{fig1}, equipped with the arc-length measure $|\d\zeta|$. Since $L^2(\gamma)\simeq L^2(\Gamma)\oplus L^2(\Sigma)$ isomorphically, we will state the corresponding result in the language of $2\times 2$ matrix-valued kernels
\begin{equation}\label{appa1}
	\mathcal{K}(\lambda,\mu)=\begin{bmatrix}K_{11}(\lambda,\mu)&K_{12}(\lambda,\mu)\\ K_{21}(\lambda,\mu) & K_{22}(\lambda,\mu)\end{bmatrix},
\end{equation}
where the induced integral operators $K_{ij}$ with kernel $K_{ij}(\lambda,\mu)$ map as follows
\begin{equation*}
	K_{11}:L^2(\Gamma)\rightarrow L^2(\Gamma),\ \ \ \ K_{12}:L^2(\Sigma)\rightarrow L^2(\Gamma),\ \ \ \ K_{21}:L^2(\Gamma)\rightarrow L^2(\Sigma),\ \ \ \ K_{22}:L^2(\Sigma)\rightarrow L^2(\Sigma).
\end{equation*}
The check for trace class is the following.
\begin{theo}\label{neat} Suppose $\gamma^2\ni(\lambda,\mu)\mapsto K_{ij}(\lambda,\mu)$ are continuously differentiable Hilbert-Schmidt kernels such that there exists some $R>0$ so that, 
\begin{itemize}
	\item[(i)] for all $\mu\in\Gamma,\lambda\in\Sigma$ with $|\lambda|>R$,
\begin{equation*}
	\max\big\{|K_{21}(\lambda,\mu)|,|\partial_{\lambda}K_{21}(\lambda,\mu)|,|\partial_{\mu}K_{21}(\lambda,\mu)|\big\}\leq C\e^{-\alpha|\lambda|},
\end{equation*}
	\item[(ii)] for all $\lambda\in\Gamma,\mu\in\Sigma$ with $|\mu|>R$,
	\begin{equation*}
		\max\big\{|K_{12}(\lambda,\mu)|,|\partial_{\lambda}K_{12}(\lambda,\mu)|,|\partial_{\mu}K_{12}(\lambda,\mu)|\big\}\leq C\e^{-\alpha|\mu|},
\end{equation*}
	\item[(iii)] for all $\lambda,\mu\in\Sigma$ with $|\lambda|,|\mu|>R$,
	\begin{equation}\label{appa2}
		\max\big\{|K_{22}(\lambda,\mu)|,|\partial_{\lambda}K_{22}(\lambda,\mu)|,|\partial_{\mu}K_{22}(\lambda,\mu)|\big\}\leq C\e^{-\alpha(|\lambda|+|\mu|)},
\end{equation}
\end{itemize}
with some $C,\alpha>0$. Then the Hilbert-Schmidt integral operator $\mathcal{K}$ on $L^2(\Gamma)\oplus L^2(\Sigma)$ with kernel \eqref{appa1} is trace class.
\end{theo}
\begin{proof} The $(11)$-entry in \eqref{appa1} is easy, for $\Gamma\subset\mathbb{C}$, as continuous image of a compact set on the real line, is itself compact, and $\Gamma^2\ni(\lambda,\mu)\mapsto K_{11}(\lambda,\mu)$ is Lipschitz continuous by assumption. Thus, after identifying $L^2(\Gamma)$ with $L^2[-1,1]$, $K_{11}:L^2(\Gamma)\rightarrow L^2(\Gamma)$ is trace class by \cite[Satz $3$]{W}. Moving to the $(22)$-entry in \eqref{appa1}, let $\Sigma=c_{\Sigma}+\im\mathbb{R}$ and consider the mapping $\phi:(-1,1)\rightarrow\Sigma$ given by
\begin{equation}\label{appa3}
	\phi(y):=c_{\Sigma}+\frac{\im}{\delta}\textnormal{arctanh}(y),\ \ \textnormal{with}\ \ \delta>0\ \ \textnormal{to be determined}.
\end{equation}
The same map has $\phi'(y)=\frac{\im}{\delta(1-y^2)}$ on its domain, and the map $U:L^2(\Sigma)\rightarrow L^2(-1,1)$ given by
\begin{equation*}
	(Uf)(y):=\e^{\im\frac{\pi}{4}}\sqrt{|\phi'(y)|}\,f\big(\phi(y)\big),\ \ f\in L^2(\Sigma),
\end{equation*}
is an isometry, i.e. $\|Uf\|_{L^2(-1,1)}=\|f\|_{L^2(\Sigma)}$. Moreover, the Hilbert space adjoint $U^{\ast}:L^2(-1,1)\rightarrow L^2(\Sigma)$ of $U$ equals
\begin{equation*}
	(U^{\ast}g)(z):=\e^{-\im\frac{\pi}{4}}\sqrt{|(\phi^{-1})'(z)|}\,g\big(\phi^{-1}(z)\big),\ \ g\in L^2(-1,1).
\end{equation*}
In particular, $UU^{\ast}=I_{L^2(-1,1)}$ and $U^{\ast}U=I_{L^2(\Sigma)}$, i.e. $U$ is a unitary transformation. $K_{22}$ is thus unitarily equivalent to the operator 
\begin{equation*}
	M_{22}:=UK_{22}U^{\ast}:L^2(-1,1)\rightarrow L^2(-1,1),
\end{equation*}
which has kernel
\begin{equation*}
	M_{22}(x,y)=\im\sqrt{|\phi'(x)|}\,K_{22}\big(\phi(x),\phi(y)\big)\sqrt{|\phi'(y)|},\ \ \ (x,y)\in(-1,1)^2.
\end{equation*}
Clearly, $(-1,1)^2\ni(x,y)\mapsto M_{22}(x,y)$ is continuously differentiable and we now establish, using \eqref{appa2}, that $M_{22}(x,y)$ and $\partial_xM_{22}(x,y),\partial_yM_{22}(x,y)$ extend continuously to $[-1,1]^2$, despite the singularities of $\phi'(y)$ at $y=\pm 1$. Indeed, as $x,y\rightarrow\pm 1$, we have
\begin{equation}\label{appa4}
	\big|M_{22}(x,y)\big|=\frac{|K_{22}(\phi(x),\phi(y))|}{\delta\sqrt{1-x^2}\sqrt{1-y^2}}\stackrel{\eqref{appa2}}{\leq}\frac{C}{\delta\sqrt{1-x^2}\sqrt{1-y^2}}\exp\Big(-\frac{\alpha}{\delta}|\textnormal{arctanh}(x)|-\frac{\alpha}{\delta}|\textnormal{arctanh}(y)|\Big),
\end{equation}
where $\exp(-|\textnormal{arctanh}(x)|)\sim c\sqrt{1-x^2}$ as $|x|\rightarrow 1$, with some $c>0$. Hence, so long $\alpha>\delta$, \eqref{appa4} ensures that $M_{22}(x,y)$ extends to zero on the boundary of $[-1,1]^2$. For the partial derivatives, we have for instance
\begin{equation*}
	\partial_xM_{22}(x,y)=-\sqrt{|\phi'(x)|^3}\,\partial_{\lambda}K_{22}\big(\phi(x),\phi(y)\big)\sqrt{|\phi'(y)|}+\frac{\im|\phi''(x)|}{2\sqrt{|\phi'(x)|}}K_{22}\big(\phi(x),\phi(y)\big)\sqrt{|\phi'(y)|},
\end{equation*}
so that by \eqref{appa2}, as $x,y\rightarrow\pm 1$,
\begin{equation*}
	\big|\partial_xM_{22}(x,y)\big|\leq\frac{C(1+\delta)}{\delta^2\sqrt{(1-x^2)^3}\sqrt{1-y^2}}\exp\Big(-\frac{\alpha}{\delta}|\textnormal{arctanh}(x)|-\frac{\alpha}{\delta}|\textnormal{arctanh}(y)|\Big).
\end{equation*}
Thus, $\partial_xM_{22}(x,y)$ and $\partial_yM_{22}(x,y)$ extend continuously to $[-1,1]^2$, with zero boundary values, provided $\alpha>3\delta$. All together, assuming we fix $\delta\in(0,\frac{\alpha}{3})$ in \eqref{appa3}, $M_{22}(x,y)$ and its first partial derivatives extend continuously to the compact set $[-1,1]^2$ and $M_{22}(x,y)$ is Lipschitz continuous on the same. Thus, by \cite[Satz $3$]{W}, the operator $M_{22}$ is trace class and so the same goes for the unitarily equivalent $K_{22}:L^2(\Sigma)\rightarrow L^2(\Sigma)$. The remaining off-diagonal entries in \eqref{appa1} are again somewhat easier. Considering the transformations
\begin{equation*}
	M_{21}:=UK_{21}:L^2(\Gamma)\rightarrow L^2(-1,1)\hspace{1cm}\textnormal{and}\hspace{1cm}M_{12}:=K_{12}U^{\ast}:L^2(-1,1)\rightarrow L^2(\Gamma),
\end{equation*}
that have the kernels
\begin{equation*}
	M_{21}(x,\mu)=\e^{\im\frac{\pi}{4}}\sqrt{|\phi'(x)|}\,K_{21}\big(\phi(x),\mu\big)\hspace{1cm}\textnormal{and}\hspace{1cm}M_{12}(\lambda,y)=\e^{\im\frac{\pi}{4}}K_{12}\big(\lambda,\phi(y)\big)\sqrt{|\phi'(y)|},
\end{equation*}
we know that $(-1,1)\times\Gamma\ni(x,\mu)\mapsto M_{21}(x,\mu)$, resp. $\Gamma\times(-1,1)\ni(\lambda,y)\mapsto M_{12}(\lambda,y)$, are continuously differentiable. So it remains to check that they, and their first order partial derivatives, extend continuously to $[-1,1]\times\Gamma$, resp. to $\Gamma\times[-1,1]$. For that, one uses the remaining two assumptions, e.g. as $x\rightarrow\pm 1$ with $\mu\in\Gamma$, arbitrary,
\begin{align*}
	\big|M_{21}(x,\mu)\big|\leq&\,\,\frac{C}{\sqrt{\delta}\sqrt{1-x^2}}\exp\Big(-\frac{\alpha}{\delta}|\textnormal{arctanh}(x)|\Big),\\
	\big|\partial_xM_{21}(x,\mu)\big|\leq&\,\,\frac{C(1+\delta)}{\delta^{\frac{3}{2}}\sqrt{(1-x^2)^3}}\exp\Big(-\frac{\alpha}{\delta}|\textnormal{arctanh}(x)|\Big),\\
	\big|\partial_{\mu}M_{21}(x,\mu)\big|\leq&\,\,\frac{C}{\sqrt{\delta}\sqrt{1-x^2}}\exp\Big(-\frac{\alpha}{\delta}|\textnormal{arctanh}(x)|\Big),
\end{align*}
i.e., for $\delta\in(0,\frac{\alpha}{3})$, the desired continuous extension to $[-1,1]\times\Gamma$ with zero boundary values follows. This, after an identification of $\Gamma$ with $[-1,1]$, is sufficient to conclude that $M_{21}$ is trace class, i.e. the same applies to $K_{21}=U^{\ast}M_{21}$. The argument for $K_{12}$ is analogous and we have therefore completed our proof.
\end{proof}

\section{Operator norm estimates needed for \eqref{e988}}\label{appB}
In this section, we establish the convergences
\begin{equation}\label{appb0}
	V_n\circ U_{n+1}\rightarrow 0\ \ \ \ \ \textnormal{and}\ \ \ \ \ \Delta X_{1,n}^{22}\rightarrow 0,%\int_{\gamma}N_i(\eta)\otimes K_j(\eta)\d\eta\rightarrow 0,\ \ \ i,j\in\{1,2\},
\end{equation}
exponentially fast as $s\rightarrow+\infty$ in operator norm on $\mathcal{H}_1$, as needed for the proof of \eqref{e988}. Throughout the workings below, the assumptions of Theorem \ref{theo1} are in place and our method follows closely the workings \cite[page $1529$]{BCT}. To begin with, we note that by the placement of contours $\Sigma$ and $\Gamma$, compare Figure \ref{fig1}, analyticity of $W$ in $\mathcal{V}$, and \eqref{a21}, we have that
\begin{equation*}
	\|A_{s,\sigma,W}^{\tau,\textnormal{ext}}\|_2\leq c\,\e^{-s\kappa},\ \ \ \ \ \ \ \|B^{\tau,\textnormal{ext}}\|_2\leq c,\hspace{1cm}c=c(W,\tau)>0,\ \ \ \kappa:=\textnormal{dist}(\Sigma,\Gamma)>0,
\end{equation*}
in Hilbert-Schmidt norm on $L^2(\gamma)$, uniformly in $s>0$ for any fixed $\tau>0$. Consequently, by the Neumann series and the fact that the Hilbert-Schmidt norm dominates the operator norm on $L^2(\gamma)$, for sufficiently small $z$ in modulus and fixed $\tau>0$, there exists $c=c(\sigma,W,\tau,z)>0$ such that
\begin{equation}\label{appb1}
	\|(I-z^{\frac{1}{2}}C_{s,\sigma,W}^{\tau})^{-1}-I-z^{\frac{1}{2}}C_{s,\sigma,W}^{\tau}\|\leq c\,\e^{-s\kappa},
\end{equation}
in operator norm on $L^2(\gamma)$, uniformly in $s>0$. Returning now to \eqref{e48}, estimate \eqref{appb1} yields the bound
\begin{equation*}
	\|n_i(\cdot|x)-m_i(\cdot|x)-z^{\frac{1}{2}}\big(C_{s,\sigma,W}^{\tau}\big)^{\ast}m_i(\cdot|x)\|_{L^2(\gamma)}\leq c\,\e^{-s\kappa}\|m_i(\cdot|x)\|_{L^2(\gamma)}\ \ \ \forall\,s>0,\ \ i\in\{1,2\},
\end{equation*}
with $c=c(\sigma,W,\tau,z)>0$, for sufficiently small $z$ in modulus and fixed $\tau>0$. In turn, by triangle inequality, under the same assumptions on $z,\tau$,
\begin{equation}\label{appb2}
	\int_{-\infty}^{\infty}\|n_i(\cdot|x)\|_{L^2(\gamma)}^2\,\d\sigma(x)\leq c\big(1+\e^{-s\kappa}\big)^2\int_{-\infty}^{\infty}\|m_i(\cdot|x)\|_{L^2(\gamma)}^2\,\d\sigma(x),
\end{equation}
since, en route,
\begin{equation*}
	\|\big(C_{s,\sigma,W}^{\tau}\big)^{\ast}m_i(\cdot|x)\|_{L^2(\gamma)}\leq\|C_{s,\sigma,W}^{\tau}\|\,\|m_i(\cdot|x)\|_{L^2(\gamma)}\leq c\big(1+\e^{-s\varkappa}\big)\|m_i(\cdot|x)\|_{L^2(\gamma)}.
\end{equation*}
We can now establish \eqref{appb0} as follows: denote $T_{ij}:=\int_{\gamma}N_i(\eta)\otimes K_j(\eta)\d\eta$ and compute for $f\in\mathcal{H}_1$,
\begin{align*}
	\big|(T_{ij}f)(x)\big|=&\,\,\left|\int_{-\infty}^{\infty}\left(\int_{\gamma}n_i(\eta|x)k_j(\eta|y)\d\eta\right)f(y)\d\sigma(y)\right|\leq\int_{\gamma}\left|n_i(\eta|x)\left(\int_{-\infty}^{\infty}k_j(\eta|y)f(y)\d\sigma(y)\right)\right|\,|\d\eta|\\
	\leq&\,\,\int_{\gamma}\big|n_i(\eta|x)\big|\,\|k_j(\eta|\cdot)\|_{\mathcal{H}_1}\|f\|_{\mathcal{H}_1}|\d\eta|\leq\|f\|_{\mathcal{H}_1}\|n_i(\cdot|x)\|_{L^2(\gamma)}\sqrt{\int_{\gamma}\int_{-\infty}^{\infty}\big|k_j(\eta|y)\big|^2\d\sigma(y)\,|\d\eta|}.
\end{align*}
Thus, in operator norm on $\mathcal{H}_1$,
\begin{equation}\label{appb3}
	\|T_{ij}\|^2\leq\left(\int_{-\infty}^{\infty}\|n_i(\cdot|x)\|_{L^2(\gamma)}^2\d\sigma(x)\right)\left(\int_{\gamma}\int_{-\infty}^{\infty}\big|k_j(\eta|y)\big|^2\d\sigma(y)\,|\d\eta|\right).
\end{equation}
Since also, with some $c=c(W)>0$, recalling \eqref{a4},
\begin{equation*}
	\|m_1(\cdot|x)\|_{L^2(\gamma)}^2\leq c\begin{cases}\e^{2\mu(s+x)},&s+x\geq 0\\ \e^{2\nu(s+x)},&s+x<0\end{cases}\ \ \ \ \  \|m_2(\cdot|x)\|_{L^2(\gamma)}^2\leq c,\ \ \ \ \ \ \begin{cases}\displaystyle \|k_1(\cdot|y)\|_{L^2(\gamma)}^2\leq c\,\e^{-2c_{\Sigma}(s+y)},&\\ \displaystyle \|k_2(\cdot|y)\|_{L^2(\gamma)}^2\leq c,&\end{cases}
\end{equation*}
uniformly in $(x,y,s)\in\mathbb{R}^3$, where $\Sigma=c_{\Sigma}+\im\mathbb{R}$, we combine the last four inequalities and derive from \eqref{appb2},\eqref{appb3} the inequalities
\begin{equation*}
	\|T_{11}\|\leq c\,\e^{-(c_{\Sigma}-\mu)s},\ \ \ \|T_{12}\|\leq c\,\e^{\mu s},\ \ \ \|T_{21}\|\leq c\,\e^{-c_{\Sigma} s},\ \ \ c=c(W)>0,
\end{equation*}
valid for all $s>0$, with $z$ sufficiently small in modulus and for all fixed $\tau>0$. In turn, by sub-multiplicativity of operator norms,
\begin{equation*}
	\|V_n\circ U_{n+1}\|\leq|z|\big\|T_{21}\big|_n\big\|\,\big\| T_{12}\big|_{n+1}\big\|\leq c|z|\,\e^{-(c_{\Sigma}-\mu)s},
\end{equation*}
which is enough to deduce the first convergence in \eqref{appb0} as $\Sigma$ is placed to the right of $\Gamma$. Lastly,
\begin{equation*}
	T_{22}=\int_{\gamma}M_2(\eta)\otimes K_2(\eta)\d\eta+z^{\frac{1}{2}}\big(C_{s,\sigma,W}^{\tau}\big)^{\ast}\int_{\gamma}M_2(\eta)\otimes K_2(\eta)\d\eta+z\Big(\big(C_{s,\sigma,W}^{\tau}\big)^{\ast}\Big)^2\int_{\gamma}N_2(\eta)\otimes K_2(\eta)\d\eta,
\end{equation*}
by an application of the Neumann series, where the first term vanishes identically since $\Sigma\cap\Gamma=\emptyset$, compare Notation \ref{not1}. It therefore remains to estimate the following operator norms on $\mathcal{H}_1$:
\begin{align*}
	\left\|\big(C_{s,\sigma,W}^{\tau}\big)^{\ast}\int_{\gamma}M_2(\eta)\otimes K_2(\eta)\d\eta\right\|^2\leq&\,\,\left(\int_{-\infty}^{\infty}\big\|(C_{s,\sigma,W}^{\tau})^{\ast}m_2(\cdot|x)\big\|_{L^2(\gamma)}^2\,\d\sigma(x)\right)\left(\int_{\gamma}\int_{-\infty}^{\infty}|k_2(\eta|y)|^2\d\sigma(y)\,|\d\eta|\right)\\
	\leq&\,\, c\,\e^{-2s(c_{\Sigma}-\mu)},\ \ \ c=c(W)>0,
\end{align*}
and, with $c=c(W)>0$ and $\hat{c}=\hat{c}(W)>0$,
\begin{align*}
	&\left\|\Big(\big(C_{s,\sigma,W}^{\tau}\big)^{\ast}\Big)^2\int_{\gamma}N_2(\eta)\otimes K_2(\eta)\d\eta\right\|^2\leq\big\|\big(C_{s,\sigma,W}^{\tau}\big)^2\big\|\left(\int_{-\infty}^{\infty}\|n_2(\cdot|x)\|_{L^2(\gamma)}^2\d\sigma(x)\right)\int_{-\infty}^{\infty}\|k_2(\cdot|y)\|_{L^2(\gamma)}^2\d\sigma(y)\\
	&\hspace{1cm}\leq c\,\big\|\big(C_{s,\sigma,W}^{\tau}\big)^2\big\|_2\stackrel{\eqref{a20}}{\leq}2c\,\big\|A_{s,\sigma,W}^{\tau,\textnormal{ext}}B^{\tau,\textnormal{ext}}\big\|_2\leq 2c\big\|A_{s,\sigma,W}^{\tau,\textnormal{ext}}\big\|_2\|B^{\tau,\textnormal{ext}}\|\leq\hat{c}\,\e^{-s\kappa}.
\end{align*}
Thus, $T_{22}\rightarrow 0$ as $s\rightarrow+\infty$ exponentially fast in operator norm on $\mathcal{H}_1$, and from that the second convergence in \eqref{appb0} follows.

\section{Classical Toda equations for monomial $W$}\label{appC}
We consider $D_{\sigma,W_n}(s,\tau,z)$ once more for $W(\lambda)=W_n(\lambda)=\lambda^n,n\in\mathbb{N}$. In that case, as mentioned in Subsection \ref{examples}, see the discussion around equation \eqref{eq:introGUE}, $D_{\sigma,W_n}(s,\tau,z)$ is a multiplicative average which can also be written as a Hankel determinant.
\begin{prop} For every $n\in\mathbb{N}$ and $(s,\tau,z)\in\mathbb{R}\times(0,\infty) \times \mathbb C$,
\begin{equation*}
	D_{\sigma,W_n}(s,\tau,z)=\frac{n!\,\e^{-\frac{n}{2\tau}s^2}}{Z_n(\tau)}\det\left[\int_{-\infty}^{\infty}x^{i+j-2}\big(1-z w(x)\big)\e^{-\frac{1}{2\tau}x^2-\frac{s}{\tau}x}\d x\right]_{i,j=1}^n.
\end{equation*}
\end{prop}
\begin{proof} We use Andr\'eief's identity:
\begin{align*}
	D_{\sigma,W_n}(s,\tau,z)=&\,\,\frac{1}{Z_n(\tau)}\int_{\mathbb{R}^n}\prod_{1\leq j<k\leq n}(x_k-x_j)^2\prod_{\ell=1}^n\big(1-z w(x_{\ell}-s)\big)\e^{-\frac{1}{2\tau}x_{\ell}^2}\d x_{\ell}\\
	=&\,\,\frac{\e^{-\frac{n}{2\tau}s^2}}{Z_n(\tau)}\int_{\mathbb{R}^n}\prod_{1\leq j<k\leq n}(y_k-y_j)^2\prod_{\ell=1}^n\big(1-z w(y_{\ell})\big)\e^{-\frac{1}{2\tau}y_{\ell}^2-\frac{s}{\tau}y_{\ell}}\d y_{\ell}\\
	=&\,\,\frac{n!\,\e^{-\frac{n}{2\tau}s^2}}{Z_n(\tau)}\det\left[\int_{-\infty}^{\infty}y^{i+j-2}\big(1-z w(y)\big)\e^{-\frac{1}{2\tau}y^2-\frac{s}{\tau}y}\d y\right]_{i,j=1}^n,
\end{align*}
as desired. The proof is complete.
\end{proof}
Seeing that $Z_n(\tau)$ is also a Hankel determinant by Andr\'eief's identity, we arrive at the compact formula
\begin{equation}\label{appc2}
	D_{\sigma,W_n}(s,\tau,z)=\frac{\tau_{w,n}(t_1,t_2,z)}{\tau_{0,n}(t_1,t_2,z)},\ \ \ \ \ \tau_{w,n}(t_1,t_2,z):=\det\left[\int_{-\infty}^{\infty}x^{i+j-2}\big(1-z w(x)\big)\e^{-\frac{1}{2}t_2x^2-t_1x}\d x\right]_{i,j=1}^n,
\end{equation}
involving the variables $t_1:=\frac{s}{\tau}\in\mathbb{R}$ and $t_2:=\frac{1}{\tau}>0$. Moving forward, we adopt the convention $\tau_{w,0}(t_1,t_2,z):=1$ and introduce the standard Hirota bilinear operator $D_{t_k}, k = 1,2$, such that
\begin{equation}
	D_{t_k}^j(f \cdot g)(t_1,t_2) = \left(\frac{\partial^j}{\partial s_k^j} f(t_1 + s_1,t_2 + s_2)g(t_1-s_1,t_2 - s_2)\right)\Bigg|_{(s_1 = s_2 = 0)}.
\end{equation}
In particular (and this is all we will need in the sequel)

$$D_{t_k}(f \cdot g)(t_1,t_2) = \partial_{t_k}f(t_1,t_2)g(t_1,t_2) - f(t_1,t_2)\partial_{t_k}g(t_1,t_2)$$ 
and
$$ D^2_{t_k}(f \cdot g)(t_1,t_2) =  \partial^2_{t_k}f_{}(t_1,t_2)g(t_1,t_2) - 2\partial_{t_k}f(t_1,t_2)\partial_{t_k}g(t_1,t_2) +  f(t_1,t_2)\partial_{t_k}^2g(t_1,t_2).$$
%\begin{equation*}
%	f(x+t_k)g(x-t_k)=\sum_{j=0}^{\infty}D_{t_k}^j(f\cdot g)(x)\frac{t_k^j}{j!}.
%\end{equation*}
The following result is well-known.
\begin{prop} The $\tau$-function defined in \eqref{appc2} obeys the following bilinear equations
\begin{equation}\label{appc3}
	D_{t_1}^2\big(\tau_{w,n}\cdot\tau_{w,n}\big)=2\tau_{w,n+1}\tau_{w,n-1},\ \ \ \ \ \ (D_{t_1}^2+2D_{t_2})(\tau_{w,n}\cdot\tau_{w,n-1})=0,\ \ \ n\in\mathbb{Z}_+.
\end{equation}
\end{prop}
\begin{proof} The $\tau$-functions $\tau_{w, n}(t_1,t_2,z)$ are the Hankel determinants $\det\big[\mu_{{w}, i+j-2}(t_1,t_2,z)\big]_{i,j=1}^n$ where the matrix entries are defined as
\begin{equation*}
	\mu_{w,k}(t_1,t_2,z) := \int_{-\infty}^{\infty}x^{k}\big(1-z w(x)\big)\e^{-\frac{1}{2}t_2x^2-t_1x}\d x.
\end{equation*}
As such, they satisfy the equations
\begin{equation}\label{appc4}
	\partial_{t_1}\mu_{w,k}=-\mu_{w,k+1},\ \ \ \ \ \partial_{t_2}\mu_{w,k}=-\frac{1}{2}\mu_{w,k+2}.
\end{equation}
It is a classical result (see, for instance, \cite{AM,T,UT}) that Hankel determinants satisfying \eqref{appc4} are solutions of the standard Toda lattice hierarchy with respect to the first two times of the hierarchy. More precisely, equations \eqref{appc3} correspond to equations \cite[$(1.3.28),(1.3.29), \; k =2$]{UT}, after rescaling and reducing from 2D-Toda to standard Toda. For the readers' convenience, we also report an elementary derivation of the first equation in \eqref{appc3}, see for instance \cite{KMNOY} (the second one can be proven similarly).
Denote $M := \big(\mu_{{w}, i+j-2}(t_1,t_2,z)\big)_{i,j=1}^{n+1}$. It is easy to check that
$$
\partial_{t_1} \tau_{w,n} = -\det M(n+1;n) = -\det M(n;n+1).
$$
where $M(n+1;n)$ is the matrix obtained removing the $(n+1)$-st row and the $n$-th column from the matrix $M$ (and analogously for $M(n;n+1)$.
Moving forward, we also have
$$
\partial_{t_1}^2 \tau_{w,n} = \det M(n;n).
$$

Hence, the first equation in \eqref{appc3}, written explicitly in function of the matrix $M$ , reads
$$
\det M(n;n) \det M(n+1;n+1) - \det M(n+1;n) \det M(n;n+1) = \det M \det M(n,n+1;n,n+1),
$$ 
which is nothing but the Sylvester identity (also known, in this simple case, as Desnanot-Jacobi identity).
\end{proof}
\begin{cor} As a consequence of \eqref{appc3}, the positions and momenta of Toda particles, defined by
\begin{equation*}
	q_{w,n}(t_1,t_2,z):=\ln\frac{\tau_{w,n+1}(t_1,t_2,z)}{\tau_{w,n}(t_1,t_2,z)},\ \ \ \ \ p_{w,n}(t_1,t_2,z):=\partial_{t_1}q_{w,n}(t_1,t_2,z),
\end{equation*}
satisfy the Hamiltonian equations
\begin{equation*}
	\partial_{t_k}q_{w,n}=\frac{\partial H_k}{\partial p_{w,n}},\ \ \ \ \partial_{t_k}p_{w,n}=-\frac{\partial H_k}{\partial q_{w,n}},\ \ \ k=1,2,\ \ \ n\in\mathbb{Z}_{\geq 0},
\end{equation*}
where
\begin{equation*}
	H_1:=\sum_{n=0}^{\infty}\bigg[\frac{1}{2}\big(p_{w,n}\big)^2+\e^{q_{w,n+1}-q_{w,n}}\bigg],\ \ \ \ \ \ H_2:=-\frac{1}{2}\sum_{n=0}^{\infty}\bigg[\frac{1}{3}\big(p_{w,n}\big)^3+\big(p_{w,n}+p_{w,n+1}\big)\e^{q_{\sigma,n+1}-q_{w,n}}\bigg].
\end{equation*}
\end{cor}
\begin{proof}
The Hamiltonian equations for $k = 1$ read
\begin{equation}\label{eq:H1}
	\partial_{t_1} q_{w,n} = p_{w, n}, \quad \partial^2_{t_1} q_{w, n} = {\rm e}^{q_{w, n+1} - q_{w, n}} -  {\rm e}^{q_{w, n} - q_{w, n-1}}, \quad n \geq 1.
\end{equation}
The first one is simply the definition of the momenta, while the second one, written in terms of tau functions, reads
\begin{equation}\label{eq:H1bis}
	\partial_{t_1}^2 \log \tau_{w,n+1} - \partial_{t_1}^2 \log \tau_{w,n} = \frac{\tau_{w, n+2} \tau_{w, n}}{\tau^2_{w,n+1}} - \frac{\tau_{w, n+1} \tau_{w, n-1}}{\tau^2_{w,n}}, \quad n \geq 1,
\end{equation}
which is a trivial consequence of 
$D_{t_1}^2\big(\tau_{w,n}\cdot\tau_{w,n}\big)=2\tau_{w,n+1}\tau_{w,n-1}$.
As for $k = 2$, the second equation, describing the time-derivative of the momenta, is implied by the first one, describing time-derivative of the positions, together with the second relation in \eqref{eq:H1}. So, explicitly, we are left with the equation
\begin{equation}\label{eq:H2}
	\partial_{t_2} q_{w,n} = -\frac{1}2 \left( \partial_{t_1} q_{w,n}\right)^2 - \frac{1}2 {\rm e}^{q_{w, n+1} - q_{w, n}} -  \frac{1}2{\rm e}^{q_{w, n} - q_{w, n-1}}.
\end{equation}
Using the definition of $q_{w,n}$ together with $D_{t_1}^2\big(\tau_{w,n}\cdot\tau_{w,n}\big)=2\tau_{w,n+1}\tau_{w,n-1}$, we obtain the equation
$$
\partial_{t_2} \log \tau_{w, n+1} - \partial_{t_2} \log \tau_{w, n} + \frac{1}2 \left( \partial_{t_1} \log \tau_{w, n+1} - \partial_{t_1} \log \tau_{w, n} \right)^2 + \frac{1}2 \frac{\tau_{w,n+2}\tau_{w, n}}{\tau_{w, n+1}^2} + \frac{\tau_{w,n+1}\tau_{w, n-1}}{\tau_{w, n}^2} = 0,
$$
which is equivalent to the second equation in \eqref{appc3}.
\end{proof}
\end{appendix}

%%%%%%%%%%%%%%%%%%%%%%%%%%%%%%%%%%%%%%%%%%%%%%%%%%%%%%%%%%%%%%

\end{document}